\documentclass[11pt]{article}

\usepackage[T1]{fontenc}
\usepackage{lmodern}
\usepackage[margin=1in]{geometry}
\usepackage{amsmath,amssymb,amsthm,mathtools}
\usepackage{array}
\usepackage{booktabs}
\usepackage{tabularx}
\usepackage{graphicx}
\usepackage{float}
\usepackage{tikz}
\usetikzlibrary{arrows.meta}
\definecolor{hCard}{RGB}{154,31,31}
\definecolor{hPeri}{RGB}{122,140,255}
\definecolor{hGold}{RGB}{234,154,19}
\definecolor{hNavy}{RGB}{2,44,69}
\definecolor{hSlate}{HTML}{50595A}
\definecolor{hGrey}{HTML}{8A8B8C}
\usepackage{microtype}
\usepackage[hidelinks]{hyperref}
\hypersetup{
  pdftitle={Small weak epsilon-nets in the plane: the exact constant for three points is 1/2, and tighter bounds for more},
  pdfauthor={Wenkun He}
}

\makeatletter
\def\@listi{\leftmargin\leftmargini\topsep 4pt plus 2pt minus 1pt\parsep 1pt plus 1pt\itemsep 2pt plus 1pt}
\let\@listI\@listi
\makeatother

\numberwithin{equation}{section}

\theoremstyle{plain}
\newtheorem{mainthm}{Theorem}
\newtheorem{theorem}{Theorem}[section]
\newtheorem{lemma}[theorem]{Lemma}
\newtheorem{proposition}[theorem]{Proposition}
\newtheorem{corollary}[theorem]{Corollary}
\theoremstyle{remark}
\newtheorem{remark}[theorem]{Remark}

\DeclareMathOperator{\conv}{conv}
\DeclareMathOperator{\sign}{sign}
\DeclareMathOperator{\kept}{kept}

\newcommand{\RR}{\mathbb R}
\newcommand{\cA}{\mathcal A}
\newcommand{\cC}{\mathcal C}

\newcommand{\cU}{\mathcal U}
\newcommand{\eps}{\varepsilon}

\newcommand{\abs}[1]{\lvert #1\rvert}
\newcommand{\norm}[1]{\lVert #1\rVert}
\newcommand{\lean}[1]{\texttt{#1}}
\newcommand{\arxiv}[1]{\href{https://arxiv.org/abs/#1}{arXiv:#1}}

\newcommand{\FourLow}{4/9}
\newcommand{\FourUp}{6/13}
\newcommand{\FiveLow}{2/5}
\newcommand{\FiveUp}{5/12}
\newcommand{\SixLow}{5/14}
\newcommand{\SevenLow}{149/450}
\newcommand{\EightLow}{11/36}
\newcommand{\NineLow}{5/18}

\newcolumntype{Y}{>{\raggedright\arraybackslash}X}

\title{Small weak $\eps$-nets in the plane: the exact constant\\
for three points is $1/2$, and tighter bounds for more}
\author{Wenkun He\thanks{Department of Electrical Engineering and Computer Science, Massachusetts Institute of Technology. Email: \href{mailto:wenkun03@mit.edu}{\texttt{wenkun03@mit.edu}}.}}
\date{December 27, 2026}

\begin{document}
\maketitle

\begin{abstract}
For each positive integer $k$, let $\eps_k$ be the least real number such that for every finite set $P$ in the plane, some set of at
most $k$ points of the plane meets every convex set containing more than $\eps_k\abs P$ points of $P$.
We prove that $\eps_3=1/2$, which closes the interval $[5/11,8/15]$ of Mustafa and Ray.
We also prove $\FourLow\le\eps_4\le\FourUp$ and $\FiveLow\le\eps_5\le\FiveUp$, where the best previous
intervals were $[2/7,1/2]$ and $[20/79,10/21]$, and we give lower bounds for
$6\le k\le9$. Together with published recurrences, the new upper bounds for three, four and five points improve the upper bounds for most $k\le20$.
The value $\eps_3=1/2$ implies that three candidates suffice for a Condorcet-winning set in every planar
Euclidean election, and that three points secure at least half of the voters against any single opposing
point in the Euclidean one-round discrete Voronoi game. Table~\ref{tab:targets} gives the precise Lean~4 statements verified for Theorems~\ref{thm:three} and~\ref{thm:more} and the election result.
\end{abstract}

\begin{figure}[H]
\centering
\includegraphics[width=\textwidth]{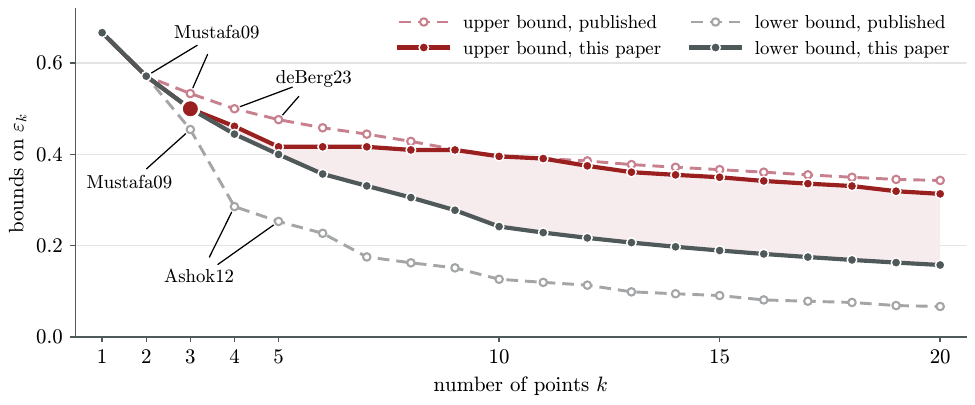}
\caption{Upper bounds (red) and lower bounds (gray) on $\eps_k$. Dashed lines show bounds from Mustafa09~\cite{MR}, Ashok12~\cite{AAG} and deBerg23~\cite{BW} or derived from their recurrences.
The solid lines labeled \emph{this paper} include our results and their consequences. The solid lower bounds for $k\ge10$ come from~\cite[Section~3]{HeB}.
Table~\ref{tab:twenty} lists the values and their sources.}
\label{fig:overview}
\end{figure}

\section{Introduction}\label{sec:intro}

\subsection{The question and the results}

How many points does it take to meet every convex set that contains a given
fraction of a finite planar set? Let $P\subset\RR^2$ be finite, and call its
elements \emph{sites}. A \emph{weak $\eps$-net} for $P$ is a set $Q\subset\RR^2$
that meets every convex set $C$ with
\[
  \abs{P\cap C}>\eps\abs P .
\]
The points of $Q$ are called \emph{probes}. They may lie anywhere in the plane,
and the word \emph{weak} refers to this freedom. A set $Q$ \emph{pierces} a family
of sets if it meets every member. The inequality above is strict throughout the
paper. For an integer $k\ge1$, call $\eps\in\RR$ \emph{admissible for $k$ probes} if every finite
$P$ has a weak $\eps$-net of at most $k$ probes. Let $\eps_k$ be the least such $\eps$.

The least value exists. For nonempty $P$ put
\begin{equation}\label{eq:mk}
  m_k(P)=\min_{\abs Q\le k}\ \max_{\substack{C\ \mathrm{convex}\\
         C\cap Q=\varnothing}}\abs{P\cap C} .
\end{equation}
Both extrema are attained, because the empty set is convex and only finitely many
counts occur. The $\eps$ for which $P$ has a weak $\eps$-net of at most $k$ probes are exactly those in
$[m_k(P)/\abs P,\infty)$, and the empty set $P$ imposes no condition. Hence
$\eps_k=\sup_{P\ne\varnothing}m_k(P)/\abs P$ is itself admissible.

\begin{mainthm}\label{thm:three}
We have $\eps_3=1/2$. More precisely, the following two statements hold.
\begin{enumerate}
\item[(a)] For every finite $P\subset\RR^2$ there is a single set $Q$ of at most
three points such that
\[
  2\abs{P\cap C}>\abs P\quad\Longrightarrow\quad C\cap Q\ne\varnothing
  \qquad\text{for every convex }C\subseteq\RR^2 .
\]
\item[(b)] For every $r<1/2$ there is a nonempty finite $P\subset\RR^2$ such that
every set of at most three probes misses a convex set containing more than
$r\abs P$ sites.
\end{enumerate}
\end{mainthm}

Theorem~\ref{thm:three} has two consequences for voting in the plane. Three
candidates always suffice for a Condorcet-winning set in planar Euclidean
elections (Corollary~\ref{cor:election}). In the Euclidean one-round discrete
Voronoi game, three points win at least half of the voters against every single
reply (Corollary~\ref{cor:game}).

Both halves of the proof extend to more probes.

\begin{mainthm}\label{thm:more}
The following bounds hold.
\begin{enumerate}
\item[(a)] $\FourLow\le\eps_4\le\FourUp$.
\item[(b)] $\FiveLow\le\eps_5\le\FiveUp$.
\item[(c)] $\eps_6\ge\SixLow$, $\eps_7\ge\SevenLow$, $\eps_8\ge\EightLow$ and $\eps_9\ge\NineLow$.
\end{enumerate}
\end{mainthm}

The two-point constant is $\eps_2=4/7>1/2$ by a theorem of Mustafa and
Ray~\cite{MR}. Three probes are therefore sometimes necessary for strict
majorities. Since $\FourUp<1/2$, the fourth probe improves the constant. The fifth probe improves it again, because
$\eps_5\le\FiveUp<\FourLow\le\eps_4$. In Appendix~\ref{sec:twenty} we combine our theorems with published
recurrences and, for $k\ge10$, with lower bounds from the companion paper~\cite{HeB}. This gives bounds for all $k\le20$ (Table~\ref{tab:twenty}).

\begin{remark}\label{rem:formula}
The values $\eps_1=2/3$, $\eps_2=4/7$ and $\eps_3=1/2$ are all equal to $4/(k+5)$, and so are the lower bounds $\FourLow$ and $\FiveLow$ for
$k=4,5$. For $k\ge22$ the constant $\eps_k$ is strictly larger than $4/(k+5)$ by~\cite[Theorem~5]{HeB}.
\end{remark}

\begin{figure}[!t]
\centering
\includegraphics[width=\textwidth]{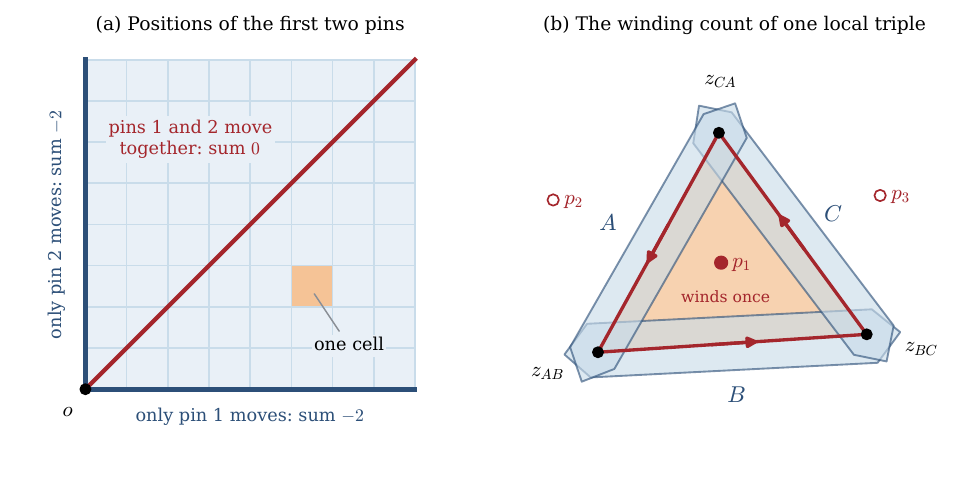}
\caption{The grid of probe triples and the winding count. Both drawings are
schematic. (a)~Positions of the first two pins. Each axis stands for the whole planar
grid $V$ of positions of one pin. The third pin ranges over the grid at every node and is
not drawn. On each axis one of the first two pins rests at the corner $o$ and the signed sum is $-2$. On the
diagonal the first two pins move together, and the sum is $0$. The diagonal and
the union of the two axes must give the same total, which is impossible. (b)~One
local triple of placements with labels $A,B,C$. The hulls meet in pairs but have no
common point. The triangle through the chosen points $z_{AB},z_{BC},z_{CA}$ winds
once around the pin $p_1$ and not around $p_2$ and $p_3$, so the triple is odd.}
\label{fig:grid}
\end{figure}

\paragraph{Main ideas.}
\begin{itemize}
\item \emph{Overlapping losses.} For $\eps_3\ge1/2$, arrange the sites on three thin arms. To avoid the probes,
intersect one open halfplane per probe, each excluding its probe. Two cuts discarding
final segments of the same arm cost only the longer segment on that arm (Figure~\ref{fig:arms}).
\item \emph{Moving two probes together.} For $\eps_3\le1/2$, suppose every triple of probes misses the hull
of some strict majority of sites. Label each placement on a fine grid by a hull missed by all nearby placements.
Fix a point in the intersection of each pair of labels. For three nearby placements,
these points form a triangle whose winding numbers about the probes enter a signed sum over the grid. The sum for two probes moving together
must equal the sum of their separate contributions. Direct evaluation gives $0=-2-2$,
a contradiction (Figure~\ref{fig:grid}).
\item \emph{Canceling local errors.} In proving $\eps_5\le\FiveUp$ we must allow disjoint hulls.
We use the missed hulls and the crossing counts of directions separating them from the probes
(Figure~\ref{fig:fivec}(a)) to assign a residue modulo~$16$ to each list of nine neighboring placements.
For ten neighboring placements, delete each in turn. The alternating sum of the ten resulting residues is $0$ or $8$.
Keeping the hulls fixed, we recompute the sum for each of the $32$ subsets of probes.
An even number of these sums equal $8$, so the errors cancel when we alternate over subsets.
\end{itemize}

\subsection{History}\label{subsec:history}

\begin{table}[t]
\centering
\begin{tabular}{@{}lll@{}}
\toprule
Source & Year & Bound\\
\midrule
Centerpoint theorem & classical & $\eps_1=2/3$\\
Aronov et al.~\cite{Aronov} & 2009 & $5/9\le\eps_2\le5/8$\\
Mustafa, Ray~\cite{RM,MR} & 2007, 2009 & $\eps_2=4/7$;\enspace $5/11\le\eps_3\le8/15$\\
 & & $\eps_4\le16/31$;\enspace $\eps_5\le20/41$\\
Ashok, Azmi, Govindarajan~\cite{AAG} & 2012, 2014 & $\eps_4\ge2/7$;\enspace $\eps_5\ge20/79$;\enspace $\eps_k\ge8/(7k)$ for $k\ge2$\\
de Berg, van Wordragen~\cite{BW} & 2023, 2026 & $\eps_4\le1/2$;\enspace $\eps_5\le10/21$\\
\bottomrule
\end{tabular}
\caption{Selected earlier bounds for small $k$ and planar convex sets. The years include preprint and publication dates.}
\label{tab:history}
\end{table}

Table~\ref{tab:history} summarizes earlier work. The one-probe case is the centerpoint theorem.
Mustafa and Ray~\cite[Propositions~3.1--3.2 and \S4]{MR} determined $\eps_2=4/7$,
proved $5/11\le\eps_3\le8/15$ and asked for the exact value of $\eps_3$.
Langerman, Shabbir and Steiger~\cite[p.~2]{LSS} asked for the exact values for three,
four and five points. Ashok, Azmi and Govindarajan~\cite[\S6, Lemmas~19 and~20]{AAG}
gave explicit lower bounds for four through ten points and the bound $8/(7k)$ for $k\ge2$.
De Berg and van Wordragen~\cite[Corollary~2.5]{BW} showed that
four points suffice for strict majorities and that $\eps_5\le10/21$.
Three of these papers also contain recurrences, which we state in Appendix~\ref{sec:twenty}.

\paragraph{Large $k$.} For large $k$ the best published bounds known to us are Keller's lower bound~\cite{Keller},
which improves that of Bukh, Matou\v{s}ek and Nivasch~\cite{BMN}, and Rubin's upper bound~\cite{Rubin}. The companion paper~\cite{HeB} improves both bounds. The main theorems of the two papers have independent proofs.

\paragraph{Sources of the methods.} For the three-probe upper bound we adapt Dohyeon Lee's proof that four points
pierce any finite family of nonempty planar convex sets in which some three of every four
intersect~\cite[Theorems~1.1 and~2.3]{Lee}. Among any six strict majorities, some four share
a site, and this lets us dispense with the fourth probe (Subsection~\ref{subsec:lee}).
The upper bounds for four and five probes also use Lee's method of labeling placements by missed sets.
The lower bounds for $3\le k\le9$ use three thin arms.

\paragraph{Applications.} Banik, De Carufel, Maheshwari and Smid~\cite{BDMS} used weak nets
in the discrete Voronoi game. De Azevedo and Hennebelle~\cite[Lemma~5.4 and Theorem~5.5]{AH}
deduced from $\eps_4\le1/2$ that four candidates suffice in planar Euclidean elections.
They observed that $\eps_3\le1/2$ would give three~\cite[p.~15]{AH}.

\paragraph{Announced work.} An ASIACOMB abstract by Lee and Andreas
Holmsen~\cite{LHAsia} lists weak-net bounds among the tools used for multiple
piercing. The abstracts~\cite{LHKMS,LeeK} of Lee's talks on this joint work mention a bound on
small weak nets in the plane, without the size of the net or the numerical
bound.

\subsection{Three probes, lower bound: losses that overlap}

Fix $r<1/2$. We construct one finite site set $P$ for which every triple of probes misses
a convex set containing more than $r\abs P$ sites. For each probe choose an open halfplane
bounded by a line through that probe. The intersection misses all three probes. We try to make the cuts discard many of the same sites.

\begin{figure}[!t]
\centering
\includegraphics[width=\textwidth]{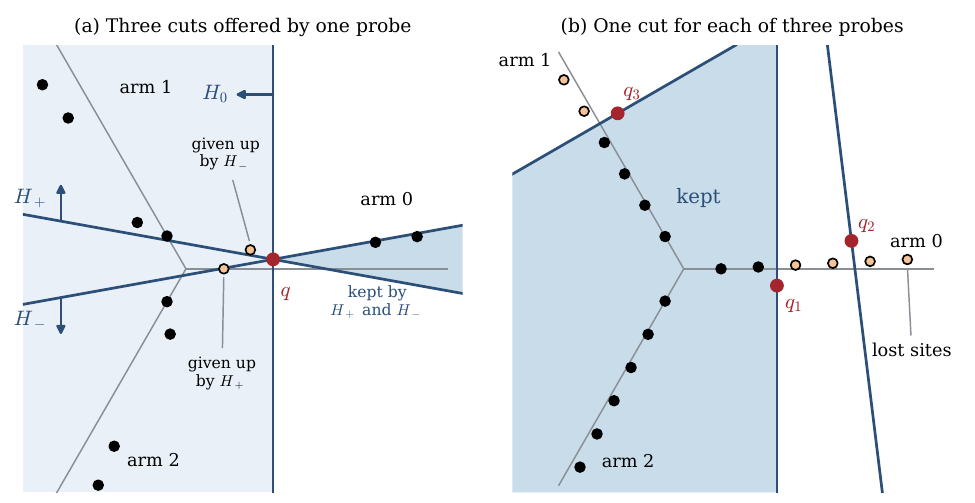}
\caption{Three arms and three cuts. Both drawings are schematic. The arms are
drawn at equal angles, the radii are strongly compressed, and in (a) the sideways
steps are exaggerated. (a)~One probe $q$ near arm~$0$ and the three open
halfplanes that it offers in the vertex pattern of Lemma~\ref{lem:vertex}. On the retained levels,
$H_0$ keeps both other arms and the initial segment of arm~$0$ before its boundary line.
The two tilted halfplanes $H_+$ and $H_-$ together cover this initial segment, and each keeps
the rest of arm~$0$. (b)~One cut for each of three probes $q_1,q_2,q_3$.
The intersection of the three open halfplanes is shaded. The cuts
through $q_1$ and $q_2$ trim the same arm, so only the deeper one costs anything.
Of $18$ sites, $12$ survive.}
\label{fig:arms}
\end{figure}

The sites lie on three thin arms with a common center (Figure~\ref{fig:arms}), and each step along an arm is a large leap outward and a
small step sideways. If two lines cut off the far end of the same arm, then only the deeper cut costs anything. If a line gives up
a whole arm, then a second loss on that arm is free. The probe coordinates rule out at most six levels of the construction, each with one site per arm. Each probe offers three cuts in a vertex or an edge pattern (Table~\ref{tab:cuts}).
We split into four cases according to the number of edge patterns. In each case some choice of cuts keeps at least half of the retained sites.

\subsection{Three probes, upper bound: pins and winding numbers}

Call the three probes \emph{pins} and regard them as an ordered triple.
Take the hulls of all strict majorities of the sites. Every two share a site, some three of any four
share a site, and some four of any six share a site. Suppose every placement of the pins misses one
of these hulls. On a sufficiently fine grid we can label each placement by a hull missed throughout
its neighborhood.

Three neighboring placements with labels $A,B,C$ give a triangle with a vertex in each of
$A\cap B$, $B\cap C$ and $C\cap A$. The pins avoid its sides. Call the triple odd if the triangle
winds around an odd number of pins. On each local list of five or six placements the intersection
properties let us sign the odd triples consistently, up to a common sign. Give even triples value zero.
On five placements the product of the values on the first three and the last three is thus unambiguous.

We sum these products with signs from the grid, letting the third pin range over the whole grid.
The sum is $0$ when the first two pins move together, and $-2$ when either of them moves and the other stays at a
fixed corner. A grid identity equates the first sum with the sum of the other two, which would give $0=-2-2$.

\subsection{Organization}

Sections~\ref{sec:lower} and~\ref{sec:upper} prove the two halves of Theorem~\ref{thm:three}.
Section~\ref{sec:beyond} outlines the proof of Theorem~\ref{thm:more}. Section~\ref{sec:voting} treats voting, and
Sections~\ref{sec:lean} and~\ref{sec:workflow} describe the formal verification and the research workflow.
Appendices~\ref{sec:four} and~\ref{sec:five} prove the upper bounds for four and five probes,
Appendices~\ref{sec:signed} and~\ref{sec:groups} prove the lower bounds for four to nine, and
Appendix~\ref{sec:twenty} combines the bounds with published recurrences.
Auxiliary notation is local to its section unless explicitly carried over.

\section{The lower bound for three probes}\label{sec:lower}

\begin{proposition}\label{prop:construction}
For each integer $n\ge1$ the set $P_n$ defined below has $3n$ distinct sites.
Given any three probes, there are three open halfplanes whose intersection $C$
misses all the probes and satisfies
\[
  \abs{P_n\cap C}\ge\frac{3(n-6)}2=\frac{\abs{P_n}}2-9 .
\]
\end{proposition}

We set aside at most $18$ sites and keep at least half of the others.

\begin{proof}[Proof of Theorem~\ref{thm:three}(b) from
Proposition~\ref{prop:construction}]
Let $r<1/2$ and choose a positive integer $n>3/(1/2-r)$. Enlarge a given set $Q$
of at most three probes to three if necessary. The proposition gives a convex set
$C$ that misses $Q$ and satisfies
\[
  \frac{\abs{P_n\cap C}}{\abs{P_n}}\ge\frac{3(n-6)}{2\cdot3n}
  =\frac12-\frac3n>r .
\]
Hence $\eps_3\ge1/2$.
\end{proof}

\subsection{The sites and their coordinates}\label{subsec:sites}

The arm indices are $0,1,2$, taken modulo three. Put
\[
  e_0=(1,0),\qquad e_1=(0,1),\qquad e_2=(-1,-1).
\]
For $k=0,\dots,n-1$ let
\[
  R_k=(1000n)^{k+1},\qquad p_{i,k}=R_ke_i+k\,e_{i+1},
\]
and put
\[
  P_n=\{p_{i,k}\mid 0\le i<3,\ 0\le k<n\}.
\]
For fixed $i$ these sites form an \emph{arm}, ordered by increasing $k$. For fixed
$k$ they form a \emph{level}, with one site on each arm. In ordinary coordinates
the sites at level $k$ are
\[
  (R_k,k),\qquad(-k,R_k-k),\qquad(k-R_k,-R_k).
\]

For a point $(u,v)$ define three pairs of linear coordinates $(X_i,Y_i)$ by the
left half of Table~\ref{tab:coordinates}.

\begin{table}[!htbp]
\centering
\begin{tabular}{@{}crr@{\qquad\qquad}crr@{}}
\toprule
$i$ & $X_i$ & $Y_i$ & Arm & $x$ & $y$\\
\cmidrule(r){1-3}\cmidrule(l){4-6}
$0$ & $2u-v$ & $v$   & $i$   & $2R-k$  & $k$\\
$1$ & $2v-u$ & $-u$  & $i+1$ & $-R-k$  & $R-k$\\
$2$ & $-u-v$ & $u-v$ & $i-1$ & $-R+2k$ & $-R$\\
\bottomrule
\end{tabular}
\caption{Coordinate maps (left), and the sites at level $k$ in the coordinates
$(x,y)=(X_i,Y_i)$ of arm $i$ (right), with $R=R_k$.}
\label{tab:coordinates}
\end{table}

\begin{lemma}\label{lem:coordinates}
Fix $k$ and write $R=R_k$. In the coordinates $(x,y)=(X_i,Y_i)$, the three sites at level $k$
are as in the right half of Table~\ref{tab:coordinates}. All $3n$ sites are
distinct. For every probe $q$ one can choose $i$ so that $a=X_i(q)$ and
$b=Y_i(q)$ satisfy $a\ge\abs b$.
\end{lemma}

\begin{proof}
Each coordinate map has determinant $2$ and sends $e_i,e_{i+1},e_{i-1}$ to
$(2,0),(-1,1),(-1,-1)$, respectively. The table follows by linearity. Since
$R\ge1000n$ and $0\le k<n$, only sites on arm $i$ have $X_i>0$. On that arm
$Y_i=k$ distinguishes the levels. Hence the sites are distinct.

Choose $i$ so that $X_i(q)$ is largest, breaking ties arbitrarily. The defining
formulas give
\[
  X_{i+1}(q)=\frac{-a+3b}2,\qquad X_{i-1}(q)=\frac{-a-3b}2 .
\]
Both are at most $a$, and therefore $-a\le b\le a$.
\end{proof}

\subsection{Setting aside a few levels}\label{subsec:levels}

Fix the three probes. For each probe use its own $i,a,b$ from
Lemma~\ref{lem:coordinates}.

\begin{lemma}\label{lem:levels}
There is one set $G\subseteq\{0,\dots,n-1\}$ of $N\ge n-6$ levels such that, for
each probe and every $k\in G$,
\begin{equation}\label{eq:levels}
  \begin{aligned}
  &R_k<a/2\quad\text{or}\quad R_k\ge64n(1+a),\\
  &\text{if }\abs b\le2n,\text{ then }\abs{k-b}\ge1/4,\\
  &\text{if }\abs b>2n,\text{ then }R_k<\abs b/4\quad\text{or}\quad R_k\ge4\abs b.
  \end{aligned}
\end{equation}
\end{lemma}

\begin{proof}
Consider one probe. Set aside every level with $a/2\le R_k<64n(1+a)$. If $k$ is
such a level and $\ell>k$, then $a\le2R_k$ and $R_k\ge1$, so
\[
  64n(1+a)\le192nR_k<1000nR_k\le R_\ell .
\]
This test therefore sets aside at most one level.

If $\abs b\le2n$, set aside every $k$ with $\abs{k-b}<1/4$. An open interval of
length $1/2$ contains at most one integer. If $\abs b>2n$, set aside every level
with $\abs b/4\le R_k<4\abs b$. The endpoints differ by a factor of $16$, whereas
successive radii differ by a factor of $1000n$. Again there is at most one such
level.

Let $G$ consist of the levels not set aside for any of the three probes.
Each probe costs at most two levels, so $N=\abs G\ge n-6$.
\end{proof}

From now on we count only sites with $k\in G$. This leaves three ordered arms of
equal size $N$. A \emph{prefix} is an initial
segment of an arm, possibly empty or full. Its complement in the arm is its
\emph{tail}.

\subsection{Three halfplanes for one probe}\label{subsec:cuts}

A cut \emph{keeps} the sites in its open halfplane. To \emph{give up} some sites
means to make no guarantee about them. A \emph{prefix cut at arm $h$} keeps a
specified prefix on $h$ and both other arms in full.

Fix one probe $q$, with $i,x,y,a,b$ as in Lemma~\ref{lem:coordinates}. Write
\[
  d=\begin{cases}1,&\abs b\le2n,\\ \abs b,&\abs b>2n,\end{cases}
  \qquad \lambda=\frac d{8(1+a)} .
\]
The three open halfplanes offered by $q$ are
\[
  H_0=\{x<a\},\qquad H_\sigma=\{F_\sigma>0\},\qquad
  F_\sigma=\sigma(y-b)+\lambda(x-a),\qquad \sigma\in\{+1,-1\}.
\]
They are convex and miss $q$, which lies on each boundary line. The tilt $\lambda(x-a)$ lets both signs
keep the sites that are far enough out on arm $i$.

\begin{lemma}\label{lem:tilt}
The halfplane $H_0$ gives a prefix cut at $i$ with prefix
\[
  T_i=\{p_{i,k}\mid k\in G,\ R_k<a/2\}.
\]
At level $k\in G$, writing $R=R_k$, the tilt satisfies
\[
  \begin{aligned}
  \lambda(x-a)&\ge-d/8&&\text{on all of arm }i,\\
  \lambda(x-a)&\ge8nd-d/8&&\text{on arm }i\text{ outside }T_i,\\
  \lambda(x-a)&\ge-(R+n)/8-d/8&&\text{on either other arm}.
  \end{aligned}
\]
\end{lemma}

\begin{proof}
The radii increase, so $T_i$ is a prefix. On $T_i$ we have $x=2R-k\le2R<a$. On the
other arms $x<0\le a$. This proves the claim for $H_0$.

Since $0<d\le1+a$, we have $0<\lambda\le1/8$ and $\lambda a\le d/8$. On arm $i$ we
have $x=2R-k\ge R>0$. Outside $T_i$ on this arm, Lemma~\ref{lem:levels} gives
$x\ge R\ge64n(1+a)$, so $\lambda x\ge8nd$. On both other arms $x\ge-R-n$, so
$\lambda x\ge-(R+n)/8$. Subtracting $\lambda a$ proves all three bounds.
\end{proof}

Picture the arm labels as the three vertices of a triangle. A probe offers prefix
cuts either at one vertex or at both ends of an edge.

\begin{lemma}[Vertex pattern $V_i$]\label{lem:vertex}
Suppose that $\abs b\le2n$. In addition to the prefix cut at $i$, there is for each
$h\ne i$ a cut that keeps everything except possibly arm $h$ and a piece $D_h$ of
$T_i$. The two pieces $D_{i+1}$ and $D_{i-1}$ are disjoint and cover $T_i$. Either
may be empty.
\end{lemma}

\begin{proof}
Here $d=1$. Fix $\sigma\in\{+1,-1\}$. On arm $i+\sigma$,
Table~\ref{tab:coordinates} gives $R-n\le\sigma y\le R$. Consequently
\[
  8F_\sigma\ge8(R-n-2n)-(R+n)-1=7R-25n-1>0,
\]
because $R\ge1000n$. On arm $i$ outside $T_i$ we have $\abs{k-b}\le3n$, and
Lemma~\ref{lem:tilt} gives
\[
  F_\sigma\ge-3n+8n-1/8>0 .
\]
Inside $T_i$, whenever $\sigma(k-b)>0$, Lemma~\ref{lem:levels} gives
$\sigma(k-b)\ge1/4$. Then $F_\sigma\ge1/4-1/8>0$.

Thus $H_\sigma$ gives up at most the arm $h=i-\sigma$ and the piece
\[
  D_{i-\sigma}=\{p_{i,k}\in T_i\mid\sigma(k-b)<0\},
\]
and it keeps everything else. The case $k=b$ is excluded on $G$. Each site of
$T_i$ therefore belongs to exactly one of the two pieces.
\end{proof}

\begin{lemma}[Edge pattern $E_{ij}$]\label{lem:edge}
Suppose that $\abs b>2n$. Put $\tau=\sign(b)$, $j=i+\tau$, and
\[
  T_j=\{p_{j,k}\mid k\in G,\ R_k<d/4\},\qquad d=\abs b .
\]
The three cuts give a prefix cut at $i$, a prefix cut at $j$, and a cut that keeps
the tails complementary to $T_i$ and $T_j$ on those two arms. The last cut may
give up the entire third arm.
\end{lemma}

\begin{proof}
Lemma~\ref{lem:tilt} gives the first cut. Since $\tau b=d$, the other two cuts use
\[
  F_{-\tau}=d-\tau y+\lambda(x-a),\qquad F_\tau=\tau y-d+\lambda(x-a).
\]
We check the required sites with Table~\ref{tab:coordinates} and
Lemma~\ref{lem:tilt}.

\emph{Prefix cut at $j$.} On arm $i$ we have $8F_{-\tau}\ge7d-8n>0$. On arm
$i-\tau$ we have $-\tau y\ge R-n$, so
\[
  8F_{-\tau}\ge7d+7R-9n>0 .
\]
On $T_j$ we have $\tau y\le R$, so
\[
  8F_{-\tau}\ge7d-9R-n>0,
\]
because $R<d/4$ and $n<d/2$. Thus $H_{-\tau}$ keeps the two other arms and this
prefix of $j$.

\emph{Both tails.} On arm $i$ outside $T_i$, the large tilt from
Lemma~\ref{lem:tilt} gives
\[
  8F_\tau\ge64nd-9d-8n>0,
\]
because $n\ge1$ and $d>2n$. On arm $j$ outside $T_j$, Lemma~\ref{lem:levels} gives
$R\ge4d$. Here $\tau y\ge R-n$, so
\[
  8F_\tau\ge7R-9n-9d>0,
\]
because $n<d/2$. Thus $H_\tau$ keeps both tails.
\end{proof}

\subsection{Choosing the three cuts}\label{subsec:choices}

An arm is \emph{available} to a probe if the probe offers a prefix cut there. The
prefixes and the pieces depend on the probe. Table~\ref{tab:cuts}
summarizes the choices. The symbol $E_{ij}$ names the two endpoints of the edge.

\begin{table}[!htbp]
\centering
\begin{tabularx}{\linewidth}{@{}lcY@{}}
\toprule
Pattern & Available arms & Remaining choices\\
\midrule
Vertex $V_i$ & $i$ & For either $h\ne i$, give up $h$ and the corresponding piece
of $T_i$.\\
\addlinespace
Edge $E_{ij}$ & $i$ or $j$ & Keep the tails on $i$ and $j$. The cut may give up
the whole third arm.\\
\bottomrule
\end{tabularx}
\caption{The three cuts offered by one probe. Each available arm provides one
prefix cut.}
\label{tab:cuts}
\end{table}

\begin{lemma}\label{lem:losses}
On a fixed arm of $N$ sites suppose that cut $m$, for $m=1,2,3$, keeps everything
except possibly a tail of size $a_m$ and a further set of size $b_m$. The
intersection loses at most
\[
  \min\{N,\ \max(a_1,a_2,a_3)+b_1+b_2+b_3\}
\]
sites on this arm.
\end{lemma}

\begin{proof}
A tail consists of the last sites in a fixed order. The longest of the three tails
therefore contains the other two. The three further sets add at most the sum of
their sizes, even when they overlap. At most $N$ sites can be lost on the arm.
\end{proof}

In particular, two prefix cuts on one arm keep at least the smaller prefix in
common. Giving up a whole arm corresponds to a tail of size $N$.

\begin{lemma}\label{lem:counting}
Given three probes with any of the above patterns on three ordered arms of $N$
sites each, one can choose one cut per probe so that at least $3N/2$ sites are
kept by all three.
\end{lemma}

\begin{proof}
For $N=0$ there is nothing to prove. Otherwise divide all sizes by $N$, so that
each arm has size $1$. Suppose that every choice keeps less than $3/2$ in common.
We count with Lemma~\ref{lem:losses}.

\emph{A shared arm.} Suppose that two probes share an available arm $i$. Let both
take their prefix cut there. This keeps both other arms and a prefix of size $s$
on $i$, where $s$ is the smaller prefix size.

If $i$ is also available to the third probe, then a third prefix cut there leaves
two whole arms. Suppose that the third probe has pattern $V_j$ with $j\ne i$ and
prefix size $t$. Its prefix cut keeps at least $1+t$ in common. Its cut that gives
up $i$ loses at most $t$ from the two whole arms and keeps at least $2-t$. These
two bounds have sum $3$, a contradiction.

The third probe must therefore have the edge pattern on the other two arms, with
prefix sizes $u$ and $v$. The prefix cut of size $\max(u,v)$ keeps at least
$1+s+\max(u,v)$ in common. The cut that keeps the two tails keeps at least
$2-u-v$. Both choices fail, and hence
\[
  s+\max(u,v)<\tfrac12,\qquad u+v>\tfrac12 .
\]
In particular,
\begin{equation}\label{eq:shared}
  s<\tfrac14,\qquad s<\min(u,v),
\end{equation}
because $\max(u,v)>1/4$ and $1/2-\max(u,v)<\min(u,v)$.

We distinguish four cases by the number of edge patterns.

\emph{No edges.} The three vertex patterns sit at three different arms, since a
shared arm would force the third pattern to be an edge. Let $t_i$ be the prefix
size at $i$. Taking all three prefix cuts shows that $t_0+t_1+t_2<3/2$.

Fix $h$. Let $V_h$ take its prefix cut and let the other two probes give up $h$.
The other two arms survive except possibly for one piece on each. These two pieces
must have total size more than $1/2$, since otherwise at least $3/2$ would
survive. Summing over $h$ counts both pieces of each prefix exactly once. Thus
$t_0+t_1+t_2>3/2$, a contradiction.

\emph{One edge.} If a vertex pattern sits at an endpoint of the edge, then those
two probes share an available arm and the third probe has a vertex pattern. This
was already ruled out. Both vertex patterns therefore sit at the opposite arm $i$.
Write their prefix sizes as $s\le t$. By~\eqref{eq:shared}, $s<1/4$.

For each endpoint $h$, let the edge take its prefix cut there and let both other
probes give up $h$. The other two arms lose at most the sum of two piece sizes on
$i$, so this sum exceeds $1/2$. Adding over both endpoints gives $s+t>1$.

Now fix either endpoint $h$. Let the probe with prefix size $t$ take its prefix cut
on $i$, let the probe with prefix size $s$ give up $h$, and let the edge take its
prefix cut at $h$. The other endpoint survives in full, and at most $s$ is lost
from the prefix of size $t$. We keep at least
\[
  1+t-s>2-2s>3/2,
\]
a contradiction.

\emph{Two edges.} Any two edges of a triangle share an endpoint, even if they
coincide. Hence two probes share an available arm. As shown above, the third probe
then cannot have a vertex pattern.

\emph{Three edges.} If the edges have a common endpoint, then three prefix cuts
there keep two whole arms. Otherwise the edges are all distinct, since a repeated
edge shares an endpoint with the third edge. They therefore form the triangle.
Among the six prefix sizes at endpoints take a smallest one, and choose the edge
that carries it. The other two edges share the opposite arm.
Applying~\eqref{eq:shared} to them gives a prefix size strictly smaller than both
sizes on the chosen edge. This contradicts minimality.
\end{proof}

\begin{proof}[Proof of Proposition~\ref{prop:construction}]
On the levels of Lemma~\ref{lem:levels},
Lemmas~\ref{lem:tilt}--\ref{lem:edge} provide three cuts for each probe. By
Lemma~\ref{lem:counting} we select one cut per probe so that the intersection
$C$ of the three halfplanes keeps at least $3N/2$ sites. The set $C$ is convex, and
each probe lies outside its own open halfplane. The sites are distinct by
Lemma~\ref{lem:coordinates}, so
\[
  \abs{P_n\cap C}\ge3N/2\ge3(n-6)/2 .
\]
The argument also covers $n\le6$, when the stated bound is not positive.
\end{proof}

\section{The upper bound for three probes}\label{sec:upper}

\subsection{Three intersection properties}\label{subsec:intersections}

\begin{lemma}\label{lem:majorities}
Let $P$ be finite and nonempty, let $r\ge1$, and let $T_1,\dots,T_{2r}$ be a list
of subsets of $P$ with $2\abs{T_i}>\abs P$ for all $i$. Repetitions are allowed.
Then some site belongs to at least $r+1$ of the listed subsets.
\end{lemma}

\begin{proof}
We have
\[
  \sum_{p\in P}\#\{i:p\in T_i\}=\sum_{i=1}^{2r}\abs{T_i}>r\abs P,
\]
so some $p$ is counted at least $r+1$ times.
\end{proof}

For $r=1,2,3$ the lemma gives the following properties of the convex hulls of such
subsets. They hold for lists, with repetitions allowed.
\begin{enumerate}
\item[(M1)] Every two members of the family have a common point.
\item[(M2)] Among every four, some three have a common point.
\item[(M3)] Among every six, some four have a common point.
\end{enumerate}

\begin{proposition}\label{prop:piercing}
Let $\cA$ be a finite family of nonempty compact convex sets in the plane that
satisfies \textup{(M1)}, \textup{(M2)} and \textup{(M3)} for lists with
repetitions. Then some three points pierce $\cA$.
\end{proposition}

\begin{proof}[Proof of Theorem~\ref{thm:three}(a) from
Proposition~\ref{prop:piercing}]
For $P=\varnothing$ take $Q=\varnothing$. Otherwise let $\cA$ consist of the convex
hulls of all $T\subseteq P$ with $2\abs T>\abs P$, indexed by $T$. By
Lemma~\ref{lem:majorities} it satisfies the hypotheses of the proposition. Let $Q$
be the resulting set of at most three points. If $C$ is convex and
$2\abs{P\cap C}>\abs P$, then $C$ contains $\conv(P\cap C)\in\cA$ and therefore
meets $Q$. This argument also covers open and unbounded sets $C$.
\end{proof}

Property (M3) cannot be omitted. Lee's fifteen
polygons~\cite[Propositions~3.1 and~3.2]{Lee} meet in pairs, and some three of
every four meet, but no three points pierce them.

\subsection{What comes from Lee}\label{subsec:lee}

The proof of Proposition~\ref{prop:piercing} follows the method of Lee~\cite{Lee}. The labeling by missed sets, the winding
cocycles and their unit sums over the coordinate spheres are in~\cite[\S2.2]{Lee}. The parity of the first three windings, the graph for choosing
signs, the uniqueness up to sign and the local square are in~\cite[\S2.3, Lemma~2.4 and equation~(2)]{Lee}. The comparison of
the diagonal with two coordinate restrictions, with values $0,-2,-2$, is in~\cite[\S\S2.3--2.4]{Lee}.

In an \emph{exceptional sextet} of labels no consistent choice of signs exists. Every four labels of such a sextet contain exactly two odd
triples by the proof of~\cite[Lemma~2.5]{Lee}. Lee removes this obstruction by multiplying the square by a modified fourth winding cocycle~\cite[Lemma~2.6 and
\S\S2.4--2.5]{Lee}. The new step here is the use of six majorities. By (M3) some four of any six labels have a common point, and then none of their four triples is odd. Hence no
exceptional sextet occurs, the square is closed by itself, and no fourth pin is needed. We give a self-contained proof with signed ray crossings and finite sums.

\subsection{A grid of placements}\label{subsec:grid}

Suppose for a contradiction that every triple of points misses some member of
$\cA$. For each unordered pair $A,B\in\cA$ fix a point
\[
  z_{AB}=z_{BA}\in A\cap B,
\]
including a choice $z_{AA}\in A$. For hulls of majorities one can even use sites.

Enclose the members of $\cA$ in the interior of a square $D=[-M,M]^2$. On $D^3$
use the maximum of the three Euclidean distances, one for each of the three
points. The placements that miss a given member form a relatively open set, and
these sets cover $D^3$. There is a $\delta>0$ such that on each relative
$\delta$-ball one member is missed throughout. Indeed, around each placement choose
a ball of radius $2\rho>0$ in one of the open sets. By compactness finitely many of
the concentric balls of radii $\rho$ cover $D^3$, and their smallest radius serves
as $\delta$.

Divide $D$ into an $n\times n$ grid of mesh $\eta$, where $2\eta<\delta$ and $\eta$
is less than the distance of every member of $\cA$ to the boundary of $D$. Write
$V$ for the set of grid vertices and $o$ for the lower left corner. A \emph{cell}
of $V$ consists of the four corners of one small square or of \emph{all} perimeter
vertices. In $V^2$ and $V^3$ take products of cells as cells. A list is
\emph{local} if its entries lie in a single cell.

A placement $a\in V^3$ has entries $p_1(a),p_2(a),p_3(a)$. To label $a$, replace
every perimeter entry by $o$ and choose a member $A_a$ of $\cA$ that is missed
throughout the $\delta$-ball about the resulting triple. Choose once per resulting
triple.

\begin{lemma}\label{lem:labels}
\textup{(i)} The label stays constant when one entry ranges over the perimeter and
the others are fixed. \textup{(ii)} Each closed small square incident to $p_j(a)$
misses $A_a$.
\end{lemma}

\begin{proof}
The first statement holds by construction. For a perimeter entry, the square lies
within distance $\eta$ of the boundary of $D$ and therefore misses every member of
$\cA$. For any other entry we may vary that entry alone throughout the square. It
moves by at most $\sqrt2\,\eta<\delta$ from the position used for labeling.
\end{proof}

\subsection{Signed sums on the grid}\label{subsec:chains}

A $k$-chain is a formal integer sum of local lists $[v_0,\dots,v_k]$. Repeated
entries are allowed. A $k$-cochain $f$ assigns an integer to each such list and is
extended to sums by linearity. Permutations carry no automatic sign. A cochain is
\emph{normalized} if it vanishes when two consecutive entries agree. Write
\[
  \partial[v_0,\dots,v_k]=\sum_{i=0}^k(-1)^i[v_0,\dots,\widehat v_i,\dots,v_k],
  \qquad(df)(u)=f(\partial u)
\]
for the boundary in positive degree and the coboundary, respectively. Put
$\partial[v]=0$. Each double deletion occurs twice with opposite signs, so
$\partial^2=0$ and $d^2=0$. A \emph{cocycle}, or closed cochain, satisfies $df=0$.

For each small square, with bottom row $a,b$ and top row $c,e$ from left to right,
take
\[
  [a,b,e]-[a,c,e].
\]
Let $J$ be the sum over the grid. Its boundary $\Gamma$ consists of the perimeter
edges, each written rightward or upward, with coefficient $+1$ on the bottom and
right and $-1$ on the top and left. The diagonals and the internal edges cancel.
Prepend $o$ to each edge of $\Gamma$ to obtain a sum $o\ast\Gamma$ of triangles.
They are all local because of the perimeter cell. For $2$-cochains $f$ define
\[
  Z=J-o\ast\Gamma,\qquad I(f)=f(Z).
\]

\begin{lemma}\label{lem:cycle}
We have $\partial Z=0$. Consequently $I(dg)=0$ for every $1$-cochain $g$.
\end{lemma}

\begin{proof}
Since $\partial[o,a,b]=[a,b]-[o,b]+[o,a]$ and $\partial\Gamma=0$, we have
$\partial(o\ast\Gamma)=\Gamma=\partial J$. The second statement is
$I(dg)=g(\partial Z)$.
\end{proof}

The extra triangles cap the grid to give a cycle.

\subsection{Three winding counts}\label{subsec:winding}

For each pin we count signed crossings of a ray by the triangle that three labels
determine.

\paragraph{The crossing rule.} For vectors $u,v$ put $\det(u,v)=u_1v_2-u_2v_1$. Call
a vector \emph{high} if its second coordinate is positive and \emph{low} otherwise.
Count crossings of the positive horizontal ray by
\[
  \chi(u,v)=
  \begin{cases}
  1,&u\text{ low},\ v\text{ high},\ \det(u,v)>0,\\
  -1,&u\text{ high},\ v\text{ low},\ \det(u,v)<0,\\
  0,&\text{otherwise}.
  \end{cases}
\]
When the height class changes, the segment from $u$ to $v$ crosses height zero at the
horizontal coordinate $\det(u,v)/(v_2-u_2)$. The convention at height zero takes care of
vertices on the ray. We have $\chi(v,u)=-\chi(u,v)$. Write
\[
  W(u,v,w)=\chi(u,v)+\chi(v,w)+\chi(w,u).
\]

\begin{lemma}\label{lem:crossing}
The crossing rule has the following properties.
\begin{enumerate}
\item[(i)] We have $\abs W\le1$. If $W=1$, then the three cyclic determinants
$\det(u,v)$, $\det(v,w)$ and $\det(w,u)$ are nonnegative and their sum is positive.
If $W=-1$, then they are nonpositive and their sum is negative.
\item[(ii)] If $W\ne0$, then the origin lies in the triangle $\conv\{u,v,w\}$.
\item[(iii)] In a convex set that avoids the origin, every polygonal path has the
same count as its chord.
\item[(iv)] Two translates of the same ordered triangle cannot have opposite nonzero
counts.
\end{enumerate}
\end{lemma}

\begin{proof}
(i) Along the closed path there is at most one upward and at most one downward
transition, so $\abs W\le1$. Let $W=1$. Rotate the list cyclically so that $u$ is
alone in its height class. The upward transition counts and the downward one does
not. Hence $\det(u,v),\det(w,u)\ge0$, and one of them is strictly positive. Use the
second coordinate of the identity
\begin{equation}\label{eq:identity}
  \det(v,w)\,u+\det(w,u)\,v+\det(u,v)\,w=0 .
\end{equation}
If $u$ is high, then the last two terms have nonpositive second coordinates, and
therefore $\det(v,w)\ge0$. If $u$ is low, then their sum has positive second
coordinate. This forces $u_2<0$ and $\det(v,w)>0$. Reversing the order handles
$W=-1$.

(ii) If $W\ne0$, divide the three coefficients in~\eqref{eq:identity} by their sum.
The result is a convex combination of $u,v,w$ that equals zero.

(iii) By (ii), $W(u,v,w)=0$ for $u,v,w$ in such a set, so
$\chi(u,v)+\chi(v,w)=\chi(u,w)$. Shorten the path one vertex at a time.

(iv) The sum $\det(v,w)+\det(w,u)+\det(u,v)=\det(v-u,w-u)$ is invariant under
translation, and its sign is the sign of a nonzero count by (i).
\end{proof}

When the origin is strictly inside the triangle, the three cyclic determinants have
the same strict sign, and exactly one height transition counts. We refer to (iii) as the \emph{chord rule}.

\paragraph{The triangles attached to labels.} Abbreviate $z_{A_aA_b}$ to $z_{ab}$.
On a local triple $a,b,c\in V^3$ put
\[
  t_j(a,b,c)=W(z_{ab}-r,\,z_{bc}-r,\,z_{ca}-r),\qquad r=p_j(a),\quad j=1,2,3 .
\]
Before the translation the three sides of the triangle lie in $A_b$, $A_c$ and
$A_a$, respectively. For a local edge $ab$ put $u=p_j(a)$ and $v=p_j(b)$. Define
$g_j(a,b)$ as the sum of $\chi$ over the three steps
\[
  z_{aa}-u\ \longrightarrow\ z_{ab}-u\ \longrightarrow\ z_{ab}-v
  \ \longrightarrow\ z_{bb}-v .
\]
The symmetry of the points $z$ gives $g_j(b,a)=-g_j(a,b)$.

\begin{lemma}\label{lem:cocycle}
If the $j$-th factor of a product cell is the perimeter cell, then $t_j=0$ on that
cell. If the $j$-th factor consists of the corners of a small square $S$, then on
that cell
\begin{equation}\label{eq:crossing}
  (dg_j)(a,b,c)=W(z_{ab}-r,\,z_{bc}-r,\,z_{ca}-r)\qquad\text{for every }r\in S,
\end{equation}
and in particular $t_j=dg_j$. On every cell $t_j$ is closed and alternating.
\end{lemma}

\begin{proof}
In the first case the triangle lies in the interior of $D$ while $r$ is on the
boundary, so $W=0$ by Lemma~\ref{lem:crossing}(ii).

In the second case every label in the product cell misses the whole square $S$, by
Lemma~\ref{lem:labels}(ii). Concatenate the paths for $ab$, $bc$ and $ca$. In the
middle step for $ab$ insert $z_{ab}-r$. This preserves the count by the chord rule
in $z_{ab}-S$. Make the other two insertions as well. The path between $z_{ca}-r$
and $z_{ab}-r$ now lies in
\[
  A_a-S=\{x-y:x\in A_a,\ y\in S\},
\]
a convex set that misses the origin. Replace this path by its chord, and do the
same at $b$ and $c$. What remains is the triangle in~\eqref{eq:crossing}.

On cells of the second kind $dt_j=0$ by $d^2=0$, and $t_j$ is alternating because
$g_j$ is antisymmetric. On cells of the first kind both properties hold because
$t_j=0$.
\end{proof}

The next lemma contains properties (iii) and (iv) of~\cite[\S2.2]{Lee}, proved here
by signed crossings.

\begin{lemma}\label{lem:meeting}
If the labels of a local triple have a common point, then all three $t_j$ vanish on
it. The $t_j$ are normalized. On every local triple the nonzero values among
$t_1,t_2,t_3$ have the same sign, and hence
\begin{equation}\label{eq:signs}
  \abs{t_j}\le1,\qquad\abs{t_j-t_k}\le1 .
\end{equation}
\end{lemma}

\begin{proof}
If the $j$-th factor of the cell is the perimeter cell, then $t_j=0$ by
Lemma~\ref{lem:cocycle}. Otherwise let $m$ be a common point of the three labels,
and split each side of the translated triangle at $m-r$. The chord rule applies,
because each of $A_a-r$, $A_b-r$ and $A_c-r$ is convex and misses the origin. The
resulting steps cancel in reverse pairs, so $t_j=0$. A triple with a repeated label
is covered, because every two members of $\cA$ meet. Hence the $t_j$ are
normalized. The three numbers $t_1,t_2,t_3$ are counts for translates of one
ordered triangle, so the last statement follows from
Lemma~\ref{lem:crossing}(i) and (iv).
\end{proof}

\paragraph{One turn on each coordinate grid.} Let $\iota_j$ insert a grid vertex in
slot $j$ and put $o$ in the other two slots. For a map $\phi$ that takes local lists
to local lists, $\phi^*f$ denotes the evaluation of $f$ after applying $\phi$ to
each entry.

\begin{lemma}\label{lem:unit}
We have
\begin{equation}\label{eq:unit}
  I(\iota_j^*t_j)=1 .
\end{equation}
Moreover $t_j=0$ wherever coordinate $j$ is held at $o$, and $t_1=t_2$ wherever the
first two coordinates agree.
\end{lemma}

\begin{proof}
The function $t_j$ vanishes on the cap of this grid. On its small squares it equals
$dg_j$, so the remaining sum is $(\iota_j^*g_j)(\Gamma)$. The cap is treated
separately, since~\eqref{eq:crossing} need not hold there.

All perimeter vertices of this coordinate grid have the same label $A$, by
Lemma~\ref{lem:labels}(i). On a perimeter edge from $u$ to $v$ the function $g_j$
therefore reduces to $\chi(z-u,z-v)$ for the fixed interior point $z=z_{AA}$. On the
bottom all these vectors are high, and on the top all are low. On the right all
have negative first coordinate, so that every crossing of height zero has negative
horizontal coordinate. These three sides contribute zero. On the left the first
coordinate is positive, so each step counts the change in the indicator of being
high. Read upward, the sum telescopes to $0-1=-1$. The coefficient of the left side
in $\Gamma$ is $-1$, and~\eqref{eq:unit} follows.

If coordinate $j$ is held at $o$, the $j$-th entries lie in the perimeter cell and
$t_j=0$. If the first two coordinates agree, then $t_1$ and $t_2$ are the same
count.
\end{proof}

\subsection{A signed product determined by parity}\label{subsec:signing}

The parity of the winding counts cancels the first two pins when they coincide. To
distinguish $0$ from $-2$ later, we have to recover integers from parities.

Put $h=(t_1+t_2+t_3)\bmod2$. Call a triple \emph{odd} if $h=1$ and \emph{even}
otherwise. We have $dh=0$ modulo two, and $h$ does not depend on the order of the
triple. Triples of labels with a common point are even by
Lemma~\ref{lem:meeting}. Properties (M2) and (M3) therefore give two facts about
every local list.
\begin{enumerate}
\item[(E1)] Among any four positions at least one triple is even.
\item[(E2)] Among any six positions there are four with \emph{all four} triples
even.
\end{enumerate}

Write $ijk$ for the ordered triple at positions $i,j,k$. A \emph{lift} on a list
assigns values $s(ijk)\in\{0,\pm1\}$ to triples of distinct positions, such that $s$
is alternating, $s\equiv h\pmod2$, and $ds=0$ on quadruples. Positions count as
distinct even if their entries coincide. It suffices to use increasing sublists,
since $h$ is independent of the order and $s$ extends by antisymmetry.

\begin{lemma}\label{lem:lift}
On every local list of five or six positions a lift exists, and it is unique up to
one common change of sign.
\end{lemma}

\begin{proof}
We use the graph of~\cite[Lemma~2.4]{Lee}. For six positions choose a root $r$
among four positions whose triples are all even. For five positions take any root.
On the remaining positions draw an edge $ij$ precisely when $h(rij)=1$. Since
$dh=0$,
\[
  h(ijk)=h(rij)+h(rjk)+h(rki)\pmod2 .
\]
A triple that does not contain the root is therefore odd exactly when it spans an
odd number of edges.

\emph{Structure of the graph.} A triangle in the graph would give four odd triples
together with $r$. Two disjoint edges with no edge joining them would also give
four odd triples, since any three of their endpoints would span exactly one edge.
Both are impossible by (E1). In particular at most one connected component has
edges, since edges in distinct components have no edge joining them.

\emph{The graph is bipartite.} The only possible odd cycle in a triangle-free graph
on at most five vertices is a $5$-cycle, and this requires six positions. But the
three other members of the chosen four are pairwise nonadjacent, and a $5$-cycle
has no independent set of size three. Thus (E2) rules out Lee's exceptional sextet.
Color each component by the parity of the distance from a fixed vertex. An edge
between equal colors would give an odd closed walk and hence an odd cycle, so this
coloring gives a bipartition.

\emph{Existence.} Orient all edges from one part to the other. Put $c(i,j)=1$ along
each oriented edge, $-1$ in reverse, and $0$ on nonadjacent pairs and on pairs that
contain $r$. Take
\begin{equation}\label{eq:lift}
  s(ijk)=c(i,j)+c(j,k)+c(k,i).
\end{equation}
Then $ds=0$ because $s=dc$, and the parity of $s$ agrees with $h$. A triple with two
edges has $s=0$, since those edges both enter or both leave their common vertex.
Hence $\abs s\le1$.

\emph{Uniqueness.} Given a lift, put $c(i,j)=s(rij)$ off the root and $0$ on pairs
with the root. The equation $ds=0$ recovers~\eqref{eq:lift}. The parity and the
bound on $s$ show that $c$ is $0$ on nonadjacent pairs and $\pm1$ on edges. Each
path with two edges spans an even triple, so its two contributions have sum zero,
and its middle vertex is a source or a sink. This determines all edge directions
from the direction of any one edge, because all edges lie in one component. If there
are no edges, then the lift is zero.
\end{proof}

To remove the ambiguity of the sign, we use the lift twice. On a local ordered
five-tuple, numbered $0,\dots,4$, define
\begin{equation}\label{eq:square}
  q(01234)=s(012)\,s(234).
\end{equation}
For cochains $f,g$ of degrees $k,l$ define the \emph{cup product}
\[
  (f\smile g)(v_0,\dots,v_{k+l})=f(v_0,\dots,v_k)\,g(v_k,\dots,v_{k+l}).
\]
Splitting the deletion sum at the shared position gives
$d(f\smile g)=df\smile g+(-1)^kf\smile dg$, where the two extra terms cancel.

\begin{lemma}\label{lem:qclosed}
The function $q$ is a well-defined integer $4$-cocycle on $V^3$. Wherever one lift
$s$ works throughout, $q=s\smile s$.
\end{lemma}

\begin{proof}
The common sign of the lift cancels in~\eqref{eq:square}. A lift on six positions
restricts to a lift on each of its six five-term faces. By uniqueness up to sign in Lemma~\ref{lem:lift} we
can compute all six values of $q$ with this same $s$. Therefore
\[
  dq(012345)=(ds)(0123)\,s(345)+s(012)\,(ds)(2345)=0
\]
on every six-tuple. No global choice of lift is needed.
\end{proof}

\subsection{Two computations of the same sum}\label{subsec:comparison}

For lists $u=[u_0,\dots,u_p]$ and $v=[v_0,\dots,v_l]$ form $u\times v$ by summing
over the paths from $(0,0)$ to $(p,l)$ with unit steps to the right or up. Each path
gives a list of vertices $(u_i,v_j)$ with sign $(-1)^m$, where $m$ counts the pairs
of steps in which a vertical step precedes a horizontal one. Extend this
bilinearly. For example,
\[
  [a,b]\times[x,y]=[ax,bx,by]-[ax,ay,by],\qquad ax=(a,x).
\]
All lists in the product are local when both factors are.

\begin{lemma}\label{lem:boundary}
We have
\begin{equation}\label{eq:boundary}
  \partial(u\times v)=(\partial u)\times v+(-1)^pu\times(\partial v).
\end{equation}
\end{lemma}

\begin{proof}
Deleting a vertex at a turn cancels against the path with those two steps
interchanged. All other deletions omit a vertex of one factor, including at the
endpoints. For an omitted horizontal index $i$ at height $j$, the deletion sign is
$(-1)^{i+j}$, and the removal of one horizontal step changes the sign of the path by
$(-1)^j$. This leaves $(-1)^i$. For an omitted vertical index $j$ at horizontal
index $i$, the sign of the path changes by $(-1)^{p-i}$. This leaves $(-1)^{p+j}$.
\end{proof}

On $V^2$ write
\[
  \lambda(x)=(x,o),\qquad\mu(x)=(o,x),\qquad\Delta(x)=(x,x).
\]
Each map takes a cell to a subset of a product cell. The next lemma is proved in
Subsection~\ref{subsec:identities}.

\begin{lemma}\label{lem:identities}
Let $F$ be a closed $2$-cochain on $V^2$. The sum on the diagonal equals the sum on
the two axes,
\begin{equation}\label{eq:diagonal}
  I(\Delta^*F)=I(\lambda^*F)+I(\mu^*F).
\end{equation}
If $F$ is also normalized, then the sum of its cup square is twice the product of
its axis sums,
\begin{equation}\label{eq:cup}
  (F\smile F)(Z\times Z)=2\,I(\lambda^*F)\,I(\mu^*F).
\end{equation}
\end{lemma}

\begin{proof}[Proof of Proposition~\ref{prop:piercing} from
Lemma~\ref{lem:identities}]
Group the first two coordinates of $V^3$ together. Sum $q$ over the third
coordinate to obtain a $2$-cochain $R$ on $V^2$,
\[
  R(u)=q(u\times Z)
\]
for each local triangle $u$ in $V^2$. It is closed: for a local list $v$ of
four terms, Lemma~\ref{lem:qclosed}, \eqref{eq:boundary} and $\partial Z=0$ give
\[
  (dR)(v)=q((\partial v)\times Z)=q(\partial(v\times Z))=0 .
\]
For $\ell=\lambda,\mu,\Delta$ put $\phi_\ell(x,z)=(\ell(x),z)$. Applying $\ell$ to
the first entry of each pair along a product path gives
\begin{equation}\label{eq:restrict}
  I(\ell^*R)=(\phi_\ell^*q)(Z\times Z).
\end{equation}

On each of these three copies of $V^2$ the restricted parity $\phi_\ell^*h$ has a
simple lift, listed in Table~\ref{tab:lifts}. For $R$ the two factors of $V^2$ are
the slots 1 and 2. For the axis sums of the lift in the table, the two factors are
the moving variable $x$ and slot 3. There $\lambda$ varies $x$ and $\mu$ varies $z$.
In each row $t_j$ abbreviates $\phi_\ell^*t_j$.

\begin{table}[!htbp]
\centering
\begin{tabular}{@{}cccrrr@{}}
\toprule
$\ell$ & $\phi_\ell(x,z)$ & Lift $s$ & $I(\lambda^*s)$ & $I(\mu^*s)$ &
$I(\ell^*R)$\\
\midrule
$\lambda$ & $(x,o,z)$ & $t_1-t_3$ & $1$ & $-1$ & $-2$\\
$\mu$ & $(o,x,z)$ & $t_2-t_3$ & $1$ & $-1$ & $-2$\\
$\Delta$ & $(x,x,z)$ & $t_3$ & $0$ & $1$ & $0$\\
\bottomrule
\end{tabular}
\caption{Lifts on the three restrictions and the resulting sums.}
\label{tab:lifts}
\end{table}

In the first two rows the winding for the fixed coordinate vanishes. Subtracting
$t_3$ gives the same parity as adding it, and~\eqref{eq:signs} keeps the difference
in $\{0,\pm1\}$. In the third row $t_1=t_2$, so their sum drops out modulo two. All
these lifts are closed and normalized. Their two axis sums follow
from~\eqref{eq:unit} and the vanishing of $t_j$ when coordinate $j$ is held at $o$.
For example, the first lift is $t_1$ on $(x,o,o)$ and $-t_3$ on $(o,o,z)$. The last
column follows from $\phi_\ell^*q=s\smile s$, \eqref{eq:cup}
and~\eqref{eq:restrict}.

Applying~\eqref{eq:diagonal} to $R$ gives
\[
  0=I(\Delta^*R)=I(\lambda^*R)+I(\mu^*R)=-2-2=-4,
\]
a contradiction. Hence some triple of points pierces $\cA$.
\end{proof}

\subsection{Proof of the two grid identities}\label{subsec:identities}

We separate a closed cochain into contributions from the axes and a coboundary,
which vanishes on cycles.

\paragraph{Path sums.} For a $1$-cochain $g$ on $V$ let $P_a(g)$ be its sum along the
path from $o$ to $a$ that goes right first and then up.

\begin{lemma}\label{lem:path}
If $dg=0$, then
\begin{equation}\label{eq:path}
  P_b(g)-P_a(g)=g(a,b)\qquad\text{for every local pair }a,b .
\end{equation}
\end{lemma}

\begin{proof}
Evaluating $dg(a,a,a)$ gives $g(a,a)=0$. The two increasing paths across a small
square give the same sum, since each gives the value on the diagonal. Exchanging
adjacent steps therefore allows any increasing path. From the lower left corner $u$
of a square to each corner $a$ we obtain $P_a(g)-P_u(g)=g(u,a)$. Now use
$dg(u,a,b)=0$. For perimeter vertices take increasing paths along the perimeter.
Each such sum equals $g(o,a)$, since all perimeter vertices belong to one cell. The
same argument with $u=o$ proves~\eqref{eq:path} there.
\end{proof}

\paragraph{Separating the two factors.} Let $F$ be closed as in
Lemma~\ref{lem:identities}. Write $ax=(a,x)$, with $a,b,c$ in one grid cell and
$x,y,z$ in another. Put
\[
  H_x(a,b,c)=F(ax,bx,cx),\qquad K_a(x,y,z)=F(ax,ay,az).
\]
Thus $H_o=\lambda^*F$ and $K_o=\mu^*F$. On a product of two edges put
\[
  M_{ab}(x,y)=F(ax,bx,by)-F(ax,ay,by).
\]
Write $M(x,y)$ for the $1$-cochain $(a,b)\mapsto M_{ab}(x,y)$. Let $d_h$ and $d_v$ be
the coboundaries in the first and the second factor separately.
Applying $F$ to~\eqref{eq:boundary} for an edge times a triangle and for a triangle
times an edge gives
\begin{equation}\label{eq:rectangles}
  d_vM_{ab}=K_b-K_a,\qquad d_hM(x,y)=H_x-H_y .
\end{equation}
Indeed, the two boundary evaluations are $K_b-K_a-d_vM_{ab}$ and
$d_hM(x,y)+H_y-H_x$, and both vanish because $F$ is closed.

\begin{lemma}\label{lem:separate}
There is a single $1$-cochain $U$ on $V^2$ with
\begin{equation}\label{eq:separate}
  F=G+dU,\qquad G(ax,by,cz)=H_o(a,b,c)+K_o(x,y,z).
\end{equation}
\end{lemma}

\begin{proof}
Put
\[
  \begin{aligned}
  B_a(x,y)&=P_a\bigl((i,j)\mapsto M_{ij}(x,y)\bigr),\\
  A_x(a,b)&=P_x\bigl(B_b-B_a-M_{ab}\bigr).
  \end{aligned}
\]
Summing the first identity in~\eqref{eq:rectangles} along the path to $a$ gives
$d_vB_a=K_a-K_o$ by telescoping. Thus $B_b-B_a-M_{ab}$ is closed, and~\eqref{eq:path}
gives
\begin{equation}\label{eq:primitive}
  A_y(a,b)-A_x(a,b)=B_b(x,y)-B_a(x,y)-M_{ab}(x,y).
\end{equation}
We also have $d_hA_x=H_x-H_o$, since applying $d_h$ under the sum that defines
$A_x$ cancels the terms with $B$ and leaves the sum of $-d_hM(i,j)=H_j-H_i$ along
the path to $x$.

For an edge that changes both coordinates we go first horizontally and then
vertically. Put
\[
  L(ax,by)=A_x(a,b)+B_b(x,y),\qquad T(ax,by)=F(ax,bx,by).
\]
Here $T$ measures the triangle between the path with two steps and the direct edge.
Expanding $dL$ and using~\eqref{eq:primitive} on $bc$ gives
\[
  \begin{aligned}
  (dL)(ax,by,cz)
  &=(d_hA_x)(a,b,c)+(d_vB_c)(x,y,z)\\
  &\qquad+A_y(b,c)-A_x(b,c)+B_b(x,y)-B_c(x,y)\\
  &=(H_x-H_o)(a,b,c)+(K_c-K_o)(x,y,z)-M_{bc}(x,y).
  \end{aligned}
\]
On the other hand,
\begin{equation}\label{eq:FdT}
  (F+dT)(ax,by,cz)=H_x(a,b,c)+K_c(x,y,z)-M_{bc}(x,y).
\end{equation}
To check~\eqref{eq:FdT}, fix any vertex $p$ of the product cell in question. On that
cell $E(u,v)=F(p,u,v)$ satisfies $dE=F$, because $F$ is closed. Substitute $dE$ for
$F$. Both sides become the sum of $E$ along
\[
  ax\longrightarrow bx\longrightarrow by\longrightarrow cy\longrightarrow cz
\]
minus its sum along $ax\longrightarrow cx\longrightarrow cz$. Subtracting the two
displayed identities gives~\eqref{eq:separate} with $U=L-T$.
\end{proof}

\begin{proof}[Proof of Lemma~\ref{lem:identities}]
Restrict~\eqref{eq:separate} to the diagonal. Restriction commutes with $d$, and $I$
vanishes on coboundaries by Lemma~\ref{lem:cycle}. Hence
\[
  I(\Delta^*F)=I(H_o)+I(K_o),
\]
which is~\eqref{eq:diagonal}.

For~\eqref{eq:cup} observe that $G$ is closed and that
\[
  F\smile F-G\smile G=d(U\smile F+G\smile U)
\]
by the product rule and~\eqref{eq:separate}. The right side vanishes on $Z\times Z$
by~\eqref{eq:boundary}. If $F$ is normalized, then so are $H_o$ and $K_o$. Consider
the six paths for a product of two triangles. If the first two steps of a path have
different directions, then each projected triple of the first three vertices
repeats a consecutive entry, and the first factor of $G\smile G$ vanishes. Only the
orders $HHVV$ and $VVHH$ remain, where $H$ and $V$ denote horizontal and vertical
steps. Both have positive sign, and each contributes $H_o$ on the first triangle
times $K_o$ on the second. Summing gives $2I(H_o)I(K_o)$, which is~\eqref{eq:cup}.
\end{proof}

This completes the proof of Theorem~\ref{thm:three}.

\section{More than three probes}\label{sec:beyond}

We outline how the two halves of the proof extend beyond three probes. The full proofs are in the appendices.

\subsection{Four and five probes, upper bounds: parities and a number modulo 16}\label{subsec:planupper}

\paragraph{Four probes.} We replace the sites by an absolutely continuous mass distribution
and work with a finite family of polygons, each containing more than $\FourUp$ of the total mass.
As the first probe choose a point $O$ maximizing the minimum mass of a closed halfplane containing it.
Each polygon missing $O$ lies in an open halfplane with $O$ on its boundary.
Choose one such halfplane for each polygon missing $O$ and order these polygons by the
directions of their halfplanes.
Call a triple \emph{bad} if the three polygons have no common point. If three more probes do not suffice,
then wherever we cut the circular order we find a chain of three bad triples, the last polygon of one triple
being the first of the next. Repetitions are allowed. This leads to five directions, the anchors, that bound the masses of all halfplanes
through $O$ (Figure~\ref{fig:anchors}). A winding argument modulo~$2$ gives a list
of seven polygons with constraints on its bad triples. An integer certificate rules out such a list.
De Berg and van Wordragen~\cite[Theorem~2.4]{BW} also use a central probe and groups of directions
in their proof of $\eps_4\le1/2$.

\paragraph{Five probes.} Label each grid placement by a missed hull of more than a $\FiveUp$ fraction
of the sites, assuming such a hull always exists. For each probe and each triple of nearby placements, count modulo two the short arcs between its separating directions that cross the upward vertical. Count opposite pairs as zero. Call a triple odd if these parities sum to one modulo~$2$.
On each grid simplex, with its nine placements numbered $0$ through $8$, assign a residue
modulo~$16$ that is odd exactly when the triples $012,234,456,678$ are all odd. Fix one probe at a corner and use
only the four moving probes to define the parities. Sum the residues with signs over
one representative of each orbit of simplices under permutations of the four moving probes.
The resulting sum $A$ is odd.

On ten neighboring placements the alternating sum over the ten deletions can be $8$ instead of $0$.
We now use all five probes, keeping the labels fixed and computing the parities anew for each
subset of probes. The subsets giving an error split into classes, each defined by four linear
equations in five bits and hence of even size. The errors cancel in the alternating sum over subsets.
When two probes coincide, pairing subsets leaves twice an alternating sum over subsets of four indices. Moving unused probes to the corner preserves the sum and kills the terms for proper subsets. Permuting only the three unpaired probes splits each original orbit into four, giving $2\cdot4A=8$ modulo~$16$.
Splitting the horizontal motion preserves this sum, yet on each simplex one probe then stays
on the boundary, forcing the sum to vanish (Figure~\ref{fig:fivec}).

\subsection{Four to nine probes, lower bounds: finite certificates}\label{subsec:planlower}

For six to nine probes each arm has two sites per level, one on each side, and the sideways
distance decreases as we move outward (Figure~\ref{fig:signed}). For four and five probes we use
different outer groups and add three inner groups near the center (Figure~\ref{fig:groups}).
Each probe offers several halfplanes. We record which sites each halfplane promises to keep.
The order along the arms restricts how these promises can change.

Each probe has one of finitely many types. For some lists of types we choose one halfplane per
probe directly. For the rest, integer certificates show that some choice keeps enough sites, up to
a bounded loss. Dividing by the number of sites and passing to
the limit gives the stated fractions. Lean and a separate Python program check the finite
inequalities by integer arithmetic.

\section{Two consequences for planar voting}\label{sec:voting}

Let $n$ voters have locations $v_1,\dots,v_n\in\RR^2$, possibly repeated.
Theorem~\ref{thm:three}(a) applies with voters counted by index. Indeed, for each
$T\subseteq\{1,\dots,n\}$ with $2\abs T>n$ take the hull of $\{v_i:i\in T\}$. The count
in Lemma~\ref{lem:majorities} applies to indices, and a shared index supplies a common
point of the corresponding hulls. By Proposition~\ref{prop:piercing} some $Q$ of size at
most three meets every convex region that contains a strict majority of the voters. For
$n=0$ we may choose any one point. For $n>0$ the whole plane forces
$Q\ne\varnothing$.

For a nonempty finite set $S$ of defending locations and a challenger $y$ define
\[
  D(y,S)=\{x:\norm{x-y}_2<\norm{x-w}_2\ \text{for all }w\in S\}.
\]
Expanding the squared distances gives
\[
  D(y,S)=\bigcap_{w\in S}\{x:2\langle w-y,x\rangle<\norm w_2^2-\norm y_2^2\}.
\]
This region is convex: for $y\notin S$ it is an intersection of open halfplanes, and for
$y\in S$ it is empty.

\subsection{Condorcet-winning sets}\label{subsec:election}

A set of candidates is \emph{Condorcet-winning} if no challenger is strictly preferred
to the entire set by a strict majority.

\begin{corollary}\label{cor:election}
For every nonempty finite set $\cC\subset\RR^2$ of candidates there is a nonempty set
$W\subseteq\cC$ of at most three candidates such that, for every $y\in\cC$,
\[
  \#\{i:\norm{v_i-y}_2<\norm{v_i-w}_2\ \text{for every }w\in W\}\le\lfloor n/2\rfloor .
\]
Thus $W$ is a Condorcet-winning set. If at least three candidates are available, then
$W$ can be enlarged to size three.
\end{corollary}

\begin{proof}
We use the nearest-candidate reduction of de Azevedo and
Hennebelle~\cite[Lemma~5.4]{AH}. They explicitly anticipated this consequence of the
threshold $1/2$~\cite[p.~15]{AH}. For each $q\in Q$ choose a nearest candidate
$w(q)\in\cC$, resolving ties arbitrarily, and put $W=\{w(q):q\in Q\}$. For every
$y\in\cC$ and every $q\in Q$,
\[
  \norm{q-w(q)}_2\le\norm{q-y}_2 .
\]
Consequently $D(y,W)$ misses $Q$. It is convex, so it contains at most
$\lfloor n/2\rfloor$ voters. Adding candidates to $W$ can only shrink this region.
\end{proof}

\subsection{The discrete Voronoi game}\label{subsec:game}

Under the rules of the game~\cite[p.~1]{BW}, the first player places all three points
before the second chooses one different point. The nearer player wins each voter, and
ties go to the first player.

\begin{corollary}\label{cor:game}
In the planar one-round discrete Voronoi game with the $L_2$ metric, the first player
can place three distinct points and win at least $\lceil n/2\rceil$ voters against every
single reply. This answers the main open problem of de Berg and van
Wordragen~\cite[p.~18]{BW}, who asked whether fewer than four points can guarantee half
of the voters.
\end{corollary}

\begin{proof}
De Azevedo and Hennebelle~\cite[Proposition~5.2]{AH} reduce the game to weak nets for
every norm on the plane. Here we need only the Euclidean case. We use the weak-net
strategy of Banik, De Carufel, Maheshwari and Smid~\cite{BDMS}. The first player extends
$Q$ to a set $S$ of exactly three points by adding arbitrary distinct locations as
needed. For any reply $y\notin S$, the second player wins exactly the voters in
$D(y,S)$. This convex set misses every $w\in S$, since $\norm{w-w}_2=0$. It therefore
misses $Q$ and contains at most $\lfloor n/2\rfloor$ voters. The first player wins at
least $n-\lfloor n/2\rfloor=\lceil n/2\rceil$.
\end{proof}

\section{Formal verification}\label{sec:lean}

The Lean proofs, the certificates and the programs that check them are available at
\begin{center}
\url{https://github.com/WenkunHe/weak-nets-lean}.
\end{center}
Each directory in Table~\ref{tab:targets} lies under \lean{WeakNets/} and contains
\lean{Statement.lean} and \lean{Proof.lean}. The certificates and their three checkers
are in \lean{certificates/}. The repository also contains the proofs for~\cite{HeB}. We used Lean 4.37.1 and Mathlib v4.37.1.
For each row, \lean{Axioms.lean} checks the theorem type and prints the same three axioms,
\lean{propext}, \lean{Classical.choice} and \lean{Quot.sound}.

\begin{table}[!htb]
\centering
\footnotesize
\begin{tabularx}{\linewidth}{@{}lY@{}}
\toprule
Directory & Statement verified\\
\midrule
\lean{ThreeLower} & No $\eps<1/2$ is admissible for three probes.\\
\lean{ThreeUpper} & For every finite $P$, some set of at most three points meets every convex set containing more than half of $P$.\\
\lean{ThreeValue} & The number $1/2$ is the least admissible constant for three probes.\\
\lean{Condorcet} & For voters counted by index and a nonempty finite set of candidates, some set of at most three candidates satisfies the inequality in Corollary~\ref{cor:election}.\\
\lean{FourUpper} & The constant $6/13$ is admissible for four probes.\\
\lean{FiveUpper} & The number $5/12$ is admissible for five probes.\\
\lean{FourLower} & No $\eps<4/9$ is admissible for four probes.\\
\lean{FiveLower} & No $\eps<2/5$ is admissible for five probes.\\
\lean{SixSevenLower} & No $\eps<5/14$ is admissible for six probes, and no $\eps<149/450$ for seven.\\
\lean{EightNineLower} & No $\eps<11/36$ is admissible for eight probes, and no $\eps<5/18$ for nine.\\
\bottomrule
\end{tabularx}
\caption{Statements verified in Lean.}
\label{tab:targets}
\end{table}

For lower bounds the table usually lists inadmissible thresholds. We pass to bounds on $\eps_k$
in the text. The recurrence calculations in Appendix~\ref{sec:twenty} and Corollary~\ref{cor:game} are outside the list.

The formal election statement allows an empty winning set only when there are no voters.
The five-probe proofs differ in the finite upper-bound check and in the number of sites
for the lower bound ($30(n+135)$ in Lean and $30n$ here). Lean checks the formal proofs.
It does not check the written proofs or the attributions.

\section{Acknowledgments and research workflow}\label{sec:workflow}

The results were obtained by one human author and two AI systems. Figure~\ref{fig:harness} shows the workflow.
The statements in Table~\ref{tab:targets} were accepted only after their Lean proofs had passed the gate.

\begingroup
\let\workflowfigure\figure
\renewcommand{\figure}[1][]{\workflowfigure[H]}
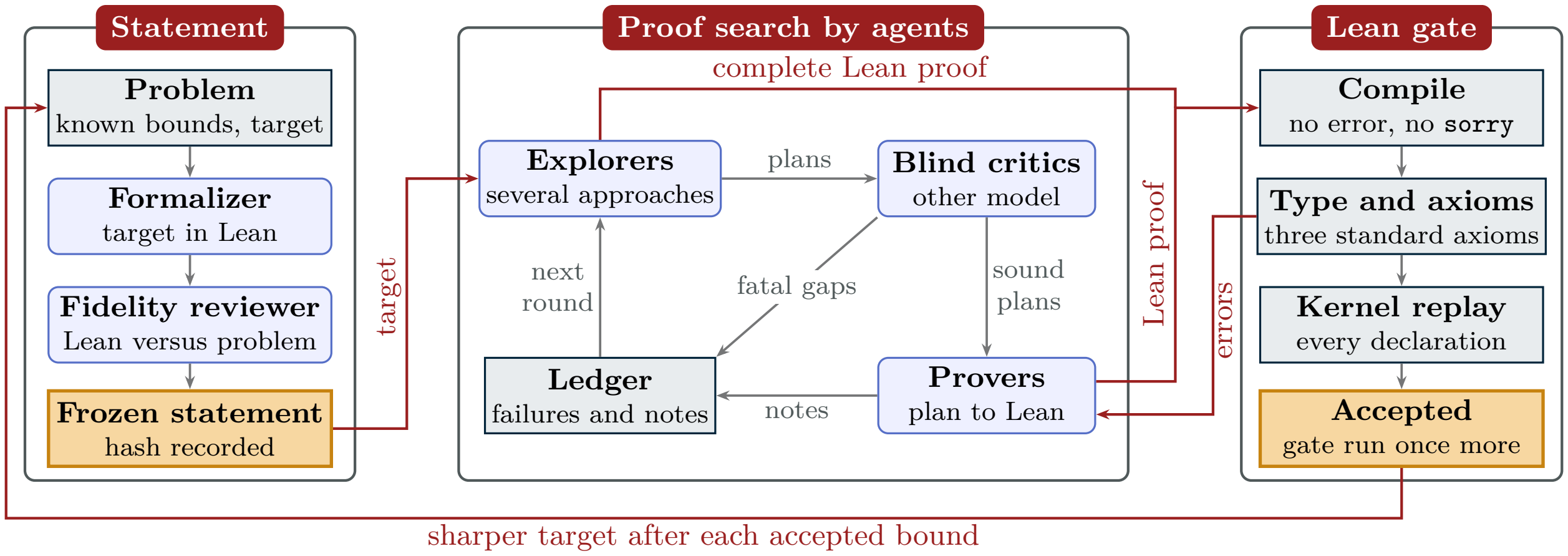
\begin{figure}[!t]
\centering
\makebox[\textwidth][c]{\begin{tikzpicture}[font=\footnotesize, line width=0.6pt,
  panel/.style={draw=hSlate, line width=0.8pt, rounded corners=3pt},
  banner/.style={fill=hCard, text=white, font=\footnotesize\bfseries, rounded corners=3pt,
    inner xsep=4.5pt, inner ysep=2pt, text height=1.6ex, text depth=0.45ex},
  box/.style={draw=hNavy!85!black, rounded corners=3pt, align=center, inner sep=2pt, minimum height=0.8cm},
  agent/.style={box, fill=hPeri!13, draw=hPeri!70!hNavy, minimum width=2.3cm},
  tool/.style={box, sharp corners, fill=hNavy!9, minimum width=3.0cm},
  goal/.style={box, sharp corners, fill=hGold!40, draw=hGold!85!black, line width=1pt, minimum width=3.0cm},
  note/.style={font=\scriptsize, text=hSlate, inner sep=1.5pt, align=center},
  rnote/.style={note, font=\footnotesize, text=hCard},
  arr/.style={->, draw=hGrey!85!black, line width=0.7pt, >={Stealth[length=4pt]}},
  rarr/.style={arr, draw=hCard, line width=0.8pt}]
  \draw[panel] (0,-0.2) rectangle (3.5,4.6);
  \draw[panel] (4.6,-0.2) rectangle (11.7,4.6);
  \draw[panel] (12.9,-0.2) rectangle (16.3,4.6);
  \node[banner] at (1.75,4.6) {Statement};
  \node[banner] at (8.15,4.6) {Proof search by agents};
  \node[banner] at (14.6,4.6) {Lean gate};
  \node[tool] (prob) at (1.75,3.75) {\textbf{Problem}\\[-1pt]{\scriptsize known bounds, target}};
  \node[agent, minimum width=3.0cm] (form) at (1.75,2.6) {\textbf{Formalizer}\\[-1pt]{\scriptsize target in Lean}};
  \node[agent, minimum width=3.0cm] (fid) at (1.75,1.45) {\textbf{Fidelity reviewer}\\[-1pt]{\scriptsize Lean versus problem}};
  \node[goal] (frozen) at (1.75,0.35) {\textbf{Frozen statement}\\[-1pt]{\scriptsize hash recorded}};
  \draw[arr] (prob) -- (form);
  \draw[arr] (form) -- (fid);
  \draw[arr] (fid) -- (frozen);
  \node[agent] (expl) at (6.1,3.0) {\textbf{Explorers}\\[-1pt]{\scriptsize several approaches}};
  \node[agent] (crit) at (10.2,3.0) {\textbf{Blind critics}\\[-1pt]{\scriptsize other model}};
  \node[agent] (prov) at (10.2,0.7) {\textbf{Provers}\\[-1pt]{\scriptsize plan to Lean}};
  \node[tool, minimum width=2.3cm] (ledg) at (6.1,0.7) {\textbf{Ledger}\\[-1pt]{\scriptsize failures and notes}};
  \draw[arr] (expl) -- node[note, above] {plans} (crit);
  \draw[arr] (crit) -- node[note, right] {sound\\plans} (prov);
  \draw[arr] (prov) -- node[note, below] {notes} (ledg);
  \draw[arr] (ledg) -- node[note, left] {next\\round} (expl);
  \draw[arr] (crit.south west) -- node[note, fill=white] {fatal gaps} (ledg.north east);
  \node[tool] (comp) at (14.6,3.75) {\textbf{Compile}\\[-1pt]{\scriptsize no error, no \texttt{sorry}}};
  \node[tool] (axio) at (14.6,2.6) {\textbf{Type and axioms}\\[-1pt]{\scriptsize three standard axioms}};
  \node[tool] (repl) at (14.6,1.45) {\textbf{Kernel replay}\\[-1pt]{\scriptsize every declaration}};
  \node[goal] (acc) at (14.6,0.35) {\textbf{Accepted}\\[-1pt]{\scriptsize gate run once more}};
  \draw[arr] (comp) -- (axio);
  \draw[arr] (axio) -- (repl);
  \draw[arr] (repl) -- (acc);
  \draw[rarr] (frozen.east) -- (4.05,0.35) |- (expl.west);
  \node[rnote, rotate=90, anchor=south] at (4.05,1.75) {target};
  \draw[rarr] (prov.east|-0,0.85) -- (12.2,0.85) |- (comp.west);
  \draw[draw=hCard, line width=0.8pt] (expl.north) -- (6.1,3.95) -- node[rnote, above] {complete Lean proof} (11.4,3.95) -- (12.2,3.95) -- (12.2,3.75);
  \node[rnote, rotate=90, anchor=south] at (12.2,2.2) {Lean proof};
  \draw[rarr] (axio.west) -- (12.6,2.6) |- (prov.east|-0,0.5);
  \node[rnote, rotate=90, anchor=north] at (12.6,1.5) {errors};
  \draw[rarr] (acc.south) -- (14.6,-0.6) -- node[rnote, below] {sharper target after each accepted bound} (-0.2,-0.6) |- (prob.west);
\end{tikzpicture}}
\caption{The workflow that produced the proofs. An agent writes the target in Lean, and an agent of the other model
compares it with the problem before it is frozen. In each round several explorers can work in parallel. Their plans are
refereed without the name of the author, and provers turn sound plans into Lean. An explorer that already has a complete
Lean proof sends it to the gate directly. The gate is a fixed program and contains no language model. Only its verdict
decides whether a bound is accepted. Lavender boxes are agents, run with GPT-6.3 Astra or Claude Opus~5.6.}
\label{fig:harness}
\end{figure}

\endgroup

\begin{itemize}
\item \emph{Wenkun He} chose the problem and directed the research.
\item \emph{GPT-6.3 Astra} (OpenAI) found the constructions and certificates for the lower bounds, the upper bound
for five probes, and parts of the upper bounds for three and four probes. It wrote most of the Lean proofs.
\item \emph{Claude Opus 5.6} (Anthropic) completed the upper bound for three probes and its formalization. It found the winding argument and the certificate for
$\eps_4\le\FourUp$. It wrote parts of the Lean proofs of $\eps_4\le\FourUp$ and $\eps_5\le\FiveUp$ and drafted the manuscript.
\end{itemize}

We are indebted to earlier work. Dohyeon Lee's proof of the planar $(4,3)$
theorem is the basis of Section~\ref{sec:upper}. The reduction of Gabriel de Azevedo and
Ulysse Hennebelle gives Corollary~\ref{cor:election}.

\appendix

\section{Four probes, upper bound}\label{sec:four}

In this appendix we prove $\eps_4\le6/13$. We first reduce to a finite family of heavy polygons for a mass distribution. The first probe $O$ has maximal halfspace depth. For each polygon missing $O$ we choose an open halfplane that contains it and has $O$ on its boundary. We order these halfplanes by direction. If three further probes do not suffice, five directions, called \emph{anchors}, give bounds on the masses of all halfplanes through $O$
(Subsection~\ref{subsec:anchors}). A winding argument gives seven convex sets with a prescribed pattern of triples without a common point
(Subsection~\ref{subsec:sevenlist}). A finite check with integers shows that seven such sets cannot all contain more than $6/13$ of the mass
(Subsection~\ref{subsec:finitecheck}).

\subsection{A smooth version}\label{subsec:smooth}

We replace each site by a small cloud. Then lines have mass zero, and the mass of a halfplane varies continuously. The total mass is $65$, so
the threshold is the integer $30=\frac6{13}\cdot65$.

A \emph{mass distribution} is a Borel measure $\mu$ on $\RR^2$, absolutely continuous with respect to Lebesgue measure, with total mass $65$ and positive mass on every nonempty open set. A \emph{heavy polygon} is the convex hull $K$ of a finite set with $\mu(K)>30$.

\begin{proposition}\label{prop:smooth}
Let $\mu$ be a mass distribution, and let $\mathcal F$ be a finite family of heavy polygons. Then some four points meet all members of $\mathcal F$.
\end{proposition}

\begin{proof}[Proof of $\eps_4\le6/13$ from Proposition~\ref{prop:smooth}]
Let $P$ be a set of $n\ge1$ sites. For $\rho>0$ and each $S\subseteq P$ with $13\abs S>6n$, let $S^\rho=\conv S+[-\rho,\rho]^2$. Fix a probability measure $\nu$ with a
positive density on the plane, and choose $R$ such that $[-R,R]^2$ has $\nu$-mass larger than $1-\frac1{14n}$. Let $\mu_\rho$ be the sum over $x\in P$ of
$\frac{65}n$ times the image of $\nu$ under $y\mapsto x+\frac\rho Ry$. This is a mass distribution. For each such $S$ we have $13\abs S\ge6n+1$ and
\[
  \mu_\rho(S^\rho)\ge\frac{65\abs S}n\Bigl(1-\frac1{14n}\Bigr)\ge\frac{5(6n+1)}n\Bigl(1-\frac1{14n}\Bigr)=30+\frac{40n-5}{14n^2}>30 .
\]
By the proposition some four points meet all these polygons $S^\rho$. For $\rho\le1$ the polygons lie in a fixed compact set, and we may move every point that meets none of
them to a fixed site. Pass to a sequence $\rho\downarrow0$ along which the ordered quadruple converges, and let $Q$ be the set of the four coordinate limits. For each such $S$, some coordinate belongs to $S^\rho$ infinitely often. Its limit lies in the closed set $\conv S$. Every convex set with more than $\frac{6n}{13}$ sites contains such a hull $\conv S$, so it meets $Q$. For
$P=\varnothing$ take $Q=\varnothing$.
\end{proof}
\subsection{The deepest point}\label{subsec:deepest}

For the rest of this appendix $\mu$ and $\mathcal F$ are fixed. For a point $z$ and an angle $\theta$ let $H_\theta(z)$ be the open halfplane of all points whose direction from $z$ has an angle in $(\theta,\theta+\pi)$. The indicator of $H_\theta(z)$ varies continuously off its boundary, so dominated convergence gives continuity of $\mu(H_\theta(z))$ in $(z,\theta)$. The minimum over $0\le\theta\le2\pi$ is therefore continuous and positive. It tends to zero as $\norm z\to\infty$, since the outward halfplane at $z\ne0$ misses the disk of radius $\norm z$ about the origin. Thus the minimum attains a maximum $d$. Fix a point $O$ where it is attained, and write $H_\theta=H_\theta(O)$.

\begin{lemma}\label{lem:halfturns}
Every interval $[\theta_0,\theta_0+\pi]$ contains some $\theta$ with $\mu(H_\theta)=d$.
\end{lemma}

\begin{proof}
Suppose that $[\theta_0,\theta_0+\pi]$ contains none. Let $v$ be the unit vector with angle $\theta_0$, and put $z=O-\delta v$ with a small $\delta>0$. By compactness
$\mu(H_\theta(z))>d$ for all $\theta\in[\theta_0,\theta_0+\pi]$. For $\theta_0+\pi<\theta<\theta_0+2\pi$ the halfplane $H_\theta(z)$ contains $H_\theta$ and an open strip next to it, so again
$\mu(H_\theta(z))>d$. This contradicts the choice of $O$.
\end{proof}

\paragraph{Positions.} We measure angles at $O$ by mass. For $0\le\theta\le2\pi$ let $M(\theta)$ be the mass of the sector of all directions with an angle in $[0,\theta)$, and extend $M$ by
$M(\theta+2\pi)=M(\theta)+65$. This is an increasing homeomorphism of $\RR$. We call $M(\theta)$ the \emph{position} of the direction $\theta$. Let
$f$ be the map with $f(M(\theta))=M(\theta+\pi)$. It is continuous and increasing, and
\begin{equation}\label{eq:antipode}
  f(f(s))=s+65,\qquad f(s+65)=f(s)+65 .
\end{equation}
The positions of the direction of a point $x\ne O$ are called the \emph{lifts} of $x$. Consecutive lifts differ by $65$. The definition of $M$ gives, for $s\le s'$,
\begin{equation}\label{eq:lifts}
  \int\#\{\text{lifts of }x\text{ in }[s,s')\}\,d\mu(x)=s'-s .
\end{equation}
The \emph{cap} at $s$ is the set of all points with a lift in $[s,f(s))$. For $s=M(\theta)$ it consists of $H_\theta$ and a set of mass zero, so its mass is $f(s)-s$. This mass is at least $d$, and at $f(s)$ this says $s+65-f(s)\ge d$. Hence
\begin{equation}\label{eq:capmass}
  d\le f(s)-s\le65-d\qquad\text{for all }s .
\end{equation}
We call $s$ a \emph{minimum} if $f(s)-s=d$. By Lemma~\ref{lem:halfturns} every interval $[s,f(s)]$ contains a minimum.

\paragraph{Labels.} A \emph{label} is a member of $\mathcal F$ that does not contain $O$. By strict separation it is contained in some $H_\theta$. We fix one such $\theta$ for each label and call $M(\theta)$ its
\emph{start}. The start may be changed by multiples of $65$. If three points meet all labels, then $O$ and these points prove Proposition~\ref{prop:smooth}. So we assume from now on that
\begin{equation}\label{eq:nothree}
  \text{no three points meet all labels},
\end{equation}
and derive a contradiction. To \emph{cut} at $c\in\RR$ means to choose all starts in $[c,c+65)$.

\subsection{Chains of bad triples}\label{subsec:badchains}

Three labels $K_1,K_2,K_3$ with starts $s_1\le s_2\le s_3$ form a \emph{bad triple} if $K_1\cap K_2\cap K_3=\varnothing$. A \emph{chain} of $r$ bad triples consists of labels
$K_1,\dots,K_{2r+1}$ with starts $s_1\le\dots\le s_{2r+1}$ such that $(K_1,K_2,K_3)$, $(K_3,K_4,K_5)$, \dots, $(K_{2r-1},K_{2r},K_{2r+1})$ are bad. A chain of length zero consists of one label. Repetitions are allowed. After a cut each occurrence of a label uses the same start. Ties may occur in either order, and we count labels and caps with multiplicity.

\begin{lemma}\label{lem:chaingroups}
Let $r\ge1$, and choose the start of each label in a set $\mathcal G$. If $\mathcal G$ contains no chain of $r$ bad triples, then $r$ points meet all members of $\mathcal G$. In particular, after a cut at any $c$ there is a
chain of three bad triples.
\end{lemma}

\begin{proof}
Put a label into group $j$ if $j$ is the largest number of bad triples in a chain in $\mathcal G$ that ends with it. Then $0\le j<r$. If the first member of a bad triple is in group $j$, then the triple
extends a chain of $j$ bad triples, and its last member is in a later group. So no group contains a bad triple, and every three members of a group have a common point. By Helly's theorem one point
meets the whole group. The last statement follows from~\eqref{eq:nothree}.
\end{proof}

\begin{lemma}\label{lem:chainmass}
Order the labels by their starts $s_1\le s_2\le\dots$.
\begin{enumerate}
\item[(i)] A bad triple satisfies $\sum_{i=1}^3\mu(K_i)\le(f(s_2)-s_2)+(f(s_3)-s_1)$, and consequently
\begin{equation}\label{eq:longtriple}
  f(s_3)-s_1>25+d .
\end{equation}
\item[(ii)] A chain of three bad triples with $f(s_1)\le s_5$ satisfies
\[
  \sum_{i=1}^7\mu(K_i)\le\sum_{i=2,4,6}(f(s_i)-s_i)+(f(s_7)-s_1)+\max(0,\,f(s_3)-s_7).
\]
\end{enumerate}
\end{lemma}

\begin{proof}
We prove (ii). The proof of (i) is the same with $\{1,3\}$ in place of $\{1,3,5,7\}$. Let $x\ne O$ and $J=\{i\text{ odd}:x\in K_i\}$. For $i\in J$ let $\xi_i$ be the lift of $x$ in $[s_i,f(s_i))$. If $i<j$, then $\xi_i\le\xi_j$,
because $\xi_j\le\xi_i-65$ would give $\xi_j<f(s_i)-65<s_i\le s_j$. All $\xi_i$ lie in $[s_1,f(s_7))$. So $\abs J$ is at most the number of lifts in this interval plus the
number of consecutive elements $i<j$ of $J$ with $\xi_i=\xi_j$.

Consider such a pair. If $j=i+2$, then $s_{i+1}\le\xi_i<f(s_{i+1})$. So $x$ lies in the cap at $s_{i+1}$, but not in $K_{i+1}$, because the triple is bad. If $j>i+2$, then $(i,j)=(3,7)$, because
$\xi_1<f(s_1)\le s_5$. In this case $\xi_3$ lies in $[s_7,f(s_3))$. Therefore the number of all $i$ with $x\in K_i$ is at most the number of caps at $s_2,s_4,s_6$ that contain $x$, plus the numbers of lifts in $[s_1,f(s_7))$ and, if $s_7<f(s_3)$, in
$[s_7,f(s_3))$. Integrate and use~\eqref{eq:lifts}.

For~\eqref{eq:longtriple} use $\mu(K_i)>30$ and~\eqref{eq:capmass}.
\end{proof}

From now on put $d=26+a$. Then~\eqref{eq:capmass} and~\eqref{eq:longtriple} say that all caps have mass between $26+a$ and $39-a$ and that $f(s_3)-s_1>51+a$ for every bad triple.

\begin{lemma}\label{lem:threeminima}
We have $-1<a<\frac23$. After a shift of all positions there are a number $x\in(-1,a)$ and minima $0$, $v=26+x$ and $p_0$ with $39-a<p_0<f(v)=52+x+a$.
\end{lemma}

\begin{proof}
Suppose that $a\ge\frac23$. Shift the positions such that $0$ is a minimum, cut at $0$, and take a chain of three bad triples. We have $f(s_3)>s_1+51+a$ and
$s_3\ge f(s_3)-39+a$, and hence $f(s_5)>s_3+51+a>s_1+63+3a\ge s_1+65=f(f(s_1))$. So $s_5>f(s_1)$, and in the same way $s_7>f(s_3)$. Moreover $s_1\ge0$ and $f(s_7)\le f(65)=91+a$. Lemma~\ref{lem:chainmass}(ii)
gives $210<3(39-a)+91+a=208-2a$, a contradiction.

Now let $a<\frac23$, and let $Z$ be the closed set of minima. Let $z_1\in Z$, and let $z_2$ be the largest element of $Z$ in $[z_1,f(z_1)]$. The cap at $f(z_1)$ has mass $39-a>d$, so $f(z_1)\notin Z$ and
$z_2<f(z_1)$. If $z_2=z_1$, then for small $\delta>0$ the element of $Z$ in $[z_1+\delta,f(z_1+\delta)]$ is larger than $f(z_1)$, and $\delta\to0$ gives $f(z_1)\in Z$. So $z_1<z_2$. Let $z_3$ be the largest
element of $Z$ in $[z_2,f(z_2)]$. Then $z_2<z_3<f(z_2)$ as before, and $z_3>f(z_1)$ by the choice of $z_2$, which means $f(z_3)>z_1+65$. So the three gaps $z_2-z_1$, $z_3-z_2$ and $z_1+65-z_3$ are
smaller than $d$.

Suppose that no gap exceeds $25$. Cut at $z_1$ and divide the labels into three groups according to the starts in $[z_1,z_2)$, $[z_2,z_3)$ and $[z_3,z_1+65)$. A bad triple in one group would satisfy $f(s_3)-s_1\le d+25=51+a$, which is impossible.
So one point meets each group, against~\eqref{eq:nothree}. Hence some gap is larger than $25$. Shift its left end to $0$. Its right end is $v=26+x$ with $-1<x<a$, and $p_0$ is
the third minimum. The other two gaps are $p_0-v<26+a$ and $65-p_0<26+a$.
\end{proof}

\subsection{A long cap}\label{subsec:longcap}

The five anchors will be starts of caps with small mass. By~\eqref{eq:antipode} the cap at $f(s)$ has small mass when the cap at $s$ has large mass. The following lemma provides such an $s$.

\begin{lemma}\label{lem:longcap}
Let $A_0,A_2$ be minima, let $A_2\le A_3\le A_4$ and $3-a\le\kappa<4$, and suppose that
\begin{gather*}
  A_0+25\le A_2\le f(A_0),\qquad A_2+25\le A_4\le f(A_2),\qquad 40+a-\kappa\le A_3-A_0\le40,\\
  A_0+65\le f(A_3)\le A_4+15,\qquad f(A_4)\le A_2+51+\kappa .
\end{gather*}
Then $f(s)-s>39-\kappa$ for some $s\in[A_3,A_4]$.
\end{lemma}

\begin{proof}
Suppose that $f(s)-s\le39-\kappa$ for all $s\in[A_3,A_4]$. We show that one point meets a first class of labels and two points meet all others, against~\eqref{eq:nothree}. Note that $f(A_2)\le A_0+52+2a$ and
$A_4<A_0+65\le f(A_3)$. Let $q=f(A_3)-A_4$, let $Q$ be the set of points with a lift in $[A_4,f(A_3))$, and put $\lambda=\frac12(q+9-\kappa)$.
Since $0<q\le15$, we have
\begin{equation}\label{eq:lambda}
  0<\lambda\le\tfrac{21+a}2<11+a\qquad\text{and}\qquad3\lambda>2q .
\end{equation}

\emph{The first class.} Cut at $A_0$. Let $\mathcal V$ be the set of labels with a start in $[A_3,A_4)$. Their caps contain $Q$ and have mass at most $39-\kappa$, so
\begin{equation}\label{eq:onQ}
  \mu(K\cap Q)>30-(39-\kappa-q)=2q-2\lambda\qquad\text{for }K\in\mathcal V .
\end{equation}
The first class consists of all labels $K$ with a start in $[A_2,A_0+65)$ that belong to $\mathcal V$ or satisfy $\mu(K\cap Q)>\lambda$. Suppose that it contains a bad triple. If at most one member belongs to $\mathcal V$, then the
three masses $\mu(K_i\cap Q)$ have a sum larger than $2q$ by~\eqref{eq:lambda} and~\eqref{eq:onQ}, and the three labels have a common point in $Q$. If at least two members belong to $\mathcal V$, then $K_2\in\mathcal V$, and Lemma~\ref{lem:chainmass}(i) gives
$f(s_3)-s_1>90-(39-\kappa)=51+\kappa$. But either $s_1\ge A_3$ and $s_3<A_0+65$, or $s_1\ge A_2$ and $s_3<A_4$. In both cases $f(s_3)-s_1\le51+\kappa$ by the assumptions, since
$f(A_0+65)=A_0+91+a$. So there is no bad triple, and one point meets the first class.

\emph{The second class} consists of all other labels. We choose their starts in $[A_4-65,A_4)$. Then the starts are smaller than $A_3$, and
\begin{equation}\label{eq:lightonQ}
  \mu(K\cap Q)\le\lambda\qquad\text{if the start is smaller than }A_0\text{ or at least }A_2 .
\end{equation}
Suppose that the second class contains a chain of two bad triples, with $A_4-65\le s_1\le\dots\le s_5<A_3$.

\emph{Step 1: $A_0\le s_3<A_2$.} If $s_3<A_0$, then $f(s_3)-s_1\le f(A_0)-A_4+65\le41+a$. If $s_3\ge A_2$, then $f(s_5)-s_3\le f(A_3)-A_2\le41+a$. Both contradict~\eqref{eq:longtriple}.

\emph{Step 2: $f(s_3)>A_0+51+a-\lambda$ and $s_3<f(A_2)-51-a+\lambda$.} If $s_1\ge A_0$, then the first inequality follows from~\eqref{eq:longtriple}. Let $s_1<A_0$. A lift of a point $x\in K_1$ in $[s_1,A_0)$ lies in $[A_4-65,f(A_3)-65)$, so $x\in Q$. In the count of Lemma~\ref{lem:chainmass}(i) the middle cap is unchanged. Of the two end labels, only $K_1$ can use a lift below $A_0$ since $s_3\ge A_0$. Each such point loses at most one count when we shorten the interval to $[A_0,f(s_3))$, and it lies in $K_1\cap Q$. This gives $90<(39-a)+(f(s_3)-A_0)+\lambda$ by~\eqref{eq:lightonQ}. The second inequality is symmetric. If $s_5<A_2$, it follows from~\eqref{eq:longtriple}. If
$s_5\ge A_2$, then a lift of a point $x\in K_5$ in $[f(A_2),f(s_5))$ lies in $[A_4,f(A_3))$, so $x\in Q$ and $90<(39-a)+(f(A_2)-s_3)+\lambda$.

\emph{Step 3: $K_3\cap Q=\varnothing$.} By Step~2 and~\eqref{eq:lambda} we have $f(s_3)>A_0+40\ge A_3$ and $s_3<f(A_2)-40\le f(A_4)-65$. The last inequality holds because $f(A_4)\ge A_4+26+a\ge f(A_2)+25$. Applying $f$ we get $s_3>f(A_3)-65$ and $f(s_3)<A_4$. So $[s_3,f(s_3))$ is contained in the interval $I=[f(A_3)-65,A_4)$, which has length $65-q$ and contains no lift of a point of $Q$.

\emph{Step 4: $s_1<A_0$ and $s_5\ge A_2$.} If $s_1\ge A_0$, then $s_3\ge f(s_3)-39+a>s_1+12+2a\ge A_0+12+2a$. But Step~2 gives $s_3<A_0+1+a+\lambda<A_0+12+2a$. If $s_5<A_2$, then $s_3<f(A_2)-51-a\le A_0+1+a$ and
$f(s_3)\le s_3+39-a<A_0+40$. But Step~2 gives $f(s_3)>A_0+40$.

\emph{Step 5.} We claim that
\[
  \sum_{i=1}^5\mu(K_i)\le\sum_{i=2,4}(f(s_i)-s_i)+(65-q)+(f(A_0)-A_2)+\mu(K_1\cap Q)+\mu(K_5\cap Q).
\]
Let $x\ne O$. If $x\in Q$, then $x\notin K_3$, and the last two terms count $x$ in $K_1$ and $K_5$. Let $x\notin Q$, and let $\xi$ be its only lift in $I$. By Step~4 the intervals $[s_1,f(s_1))$ and $[s_5,f(s_5))$ are contained in $[A_4-65,f(A_0))$ and $[A_2,f(A_3))$. Here $f(A_0)\le A_4$ and
$f(A_3)-65\le A_2$, and $x$ has no lift in $[A_4-65,f(A_3)-65)$ or in $[A_4,f(A_3))$. So whenever $x$ lies in $K_1$, $K_3$ or $K_5$, the corresponding lift is $\xi$. The term $65-q$ pays for one of these labels. If $x\in K_1\cap K_3$, then $x$ lies in the cap at $s_2$ but not
in $K_2$. The same holds for $K_3\cap K_5$ and $K_4$. If $x\in K_1\cap K_5$ and $x\notin K_3$, then $\xi\in[A_2,f(A_0))$. This proves the claim.

The left side is larger than $150$. By~\eqref{eq:lightonQ} the right side is at most
\[
  2(39-a)+(65-q)+(1+a)+2\lambda=153-a-\kappa\le150 .
\]
This is a contradiction. By Lemma~\ref{lem:chaingroups} two points meet the second class.
\end{proof}

\subsection{Five anchors}\label{subsec:anchors}

\begin{proposition}\label{prop:anchors}
After a reflection of the plane, if necessary, there are real numbers $u,p,q$ and $A_i$ for $i\in\mathbb Z$ with $A_{i+5}=A_i+65$ and the following properties. Put $B_i=f(A_i)$, let
$(e_0,\dots,e_4)=(0,p,0,q,0)$, and extend this by $e_{i+5}=e_i$.
\begin{enumerate}
\item[(A1)] $0\le u\le\frac53$, $p,q\ge0$, $u+p\le5$ and $2u+q\le5$.
\item[(A2)] $B_i-A_i=25+u+e_i$ for all $i$.
\item[(A3)] $A_i\le B_{i-2}<A_{i+1}$ for all $i$.
\item[(A4)] $f(s)-s\le40-u-e_{i+2}$ whenever $A_{i-1}\le s\le A_i$.
\end{enumerate}
\end{proposition}

\begin{figure}[!t]
\centering
\includegraphics[width=.86\textwidth]{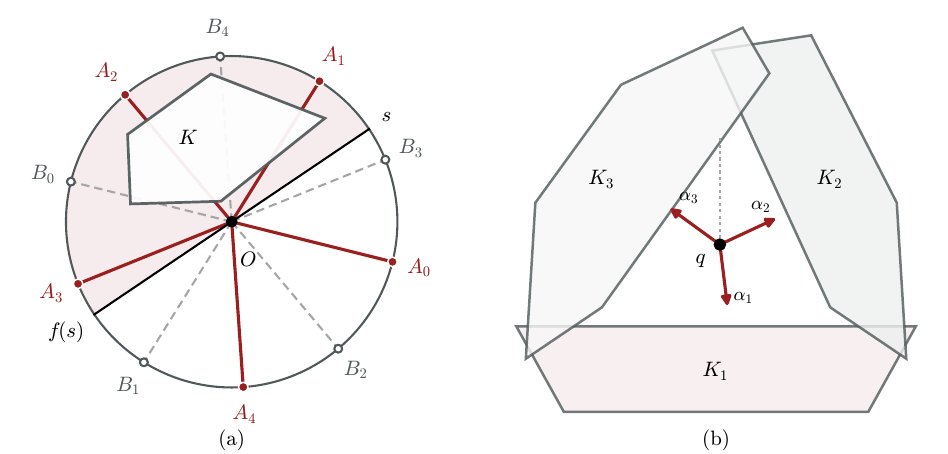}
\caption{Anchors and windings. Both drawings are schematic. (a)~The directions of the anchors $A_i$ and of the opposite positions $B_i=f(A_i)$ at the deepest point~$O$. By (A3), $A_i\le B_{i-2}<A_{i+1}$. The label $K$
has its start $s$ between $A_0$ and $A_1$ and is contained in the shaded cap at $s$. By (A4) this cap has mass at most $40-u-q$. (b)~Here $q$ denotes a probe missed by all three labels. The direction $\alpha_i$ has
positive inner product with all vectors from $q$ to $K_i$. If the labels had a common point, then the directions would lie in an open halfplane. Here they wind once around $q$, and exactly one of the three short arcs between them contains the upward vertical (dotted).}
\label{fig:anchors}
\end{figure}

We fix such numbers and call the positions $A_i$ \emph{anchors} (Figure~\ref{fig:anchors}(a)). For the proof we first find five positions with weaker properties and then choose two of them optimally.

\paragraph{The reflection.} A reflection of the plane at a line through $O$ reverses the order of the positions. In the situation of Lemma~\ref{lem:threeminima} choose the additive constant in the new positions so that $t$ goes to $f(v)+65-t$. The new start and end are
\[
  s^*=f(v)+65-f(s),\qquad f^*(s^*)=f(v)+65-s .
\]
Reflect the measure and the polygons as well. The reflected interval is $(s^*,f^*(s^*)]$. We use $[s^*,f^*(s^*))$ instead. Its mass is the same. A label with start $s$ lies in the chosen open halfplane, so its image lies in the new cap. Since $0^*=v+65$ and $v^*=65$, we have $f^*(v)=f(v)$, and applying the operation twice restores $s$. In particular $0$ and $v$ are again minima. Also $p_0^*=91+x-p_0$ lies in $(39-a,f(v))$ since the two endpoints sum to $91+x$.

\begin{lemma}\label{lem:outcomes}
In the situation of Lemma~\ref{lem:threeminima} there is a position $\beta$ with one of the following two properties.
\begin{enumerate}
\item[(L)] $51+a<\beta\le f(v)$ and $f(\beta)-\beta<28-2a$.
\item[(R)] $\beta>12+x+a$ and $f(\beta)<40$.
\end{enumerate}
\end{lemma}

\begin{proof}
Cut at $0$ and take a chain of three bad triples. We have $s_1\ge0$ and $f(s_7)\le91+a$.

Suppose first that $s_3\le v$, and put $\beta=f(s_3)$. Then $\beta\le f(v)$, and~\eqref{eq:longtriple} gives $\beta>s_1+51+a$. We claim that $s_5<f(s_1)$. Otherwise we can use Lemma~\ref{lem:chainmass}(ii). If the maximum in it is $0$, its right side is at most
$3(39-a)+91+a=208-2a$. If the maximum is $f(s_3)-s_7$, then the right side is at most $4(39-a)+f(s_3)-s_1\le208-3a+x$. Both numbers are smaller than $210$, a contradiction. So $f(s_5)<s_1+65$, and~\eqref{eq:longtriple} gives
$s_3<f(s_5)-51-a<s_1+14-a<\beta-37-2a$. Since $f(\beta)=s_3+65$, this proves (L).

Suppose now that $s_3>v$, and put $\beta=f(s_5)-65$, so that $f(\beta)=s_5$. By~\eqref{eq:longtriple} we have $\beta>s_3+51+a-65>12+x+a$ and $s_5<f(s_7)-51-a\le40$. This proves (R).
\end{proof}

We apply the lemma also after the reflection and translate (L) back with $\gamma=\beta^*$. It becomes
\begin{enumerate}
\item[(L$^*$)] $65\le f(\gamma)<66+x$ and $f(\gamma)-\gamma<28-2a$.
\end{enumerate}

\begin{lemma}\label{lem:firstchoice}
After a reflection, if necessary, there are $A_0,\dots,A_4$ such that $A_0,A_2,A_4$ are minima and
\begin{gather}
  f(A_1)-A_1\le30,\qquad f(A_3)-A_3\le29-a,\label{eq:firstmass}\\
  A_2\le f(A_0),\quad A_3\le f(A_1),\quad A_4\le f(A_2),\quad A_0+65\le f(A_3),\quad A_1+65\le f(A_4).\label{eq:firstorder}
\end{gather}
\end{lemma}

\begin{proof}
\emph{Case 1: \textup{(R)} holds and $p_0\le f(\beta)$.} We use Lemma~\ref{lem:longcap} for the positions $p_0$, $65$, $\beta+65$, $v+65$ in place of $A_0,A_2,A_3,A_4$ and for $\kappa=\max(3-a,\,p_0-37-x)$. We have $39-a<p_0\le f(\beta)<40$, and
$12+x+a<\beta\le f(\beta)-26-a<14-a$. Since $-1<x<a<\frac23$, we have $\kappa<4$, $0<\beta<v$ and $1+x+a<3-a\le\kappa$. The differences $A_2-A_0=65-p_0$ and $A_4-A_2=26+x$ lie in $[25,26+a]$. The difference $A_3-A_0=\beta+65-p_0$ is smaller than $40$ and larger than $77+x+a-p_0\ge40+a-\kappa$. Finally
$f(A_3)-A_0-65=f(\beta)-p_0\ge0$, $f(A_3)-A_4=f(\beta)-26-x<15$ and $f(A_4)=117+x+a\le116+\kappa$. So there is an $s$ between $\beta+65$ and $v+65$ with $f(s)-s>39-\kappa>35$. We take
\[
  (A_0,A_1,A_2,A_3,A_4)=(p_0,\ f(s)-65,\ 65,\ \beta+65,\ v+65).
\]
Then $f(A_1)=s$ and $f(A_1)-A_1=65-(f(s)-s)<30$. Also $f(A_3)-A_3=f(\beta)-\beta<28-x-a<29-a$. The inequalities~\eqref{eq:firstorder} follow from $p_0>39-a$, $\beta+65\le s$, $v<26+a$, $p_0\le f(\beta)$ and $f(s)\le f(v+65)$.

\emph{Case 2: \textup{(R)} and \textup{(L$^*$)} hold, and $p_0>f(\beta)$.} We take $(0,\beta,v,\gamma,p_0)$. The caps at $\beta$ and $\gamma$ have mass less than $28-x-a<30$ and less than $28-2a<29-a$. If $\gamma>f(\beta)$, then
$f(\gamma)>\beta+65>77+x+a$, against (L$^*$). So $A_3\le f(A_1)$. From $p_0>f(\beta)$ we get $f(p_0)>\beta+65$, which is the last inequality in~\eqref{eq:firstorder}. The other three are $v\le26+a$, $p_0\le f(v)$ and $65\le f(\gamma)$.

\emph{Case 3: \textup{(L)} and \textup{(L$^*$)} hold.} We use Lemma~\ref{lem:longcap} for $0,v,\gamma,\beta$ and $\kappa=3-a$. By (L$^*$) and~\eqref{eq:capmass} we have $40+a-\kappa=37+2a<\gamma<40+x-a<40$, and hence $v<\gamma<\beta$. The differences $v$ and $\beta-v$ lie in $[25,26+a]$ by (L). Finally $65\le f(\gamma)<66+a<\beta+15$ and $f(\beta)<\beta+28-2a\le80+x-a=v+51+\kappa$. Lemma~\ref{lem:longcap} now gives $s\in[\gamma,\beta]$ with $f(s)-s>36+a$. If $s\le p_0$, we take $(0,\,f(s)-65,\,v,\,\gamma,\,p_0)$. Then $f(A_1)=s\ge\gamma$, the cap at $A_1$ has mass less than $29-a<30$, and
$A_1+65=f(s)\le f(p_0)$. The rest is as in Case~2. If $s>p_0$, we apply the reflection. Then $\gamma^*$ and $\beta^*$ take the places of $\beta$ and $\gamma$, the cap at $s^*$ has the same mass as the cap at $s$, and $\beta^*\le s^*\le\gamma^*$ and $s^*<p_0^*$. So the first choice is possible after the reflection.

\emph{These cases suffice.} By Lemma~\ref{lem:outcomes} at least one of (L) and (R) holds before the reflection, and at least one holds after it. If (L) holds on both sides, we are in Case~3. If (R) holds on exactly one side, we may assume that it holds before the reflection, and we are in Case~1 or~2. Suppose that (R) holds on both sides and that Case~1 applies to neither. Then $p_0>f(\beta)$ gives
$p_0+26+a=f(p_0)>\beta+65>77+x+a$, that is, $p_0>51+x$. In the same way $p_0^*>51+x$. The sum is $91+x>102+2x$, which is impossible.
\end{proof}

\begin{proof}[Proof of Proposition~\ref{prop:anchors}]
Fix $A_0,A_2,A_4$ from Lemma~\ref{lem:firstchoice}. Among all pairs $(A_1,A_3)$ with~\eqref{eq:firstmass} and~\eqref{eq:firstorder} we choose one for which $(f(A_1)-A_1)+(f(A_3)-A_3)$ is as small as possible. Such a choice exists, because these pairs form a nonempty closed set and
satisfy
\[
  A_0\le A_1\le f(A_4)-65,\qquad f(A_0)\le A_3\le A_4 .
\]
Indeed $f(f(A_0))=A_0+65\le f(A_3)$ gives $f(A_0)\le A_3\le f(A_1)$, and $A_3\le f(A_1)\le f(f(A_4)-65)=A_4$. Put
\[
  u=1+a,\qquad p=f(A_1)-A_1-26-a,\qquad q=f(A_3)-A_3-26-a,
\]
and define the other $A_i$ by $A_{i+5}=A_i+65$. Then (A2) holds, and (A1) follows from $-1<a<\frac23$, \eqref{eq:capmass} and~\eqref{eq:firstmass}.

(A3) The first inequality is~\eqref{eq:firstorder}. If we apply it to $i+3$ and use (A2) for $i+1$ and $i+3$, we obtain
\[
  A_{i+1}=B_{i+1}-(25+u+e_{i+1})\ge A_{i+3}-(25+u+e_{i+1})=B_{i-2}+15-2u-e_{i+1}-e_{i+3} .
\]
By (A1) we have $e_{i+1}+e_{i+3}\le p+q\le10-3u$, so the right side is larger than $B_{i-2}$.

(A4) For $i=0,2,3$ we have $e_{i+2}=0$, and the bound is~\eqref{eq:capmass}. Let $i=1$, and suppose that $A_0\le s\le A_1$ and $f(s)-s>39-a-q$. Replace $A_3$ by $f(s)$. The new cap has mass $65-(f(s)-s)<26+a+q\le29-a$. Also $f(s)\le f(A_1)$ and
$f(f(s))=s+65\ge A_0+65$. So the new pair is allowed and has a smaller sum, a contradiction. Let $i=4$, and suppose that $A_3\le s\le A_4$ and $f(s)-s>39-a-p$. Replace $A_1$ by $f(s)-65$. The new cap $[f(s)-65,s)$ has mass less than $26+a+p\le30$, and $A_3\le s$ and $f(s)\le f(A_4)$. This is the same contradiction.
\end{proof}

\subsection{Seven labels with many bad triples}\label{subsec:sevenlist}

Let $K_0,\dots,K_6$ be a list of labels, possibly repeated. Triples refer to three distinct indices. A \emph{marking} of the list is a function of the form $h(i,j,k)=m_{ij}+m_{jk}+m_{ik}$,
where $m$ is a symmetric matrix over $\mathbb F_2=\{0,1\}$ with zero diagonal, such that $h(i,j,k)=0$ whenever $K_i\cap K_j\cap K_k\ne\varnothing$. The triples with $h(i,j,k)=1$ are called \emph{odd}. Thus the three labels in each odd triple have no common point.

\begin{lemma}\label{lem:winding}
Cut at some $c$. Let $g$ be a function with values in $\mathbb F_2$ that depends on six positions $t_0\le\dots\le t_5$ and on a function $h$ on the triples of $\{0,\dots,5\}$. Then there are labels
$K_0,\dots,K_6$ with starts $y_0\le\dots\le y_6$ and a marking $h$ of them such that
\begin{equation}\label{eq:winding}
  h(0,1,2)\,h(2,3,4)\,h(4,5,6)+\sum_{i=0}^6g(d_i(y,h))=1 .
\end{equation}
Here $d_i(y,h)$ arises from $(y,h)$ when the index $i$ is deleted and the others are renumbered in order.
\end{lemma}

For $g=0$ we obtain a chain of three odd triples. We use a nonzero $g$ in one region of the finite check. The proof uses a grid of placements of three probes. To each placement we assign a label missed by all three. For each probe we choose a separating direction that makes one turn as the probe follows the boundary of the square. Exchanging the first two probes pairs the simplices of the grid. Counting once per pair makes the six orders of the three turns contribute $3$ modulo $2$. The deletion terms cancel in the total, so some simplex satisfies~\eqref{eq:winding}.

\begin{proof}
\emph{Directions.} In this proof a \emph{direction} is a vector $\alpha=(\alpha',\alpha'')$ with $\alpha'\in\{1,-1\}$. Put $\chi(\alpha,\beta)=1$ if $\alpha'\ne\beta'$ and $\alpha''+\beta''>0$, and $\chi(\alpha,\beta)=0$ otherwise. For nonopposite directions $\chi$ indicates whether the shorter arc crosses the upward vertical (Figure~\ref{fig:anchors}(b)). For opposite directions $\chi=0$. The values of $\chi$ and of the potentials, and the sums and products of functions on lists below, are taken in $\mathbb F_2$. If some vector $w=(w',w'')$ has positive inner product with $\alpha$ and $\beta$, then
\begin{equation}\label{eq:potential}
  \chi(\alpha,\beta)=\varphi(\alpha)+\varphi(\beta),\qquad\text{where }\varphi(\alpha)=1\text{ if }\alpha'=1\text{ and }w''>0,\text{ and }\varphi(\alpha)=0\text{ otherwise.}
\end{equation}
For $\alpha'=\beta'$ both sides are $0$. For $\alpha'\ne\beta'$ we have $0<(\alpha+\beta)\cdot w=(\alpha''+\beta'')w''$, and both sides are $1$ exactly if $w''>0$.

\emph{The grid.} We scale the plane such that all labels lie in $[-1,1]^2$. Let $D=[-4,4]^2$, and measure distances in the maximum norm. By~\eqref{eq:nothree} and compactness there is a $\delta\in(0,1)$ such that for any three points of $D$ some label has distance
larger than $\delta$ from all three. Divide $D$ into $N^2$ squares with side length $8/N<\delta$. The pair $(r,s)$ with $0\le r,s\le N$ stands for the grid point $(-4+8r/N,-4+8s/N)$. A \emph{vertex} is an element $v$ of $\{0,\dots,N\}^6$. Its
coordinates form three pairs $P_1(v),P_2(v),P_3(v)$, the positions of the three probes.

For the choice of $\ell(v)$ only, replace each boundary probe by the lower left corner (grid index $(0,0)$). Let $\ell(v)$ be a label at distance larger than $\delta$ from all three resulting points. We choose it depending only on their unordered triple. Points on the boundary have distance at least $3$ from
all labels. So $\ell(v)$ also has distance larger than $\delta$ from $P_1(v),P_2(v),P_3(v)$.

Next we choose a direction $\alpha_j(v)$. If $P_j(v)$ is not on the boundary, let $\alpha_j(v)$ be a direction with $\alpha_j(v)\cdot(y-z)>0$ for all $y\in\ell(v)$ and all $z$ with distance at most $8/N$ from $P_j(v)$. It exists by strict separation, since a separating vector can be changed slightly to make its first coordinate
nonzero. We choose $\alpha_j(v)$ to depend only on $\ell(v)$ and $P_j(v)$. On the boundary use the first applicable rule, reading across each row of the table. The direction $\alpha_j(v)$ is
\begin{center}
\begin{tabular}{@{}ll@{}}
$(1,0)$ on the left side, & $(-1,6)$ on the rest of the lower side,\\
$(-1,0)$ on the rest of the right side, & $(1,-6)$ on the rest of the upper side.
\end{tabular}
\end{center}
Let $z$ be the lower left corner of a square of the grid that contains $P_j(v)$. Then
\begin{equation}\label{eq:seeslabel}
  \alpha_j(v)\cdot(y-z)>0\qquad\text{for all }y\in\ell(v).
\end{equation}
Put $\eta=8/N<1$. For the directions $(1,0)$ on the left and $(-1,0)$ on the right, the product is at least $3$ and $3-\eta$, respectively. Where the direction is $(-1,6)$ on the lower side it is at least $-5+6\cdot3$, and where it is $(1,-6)$ on the upper side it is at least $-5+6(3-\eta)$. All four bounds are positive.

\emph{Functions on lists of vertices.} Let $a(v,w)=\sum_{j=1}^3\chi(\alpha_j(v),\alpha_j(w))\in\mathbb F_2$. Let $b(v,w)\in\mathbb F_2$ be the number modulo $2$ of all $j$ such that $P_j(v)$ and $P_j(w)$ lie on the lower side of $D$ and exactly one of them is
the corner $(0,0)$. Both functions are symmetric and vanish for $v=w$. For a function $F$ on lists of $m$ vertices let $\partial F$ be the function on lists of $m+1$ vertices with
\[
  \partial F(v_0,\dots,v_m)=\sum_{i=0}^mF(d_i(v_0,\dots,v_m)),
\]
where $d_i$ deletes $v_i$. Put $h=\partial a$, $k=\partial b$ and $r=a+b$. Then $\partial h=\partial k=0$ and $\partial r=h+k$. For functions $F,G$ on lists of $m+1$ and $n+1$ vertices let $FG$ be the function
$F(v_0,\dots,v_m)G(v_m,\dots,v_{m+n})$. In $(\partial F)G+F(\partial G)$ the two terms $F(v_0,\ldots,v_m)G(v_{m+1},\ldots,v_{m+n+1})$ cancel. All other terms delete one vertex from the list for $FG$, giving $\partial(FG)=(\partial F)G+F(\partial G)$. Consequently
\begin{equation}\label{eq:products}
  \partial(kkk)=0,\qquad\partial(rhh+krh+kkr)=hhh+kkk .
\end{equation}

Let $\tau$ exchange the first two probes, that is, the pairs $P_1(v)$ and $P_2(v)$ of every vertex. We call a function on lists of vertices \emph{invariant} if it is unchanged under $\tau$ and is also unchanged when a coordinate that equals $N$ in all vertices
of the list is replaced by $0$ in all of them. We claim that $\ell$, $r$, $h$ and $k$ are invariant. For $\tau$ this is clear from the choices. Consider the replacement of a coordinate of $P_j$. Before and after it all points $P_j(v)$ of the list lie on one side of
$D$. So $\ell$ does not change, and the other two probes contribute the same as before. On the left, right and upper side the contributions of $P_j$ to $a$ and to $b$ are $0$. On the lower side they are equal, namely $1$ if exactly one of the two points is the corner $(0,0)$. So $P_j$ contributes $0$ to $r$. It also contributes $0$ to
$k=\partial b$, because among three points the number of pairs with exactly one corner $(0,0)$ is even. The claim for $h=k+\partial r$ follows.

\emph{Simplices.} For $\beta\in\{0,\dots,N-1\}^6$ and a permutation $\pi$ of $\{1,\dots,6\}$ let $\sigma(\beta,\pi)=(v_0,\dots,v_6)$, where $v_0=\beta$ and $v_i$ arises from $v_{i-1}$ when the coordinate with number $\pi(i)$ is increased by $1$. The exchange
$\tau$ permutes these \emph{simplices}. It has no fixed point, since it changes $\pi$ in four places. Let $\sum^*$ be the sum over all pairs $\{\sigma,\tau\sigma\}$, where the summand is an invariant function of $\sigma$. We claim that
\begin{equation}\label{eq:cycle}
  {\sum_\sigma}^*\,\partial F(\sigma)=0\qquad\text{for every invariant function $F$ on lists of six vertices.}
\end{equation}
For $1\le i\le5$ let $\sigma'$ arise from $\sigma$ when $\pi(i)$ and $\pi(i+1)$ are exchanged. Then $d_i\sigma'=d_i\sigma$. The map $\{\sigma,\tau\sigma\}\mapsto\{\sigma',\tau\sigma'\}$ is an involution without fixed points, because $\sigma'\ne\sigma$, and $\sigma'\ne\tau\sigma$ since only two places of $\pi$ change. So the
terms with $F(d_i\sigma)$ cancel. Now let $\sigma''=\sigma(\beta'',\pi'')$, where $\pi''=(\pi(2),\dots,\pi(6),\pi(1))$ and $\beta''$ is the vertex $v_1$ of $\sigma$, with the coordinate number $\pi(1)$ replaced by $0$ if it equals $N$. The map $\sigma\mapsto\sigma''$ is a bijection and commutes with $\tau$. The lists $d_6\sigma''$ and $d_0\sigma$ are equal up to
this replacement. So the terms with $F(d_0\sigma)$ and $F(d_6\sigma)$ cancel.

\emph{One turn for each probe.} We claim that
\begin{equation}\label{eq:oneturn}
  {\sum_\sigma}^*\,(kkk)(\sigma)=1 .
\end{equation}
Let $v,w,x$ be three consecutive vertices of a simplex, and consider the contribution of $P_j$ to $k(v,w,x)$. If $P_j(x)$ is on the lower side, then so are $P_j(v)$ and $P_j(w)$, and the contribution is $0$ as before. If $P_j(w)$ is not on the lower side, then neither is $P_j(x)$, and it is again $0$. In the remaining case it is the
contribution to $b(v,w)$. So it is $1$ exactly if $P_j$ moves from $(0,0)$ to $(1,0)$ in the first step and to $(1,1)$ in the second. Hence $(kkk)(\sigma)=1$ exactly if $\beta=0$ and the six steps consist of three such double steps, one for each probe. These are $3!=6$ simplices, which form three pairs.

\emph{Sorting.} The vertices of a simplex are listed in the order of the coordinate steps, without regard to the starts of their labels. For a list $\omega$ of vertices let $\omega^{\mathrm s}$ be the rearranged list in which the starts of the labels $\ell(v)$ are nondecreasing. Vertices with equal starts remain in their
order. We claim that
\begin{equation}\label{eq:sorted}
  {\sum_\sigma}^*\,(hhh)(\sigma^{\mathrm s})=1 .
\end{equation}
Let $E=rhh+krh+kkr$, and apply~\eqref{eq:cycle} to $F(\omega)=E(\omega^{\mathrm s})$. The lists $d_i(\sigma^{\mathrm s})$ are the lists $(d_i\sigma)^{\mathrm s}$ in some order, so $\partial F(\sigma)=\partial E(\sigma^{\mathrm s})$, and by~\eqref{eq:products} the sums of $(hhh)(\sigma^{\mathrm s})$ and $(kkk)(\sigma^{\mathrm s})$ are equal. It remains to compare $(kkk)(\sigma^{\mathrm s})$
with $(kkk)(\sigma)$. For $\omega=(v_0,\dots,v_m)$ and $0\le i\le m$ let $T_i(\omega)$ be the list $v_0,\dots,v_i$ followed by $(v_i,\dots,v_m)^{\mathrm s}$. Put $F(\omega)=\sum_{i=0}^5(kkk)(T_i(\omega))$ for lists of six vertices. For a simplex $\sigma$ we have $\partial(kkk)(T_i(\sigma))=0$ for
$i=0,\dots,6$. We add these seven equations. The lists in which $v_j$ with $j\ne i$ is deleted give the sum $\partial F(\sigma)$. The two lists in which one copy of $v_i$ is deleted are
\[
  L_i=(v_0,\dots,v_{i-1}),(v_i,\dots,v_6)^{\mathrm s}\qquad\text{and}\qquad L_{i+1} .
\]
In the sum over $i$ only $L_0=\sigma^{\mathrm s}$ and $L_7=\sigma$ remain. So $\partial F(\sigma)=(kkk)(\sigma^{\mathrm s})+(kkk)(\sigma)$, and~\eqref{eq:sorted} follows from~\eqref{eq:cycle} and~\eqref{eq:oneturn}.

\emph{Conclusion.} For a list $\omega$ of six vertices let $F(\omega)$ be the value of $g$ for the starts of the labels of $\omega^{\mathrm s}$ and for the values of $h$ on the triples of $\omega^{\mathrm s}$. This is an invariant function. By~\eqref{eq:sorted} and~\eqref{eq:cycle} there is a simplex
$\sigma$ with $(hhh)(\sigma^{\mathrm s})+\partial F(\sigma)=1$. Let $\sigma^{\mathrm s}=(w_0,\dots,w_6)$, and put $K_i=\ell(w_i)$, $m_{ij}=a(w_i,w_j)$ and $h_{ijk}=h(w_i,w_j,w_k)$. The function $(i,j,k)\mapsto h_{ijk}$ satisfies~\eqref{eq:winding} because stable sorting is compatible with deletion. Suppose that $K_i\cap K_j\cap K_k$ contains a point $y$. For each probe $P_n$ the
points $P_n(w_0),\dots,P_n(w_6)$ lie in one square of the grid. Let $z$ be its lower left corner. By~\eqref{eq:seeslabel} the vector $y-z$ has positive inner product with $\alpha_n(w_i)$, $\alpha_n(w_j)$ and $\alpha_n(w_k)$. So by~\eqref{eq:potential} the probe $P_n$ contributes $0$ to $h_{ijk}$. Hence these values give a marking.
\end{proof}

\subsection{The finite check}\label{subsec:finitecheck}

It remains to show that the seven labels cannot all have mass larger than $30$. At every point $x$ we compare the labels that contain $x$ with the caps that contain $x$, and we integrate.

\paragraph{Regions and words.} By (A1) the numbers $u,p,q\ge0$ of Proposition~\ref{prop:anchors} satisfy
\begin{equation}\label{eq:upq}
  3u\le5,\qquad u+p\le5,\qquad2u+q\le5 .
\end{equation}
The following four regions cover all cases. In each region we cut at the anchor $A_c$ with the index $c$ given here.
\begin{center}
\begin{tabular}{@{}lllll@{}}
\toprule
Region & $R_1$ & $R_2$ & $R_3$ & $R_4$\\
\midrule
Inequalities & $4p\le3$ & $3\le4p,\ 2p\le5$ & $5\le2p,\ 2q\le3$ & $5\le2p,\ 3\le2q$\\
Cut & $c=3$ & $c=1$ & $c=1$ & $c=1$\\
\bottomrule
\end{tabular}
\end{center}
The \emph{word} of positions $y_0\le\dots\le y_n$ in $[A_c,A_{c+5})$ is the sequence $s_0\dots s_n$ of the letters $s_j\in\{0,\dots,4\}$ with $A_{c+s_j}\le y_j<A_{c+s_j+1}$.
There are $\binom{11}4=330$ words of seven positions.

We use Lemma~\ref{lem:winding} with $g=0$ in $R_1,R_2,R_3$. In $R_4$ the value of $g$ depends on the word of the six positions and on the set $\{ij:1\le i<j\le5,\ h(0,i,j)=1\}$. We put $g=1$ in the following eight cases and $g=0$ in all others.
\begin{center}
\begin{tabular}{@{}ll@{}}
\toprule
Word & Sets\\
\midrule
$001233$ & $\{12,23,25,35,45\}$, $\{12,13,25,34,45\}$, $\{12,13,24,35,45\}$,\\
& $\{12,23,24,34,45\}$, $\{12,25,34,45\}$, $\{12,24,35,45\}$\\
$001133$ & $\{12,13,24,35,45\}$, $\{12,13,25,34,45\}$\\
\bottomrule
\end{tabular}
\end{center}

\paragraph{Which caps contain a point.} Let $K_0,\dots,K_6$ be labels with starts $y_0\le\dots\le y_6$ in $[A_c,A_{c+5})$ and the word $s_0\dots s_6$. For a point $x\ne O$ let $I$ be the set of all $i\in\{0,\dots,4\}$ such that the cap at $A_i$ contains $x$, and let $J$ be the set of all $j$ such that the cap at
$y_j$ contains $x$. The indices of anchors are read modulo $5$.

\begin{lemma}\label{lem:incidence}
The sets $I,J$ satisfy the following conditions.
\begin{enumerate}
\item[(P1)] $I$ is one of the ten sets $\{i,i+1\}$ and $\{i,i+1,i+2\}$.
\item[(P2)] For every letter $e$ consider the truth values of $c+e\in I$, of $j\in J$ for all $j$ with $s_j=e$ in increasing order, and of $c+e+1\in I$. This sequence changes at most once.
\item[(P3)] Let $s_i<s_j$, and suppose that exactly one of $c+s_i$ and $c+s_i+1$ belongs to $I$. If $f(y_i)>y_j$, then at least one of the statements $i\in J$ and $j\in J$ has the same truth value as $c+s_i+1\in I$. If $f(y_i)\le y_j$, then at least
one of them has the opposite truth value.
\end{enumerate}
\end{lemma}

\begin{proof}
By (A3) we have $A_{i+2}\le B_i<A_{i+3}$. Let $\xi$ be a lift of $x$ with $A_k\le\xi<A_{k+1}$. Then $\xi$ lies in $[A_i,B_i)$ for $i=k-1$ and $i=k$, possibly for $i=k-2$, and for no other $i$. This is (P1).

For (P2) and (P3) let $A\le A'$ be the anchors with the indices $c+e$ and $c+e+1$, where $e=s_i$ in (P3), and let $B=f(A)$ and $B'=f(A')$. Then $A'\le B\le B'\le A+65$. Let $\xi$ be the lift of $x$ in $[A,A+65)$. The cap at $t\in[A,A']$ contains $x$ exactly if $t\le\xi<f(t)$. If $\xi<A'$, this
means $t\le\xi$. If $\xi\ge A'$, it means $\xi<f(t)$. In both cases the truth value changes at most once when $t$ increases from $A$ to $A'$.

In (P3) exactly one of the caps at $A$ and $A'$ contains $x$, so either $A\le\xi<A'$, and it is the first one, or $B\le\xi<B'$, and it is the second one. Let $y=y_i$ and $y'=y_j$. Then $A\le y<A'\le y'<A+65$.

Let $A\le\xi<A'$. Then $i\in J$ means $y\le\xi$, and $j\in J$ means $\xi+65<f(y')$. If $f(y)>y'$ and $i\in J$, then $\xi+65\ge f(f(y))>f(y')$, so $j\notin J$. If $f(y)\le y'$ and $i\notin J$, then $\xi+65<f(f(y))\le f(y')$, so $j\in J$.

Let $B\le\xi<B'$. Then $i\in J$ means $\xi<f(y)$. If $f(y)>y'$ and $i\notin J$, then $y'<f(y)\le\xi<B'\le f(y')$, so $j\in J$. If $f(y)\le y'$ and $i\in J$, then $\xi<y'$ and $\xi+65\ge f(A+65)>f(y')$, so $j\notin J$.
\end{proof}

\paragraph{Duals.} Fix a region and a word. A \emph{dual} consists of nonnegative integers $w_0,\dots,w_6$, $z_0,\dots,z_6$, $b_0,\dots,b_4$, $m_1,\dots,m_5$, an integer $t$, and a list $\cU$ of subsets of $\{0,\dots,6\}$. It is \emph{valid} for a set of pairs $(I,J)$ if the following holds.
\begin{enumerate}
\item[(D1)] For all pairs $(I,J)$ in the set and all $X\subseteq J$ that contain no member of $\cU$,
\[
  \sum_{j\in X}w_j\le\sum_{j\in J}z_j+\sum_{i\in I}b_i+t .
\]
\item[(D2)] Not all $w_j$ are zero, and in the region
\begin{equation}\label{eq:dualmass}
  \sum_{j=0}^6z_j(40-u-e_{c+s_j+3})+\sum_{i=0}^4b_i(25+u+e_i)+65t\le30\sum_{j=0}^6w_j .
\end{equation}
This linear inequality in $u,p,q$ is proved by the multipliers as follows. We write~\eqref{eq:dualmass}, the three inequalities~\eqref{eq:upq} and the inequalities of the region in the form $\lambda_1u+\lambda_2p+\lambda_3q\le\lambda_0$. In the sum of the last five with the multipliers $m_1,\dots,m_5$ each of $\lambda_1,\lambda_2,\lambda_3$ is at least as large as in~\eqref{eq:dualmass}, and $\lambda_0$ is at most as large. In $R_1$ the fifth inequality is $0\le0$.
\end{enumerate}
A dual \emph{excludes} a marking $h$ if every member of $\cU$ contains an odd triple.

\begin{lemma}\label{lem:dualsound}
Let $(u,p,q)$ lie in the region, and let $h$ be a marking of labels $K_0,\dots,K_6$ whose starts have the given word. If a dual is valid for a set that contains the pairs $(I,J)$ of all points $x\ne O$, then it does not exclude $h$.
\end{lemma}

\begin{proof}
Suppose that it excludes $h$. For $x\ne O$ let $X=\{j:x\in K_j\}$. Then $X\subseteq J$, and $X$ contains no odd triple, hence no member of $\cU$. So (D1) holds for $X$. We integrate it over $x$. The caps at $y_j$ and $A_i$ have mass at most $40-u-e_{c+s_j+3}$ and exactly $25+u+e_i$ by (A4) and (A2). So~\eqref{eq:dualmass} gives
$\sum_jw_j\mu(K_j)\le30\sum_jw_j$, against $\mu(K_j)>30$.
\end{proof}

For example, take the region $R_1$, the word $0011234$ and a marking in which $123$ and $234$ are odd. Then $x$ lies in at most $[4\in J]+[0\in I]+[3\in I]+[4\in I]$ of the labels $K_1,\dots,K_4$, where a bracket is $1$ if the statement in it is true and $0$ otherwise. To see this, put $r=\abs{I\cap\{3,4,0\}}$. At most three of the four labels contain $x$, and at most two do if $4\notin J$, since $123$ is odd. This suffices for $r\ge2$. For $r=0$, (P2) rules out $1,2,3$ from $J$. For $r=1$, (P1) rules out $4$ as the sole anchor of the three. If only $3$ occurs, (P2) rules out $2,3$ from $J$. If only $0$ occurs, (P1) gives $1\in I$, so (P2) gives $1\notin J$ and $4\in J$. Now use that $234$ is odd. Integration gives
\[
  120<\sum_{j=1}^4\mu(K_j)\le(40-u-q)+(25+u)+(25+u+q)+(25+u)=115+2u<120 ,
\]
a contradiction. In the file \texttt{certificate613.json} this is the dual with $w=(0,3,3,3,3,0,0)$, $z=(0,0,0,0,3,0,0)$, $b=(3,0,0,3,3)$, $t=0$, $m=(2,0,0,0,0)$ and $\cU=(123,234)$.

\paragraph{Trees.} In a few cases we also need to know whether $f(y_i)>y_j$. A \emph{tree} is a finite list whose members are duals and \emph{splits}. A split consists of indices $i,j$ with $s_i<s_j$ and two trees $T$ and $T'$, one for the case $f(y_i)>y_j$ and one for the case $f(y_i)\le y_j$. For each dual anywhere in a tree, take all pairs $(I,J)$ satisfying (P1), (P2) and the instance of (P3) for each branch on the path to that dual. The tree is \emph{valid} if every dual is valid for its resulting set of pairs. A tree \emph{excludes} $h$ if some member of its list excludes $h$. A split excludes $h$ if both of its child trees exclude $h$.

\begin{proposition}\label{prop:certificate}
For each of the four regions and each of the $330$ words there is a valid tree that excludes all markings $h$ with~\eqref{eq:winding}, where $g$ is the function chosen above.
\end{proposition}

\begin{proof}[Proof (computation)]
The $4\cdot330$ trees are in the file \texttt{certificate613.json}, and the program \texttt{check613.py} verifies them. In the directory containing both files, run \texttt{python3 check613.py certificate613.json}. All arithmetic is integral. For (D1) give each subset of $\{0,\ldots,6\}$ its $w$-weight if it contains no member of $\cU$, and $-1$ otherwise. For each index in turn, update every entry containing that index to the larger of its current value and the value with that index removed. After seven passes the entry for $J$ is the required maximum over $X\subseteq J$. For each dual the program checks this bound for every allowed pair $(I,J)$ and makes the four comparisons in (D2).

For $1\le i<j<k\le6$ we have $h(i,j,k)=h(0,i,j)+h(0,j,k)+h(0,i,k)$. The program uses one bit for each of the $2^{15}$ assignments to the values $h(0,i,j)$, without requiring geometric realizability. For each deletion it computes the face values using the first surviving index as the new index $0$. It takes unions over the members of a list and intersections at splits. For every region and word it checks that the excluded assignments include all those satisfying~\eqref{eq:winding}. Table~\ref{tab:duals} describes the sizes. The numbers $w_j,z_j,b_i$ are at most $96$, and
$-48\le t\le30$. Each list $\cU$ has at most $17$ members, and each member has at least three elements.
\end{proof}

\begin{table}[!htbp]
\centering
\begin{tabular}{@{}crrrrr@{}}
\toprule
Region & Words & Single dual & Duals in total & Splits & Largest depth\\
\midrule
$R_1$ & $330$ & $242$ & $908$ & $5$ & $1$\\
$R_2$ & $330$ & $241$ & $989$ & $12$ & $7$\\
$R_3$ & $330$ & $237$ & $1104$ & $6$ & $1$\\
$R_4$ & $330$ & $242$ & $1150$ & $6$ & $1$\\
\bottomrule
\end{tabular}
\caption{The trees for four probes. The column ``Single dual'' counts the words whose tree is one dual. The depth is the number of nested splits.}
\label{tab:duals}
\end{table}

\begin{proof}[Proof of Proposition~\ref{prop:smooth}]
Suppose that~\eqref{eq:nothree} holds. Fix the anchors of Proposition~\ref{prop:anchors}, a region that contains $(u,p,q)$, and its cut $c$. Lemma~\ref{lem:winding} for the cut at $A_c$ and the function $g$ gives labels $K_0,\dots,K_6$, starts $y_0\le\dots\le y_6$ and a marking $h$ with~\eqref{eq:winding}. By
Proposition~\ref{prop:certificate} the tree of the region and the word of the starts excludes $h$. If this is due to a split, then we continue with the tree $T$ or $T'$ whose case is true for $y_i$ and $y_j$. It also excludes $h$. After finitely many steps we reach a dual that excludes $h$. By Lemma~\ref{lem:incidence} it is valid for a set
that contains the pairs $(I,J)$ of all points $x\ne O$. This contradicts Lemma~\ref{lem:dualsound}. So three points meet all labels, and together with $O$ they meet all members of $\mathcal F$.
\end{proof}

\section{Five probes, upper bound}\label{sec:five}

\begin{theorem}\label{thm:five512}
We have $\eps_5\le5/12$. That is, for every finite $P\subset\RR^2$ some set of at most five points meets every convex set that contains more than $\frac5{12}\abs P$ sites.
\end{theorem}

We extend the winding argument of Subsection~\ref{subsec:sevenlist} to all five probes, adapting the labeling by missed sets and the winding argument of Lee~\cite[\S2.2]{Lee}. Unlike the four-probe argument, this proof does not reserve a probe for the deepest point. Suppose that every placement of five probes misses the convex hull of some set of more than $\frac5{12}\abs P$ sites, and label each placement by such a hull. Two such hulls may be disjoint, so we again use separating directions. Nearby placements give a pattern of odd triples of labels, and the members of an odd triple have no common point.

\begin{figure}[!t]
\centering
\includegraphics[width=\textwidth]{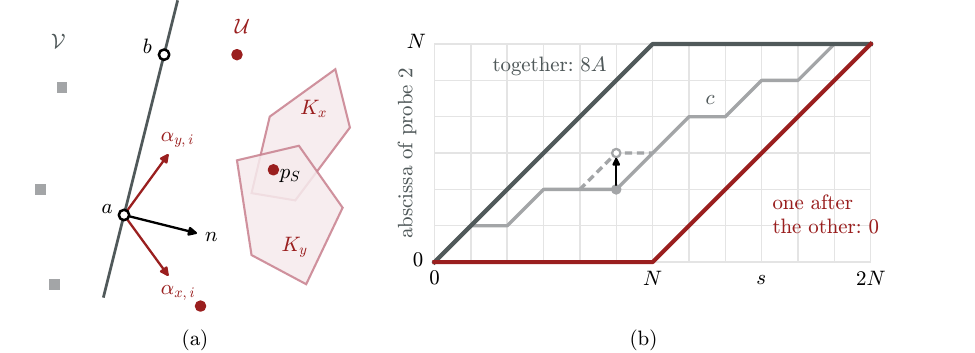}
\caption{(a)~The separation used to prove (A2) in Lemma~\ref{lem:fiveviews}.
Choose $a,b$ near the reference points of probes $i,j$. For each group $S$ of labels sharing a site,
choose such a site $p_S$. The line through $a,b$ divides these sites into two classes.
On the side of the normal $n$, the vector $p_S-a$ has positive inner product with $n$
and with every separating direction $\alpha_{x,i}$ for $x\in S$.
(b)~On a square grid of side $N$, two probes are at $(\min(s,N),t)$ and $(c(s),t)$,
$0\le s\le2N$. The graphs of $c$ show simultaneous horizontal motion above and successive
horizontal motion below. The sums are $8A$ and $0$ modulo~$16$, with $A$ odd by
Lemma~\ref{lem:fiveodd}. The dashed change at one argument preserves the sum.}
\label{fig:fivec}
\end{figure}

\emph{Parity is not enough.} Keep one probe in a corner of a large square, and let the other four range over a grid. We count chains of four odd triples, once for each orbit of grid simplices under permutations of these four probes. The count is odd. Now let two probes move together. We can deform their common horizontal motion so that first one probe moves horizontally and then the other, with their vertical coordinates always equal (Figure~\ref{fig:fivec}(b)). Here only three probes can still be permuted, and the odd number enters with an even factor. So we replace the parity of a chain by a residue $q$ modulo $16$ that depends on the ordered pattern of odd triples among nine labels. To compare two motions we need a quantity whose alternating sum over the ten deletions of a list of ten labels vanishes.

\emph{Where the residue fails.} For three patterns on nine positions, up to relabeling, $q$ also depends on which sets of labels have a common site. For the lists arising from our placements the alternating sum of $q$ is $0$ or $8$. A sum of $8$ requires a deletion giving one of two patterns, which we call red. After this deletion every set of labels in two prescribed families must have a common site.

\emph{Cancellation.} Keep the labels fixed and compute $q$ using only the contributions of the probes in $T$, for each subset $T$ of the five probes. We group the subsets giving a deletion sum of $8$ into classes. Each class is the solution set of four linear equations over $\mathbb F_2$ in five bits, so its size is even. Since $8=-8$ modulo $16$, the failures cancel in the alternating sum over $T$. When the probes move one after the other horizontally, one is always on the boundary and the total is zero. When they move together, a further deformation reduces the total to twice the signed sum for four moving probes with only the last three permuted. This gives $8$ times an odd number.

\subsection{Patterns and admissible pairs}\label{subsec:fivepatterns}

A \emph{pattern} on a finite set $X$ is a function on triples of elements of $X$ of the form
\[
  h(x,y,z)=m_{xy}+m_{yz}+m_{xz}\in\mathbb F_2,
\]
where $m$ is a symmetric matrix over $\mathbb F_2$ with zero diagonal. Thus $h$ vanishes on repeated arguments. On three distinct elements it records the parity of the number of edges of the graph $m$ between them. When we count triples in a set, their three positions are distinct. The triples with $h=1$ form a two-graph~\cite[Section~10.2]{BH}. The markings of Subsection~\ref{subsec:sevenlist} are patterns. We have
\begin{equation}\label{eq:fivequad}
  h(y,z,w)+h(x,z,w)+h(x,y,w)+h(x,y,z)=0 .
\end{equation}
For a fixed element $o$ the values $h(o,x,y)$ can be prescribed arbitrarily for the pairs of distinct elements $x,y\ne o$, and by~\eqref{eq:fivequad} they determine $h$. Indeed, take $m_{ox}=0$ and $m_{xy}=h(o,x,y)$ for $x,y\ne o$. Thus there are $2^{\binom{n-1}2}$ patterns on $n\ge1$ elements and one on the empty set. If two graphs $m$ and $m'$ give the same pattern, then $m+m'$ gives the zero pattern, and hence $m_{xy}+m'_{xy}=f(x)+f(y)$ with $f(x)=m_{ox}+m'_{ox}$.

A triple is \emph{odd} if $h=1$ and \emph{even} otherwise. A set is \emph{even} if all its triples are even. Two distinct elements $x,y$ are \emph{twins} if $h(x,y,z)=0$ for all $z$. Then $h(x,z,w)=h(y,z,w)$ for all $z,w$ by~\eqref{eq:fivequad}.

Let $\mathcal U$ be a family of subsets of $X$. The pattern $h$ is \emph{flat} on $\mathcal U$ if there is a function $f:X\to\mathbb F_2$ with $m_{xy}=f(x)+f(y)$ for any two different elements $x,y$ that lie in a common member of $\mathcal U$. By the remark above this does not depend on the choice of $m$. If $h$ is flat on $\mathcal U$, then the members of $\mathcal U$ are even.

A \emph{pair} $(h,\mathcal I)$ on $X$ consists of a pattern $h$ on $X$ and a nonempty family $\mathcal I$ of even subsets of $X$ that contains all subsets of its members. Later $X$ numbers a list of labels, and $\mathcal I$ consists of the sets of labels with a common site. The pair is \emph{admissible} if it satisfies the following two conditions.
\begin{enumerate}
\item[(A1)] For all integers $w_x\ge0$, $x\in X$, not all zero, there is a set $S\in\mathcal I$ with $12\sum_{x\in S}w_x>5\sum_{x\in X}w_x$.
\item[(A2)] There are patterns $h_1,\dots,h_5$ on $X$ with $h=h_1+\dots+h_5$ such that
\begin{itemize}
\item all members of $\mathcal I$ are even for every $h_i$,
\item no $h_i$ has four elements of $X$ all of whose four triples are odd,
\item for each $i\ne j$ we can write $\mathcal I=\mathcal U\sqcup\mathcal V$, allowing either part to be empty, so that both $h_i$ and $h_j$ are flat on each part.
\end{itemize}
\end{enumerate}
The restriction of $(h,\mathcal I)$ to a set $Y\subseteq X$ consists of the restriction of $h$ and the sets $S\in\mathcal I$ with $S\subseteq Y$. Admissibility passes to restrictions. For (A1) extend the weights by zero and intersect $S$ with $Y$. For (A2) restrict the patterns and the partitions.

For patterns and pairs on $0,\dots,n$, let $d_i$ delete position $i$ and renumber the others in increasing order. We identify subsets of the resulting face with subsets of the original positions by the same order-preserving correspondence.

\subsection{Labels give admissible pairs}\label{subsec:fiveviews}

Let $P$ be finite and nonempty. A \emph{heavy hull} is the convex hull of a set of more than $\frac5{12}\abs P$ sites. We also call these hulls labels. Every convex set with more than $\frac5{12}\abs P$ sites contains a heavy hull, so it suffices to meet all heavy hulls.

As in the proof of Lemma~\ref{lem:winding}, a direction is a vector $\alpha=(\alpha',\alpha'')$ with $\alpha'=\pm1$, and $\chi(\alpha,\beta)=1$ if $\alpha'\ne\beta'$ and $\alpha''+\beta''>0$, and $\chi(\alpha,\beta)=0$ otherwise. Let $T$ be a finite set. A \emph{view} with index set $T$ consists of a heavy hull $K$ and a direction $\alpha_j$ for every $j\in T$. Views $(K_x,(\alpha_{x,j})_{j\in T})$, $x\in X$, are \emph{coherent} if there are points $z_j$, $j\in T$, such that
\begin{equation}\label{eq:coherent}
  \alpha_{x,j}\cdot(y-z_j)>0\qquad\text{for all }x\in X,\ j\in T\text{ and }y\in K_x .
\end{equation}
Let $h_j$ be the pattern given by the matrix $\chi(\alpha_{x,j},\alpha_{y,j})$, $x,y\in X$. The \emph{pair of the views} is $(h,\mathcal I)$ with $h=\sum_{j\in T}h_j$, where $\mathcal I$ consists of all $S\subseteq X$ such that some site belongs to $K_x$ for every $x\in S$.

\begin{lemma}\label{lem:fiveviews}
The pair of finitely many coherent views with at most five indices is admissible.
\end{lemma}

\begin{proof}
We may assume that $T=\{1,\dots,5\}$. Otherwise we add indices $j$ with $\alpha_{x,j}=(1,0)$ for all $x$ and points $z_j$ far to the left. Then $h_j=0$ for these $j$. If $S\subseteq X$ and a point $p\in\RR^2$ belongs to every $K_x$ with $x\in S$, then~\eqref{eq:potential} with $w=p-z_j$ gives $\chi(\alpha_{x,j},\alpha_{y,j})=\varphi(\alpha_{x,j})+\varphi(\alpha_{y,j})$ for all $x,y\in S$. So $S$ is even for every $h_j$, and also for $h$.

(A1) For a site $p$ let $S_p=\{x\in X:p\in K_x\}\in\mathcal I$. Then
\[
  \sum_{p\in P}\sum_{x\in S_p}w_x=\sum_{x\in X}w_x\abs{K_x\cap P}>\tfrac5{12}\abs P\sum_{x\in X}w_x .
\]
So $\sum_{x\in S_p}w_x>\frac5{12}\sum_xw_x$ for some $p$.

(A2) We use the patterns $h_1,\dots,h_5$. Suppose that $h_j$ is odd on all four triples of $x_1,\dots,x_4$. Three directions with the same first coordinate give an even triple. So we may assume that $x_1,x_2$ have directions with first coordinate $1$ and $x_3,x_4$ have directions with first coordinate $-1$. Let $s_i$ be the second coordinates, and let $\chi_{ik}=1$ if $s_i+s_k>0$ and $\chi_{ik}=0$ otherwise, for $i\in\{1,2\}$ and $k\in\{3,4\}$. The four odd triples give $\chi_{13}\ne\chi_{23}$, $\chi_{14}\ne\chi_{24}$, $\chi_{13}\ne\chi_{14}$ and $\chi_{23}\ne\chi_{24}$. After an exchange of $x_3$ and $x_4$ we have $\chi_{13}=\chi_{24}=1$ and $\chi_{14}=\chi_{23}=0$. Then $s_1>-s_3\ge s_2$ and $s_2>-s_4\ge s_1$, a contradiction.

Now let $i\ne j$. For every $S\in\mathcal I$ choose a site $p_S$ that belongs to $K_x$ for all $x\in S$. By~\eqref{eq:coherent} the finitely many inequalities
\begin{equation}\label{eq:fivenear}
  \alpha_{x,i}\cdot(p_S-a)>0,\qquad\alpha_{x,j}\cdot(p_S-b)>0\qquad(x\in S\in\mathcal I)
\end{equation}
hold for all $a$ close to $z_i$ and all $b$ close to $z_j$. We choose $a$ and $b$ with different second coordinates and such that the line through $a$ and $b$ contains no $p_S$ (Figure~\ref{fig:fivec}(a)). This is possible, since each of these conditions excludes only the zeros of a nonzero polynomial in $(a,b)$. The line is not horizontal, so it has a normal vector $n$ with first coordinate $1$, and $n$ and $-n$ are directions. Since $n\cdot a=n\cdot b$, we have $n\cdot(p_S-a)=n\cdot(p_S-b)\ne0$ for all $S\in\mathcal I$. Let $\mathcal U$ consist of the sets $S$ for which this number is positive, and let $\mathcal V$ consist of the others.

Let $S\in\mathcal U$ and $x,y\in S$. By~\eqref{eq:fivenear} the vector $p_S-a$ has positive inner product with $\alpha_{x,i}$, $\alpha_{y,i}$ and $n$. So~\eqref{eq:potential} with $w=p_S-a$ gives
\[
  \chi(\alpha_{x,i},\alpha_{y,i})=\chi(\alpha_{x,i},n)+\chi(\alpha_{y,i},n) .
\]
The function $f(x)=\chi(\alpha_{x,i},n)$ does not depend on $S$. Hence $h_i$ is flat on $\mathcal U$. With $b$ in place of $a$ we see that $h_j$ is flat on $\mathcal U$. For $\mathcal V$ we use $-n$ in place of $n$.
\end{proof}

\subsection{A residue modulo 16}\label{subsec:fiveresidue}

An explicit formula gives a number $Q(h)$ with the right parity that vanishes if two consecutive positions are twins. To obtain the alternating sums we add $0$ or $8$ to it. The next four lemmas use a single table of residues, specified and checked in Subsection~\ref{subsec:fivefinite}.

\paragraph{The formula.} In this paragraph the values of $h$ are the integers $0$ and $1$. For positions $a<b<c<\cdots$ put
\begin{align*}
  U(a,b,c,d)&=h(b,c,d)-h(a,c,d)+h(a,b,d)-h(a,b,c),\\
  G(a,b,c,d,e)&=h(a,b,c)\,h(c,d,e)+h(a,d,e)\,U(a,b,c,d)+h(a,b,e)\,U(b,c,d,e),\\
  H(a_0,\dots,a_5)&=\sum_{k=0}^5(-1)^kG(a_0,\dots,\widehat{a_k},\dots,a_5).
\end{align*}
For a pattern $h$ on the positions $0,\dots,8$ let
\begin{equation}\label{eq:fiveQ}
\begin{aligned}
  Q(h)={}&G(0,1,2,3,4)\,G(4,5,6,7,8)+\sum_{i=0}^3G(0,\dots,i,i+5,\dots,8)\,H(i,\dots,i+5)\\
  &+h(0,1,2)\,U(2,3,4,5)\,U(5,6,7,8) .
\end{aligned}
\end{equation}
By~\eqref{eq:fivequad} the number $U$ is even. So $G(a,b,c,d,e)\equiv h(a,b,c)\,h(c,d,e)$ modulo $2$, and by the product rule before~\eqref{eq:products} $H$ is even. Therefore
\begin{equation}\label{eq:fiveparity}
  Q(h)\equiv h(0,1,2)\,h(2,3,4)\,h(4,5,6)\,h(6,7,8)\pmod2 .
\end{equation}
Now let the positions $i$ and $i+1$ be twins. Then $h$ vanishes on triples that contain both. If a list of increasing positions contains both, then the deletion of $i$ and the deletion of $i+1$ give equal values with opposite signs. Hence $U=0$ on such lists. In each of the three products in $G$ one factor contains both positions if the list does, so $G=0$ on such lists, and therefore also $H=0$. Each product in~\eqref{eq:fiveQ} has a factor whose list contains both $i$ and $i+1$. So $Q(h)=0$.

\paragraph{Excluded patterns.} A pattern \emph{contains} a pattern $g$ on $m$ elements if its restriction to some $m$ elements is isomorphic to $g$. A pattern on nine positions is \emph{excluded} if one of the following holds.
\begin{enumerate}
\item[(E1)] Some five positions contain no even triple, or some eight positions contain no even set of size four.
\item[(E2)] It contains one of the two patterns on $0,\dots,7$ that are given by the graphs with the edges
\[
  16,17,25,27,34,37,45,46,56\qquad\text{and}\qquad04,06,15,16,24,25,27,37,45 .
\]
\end{enumerate}
A pattern $h$ on ten positions is excluded if one of the following holds.
\begin{enumerate}
\item[(E3)] Some $d_ih$ is excluded, or $h$ has no even set of size five.
\item[(E4)] It is isomorphic to one of the $25$ patterns listed at the beginning of the file \texttt{trees512.txt}.
\end{enumerate}

\paragraph{Special patterns.} We define three patterns $g_0,g_1,g_2$ on the positions $0,\dots,8$, each with some families of even sets. For $g_0$ arrange the positions in an array, with position $3r+c$ in row $r$ and column $c$, $0\le r,c\le2$. Put $g_0=R+C$, where $R=1$ on triples in three different rows, $R=0$ on all other triples, and $C$ is defined in the same way with columns. For every permutation $\tau$ of $\{0,1,2\}$ there is one family. It consists of the set of the three cells $(r,\tau(r))$ and, for each of the other six cells $(r,c)$, the set of the four cells outside row $r$ and column $c$. The patterns $g_1$ and $g_2$ are given by the graphs with the edges
\begin{align*}
  g_1:&\quad12,17,26,36,37,38,45,46,47,58,67,\\
  g_2:&\quad12,14,17,24,26,34,35,36,37,45,58,67 .
\end{align*}
We write sets of positions as words. Let $\mathcal S=\{1267,1347,2346,358,458\}$ and
\begin{align*}
  \mathcal A&=\mathcal S\cup\{0156,0278\},&\mathcal C&=\mathcal S\cup\{0156,0238,0478,257\},\\
  \mathcal B&=\mathcal S\cup\{0168,0257\},&\mathcal D&=\mathcal S\cup\{0138,0257,0468,156\} .
\end{align*}
The families of $g_1$ are $\mathcal A$ and $\mathcal B$, and those of $g_2$ are $\mathcal A$, $\mathcal B$, $\mathcal C$ and $\mathcal D$. A pattern is \emph{special} if it is isomorphic to $g_0$, $g_1$ or $g_2$, and \emph{red} if it is isomorphic to $g_1$ or $g_2$. For a special pattern $h$ let $\Phi(h)$ consist of the images of the families of $g_i$ under the isomorphisms from $g_i$ to $h$. The automorphisms of $g_i$ permute its families, so one isomorphism gives all of $\Phi(h)$. If $h$ is red, then exactly two members of $\Phi(h)$ consist of seven sets, and we denote the union of these two families by $W(h)$. In particular $W(g_1)=W(g_2)=\mathcal W$ with $\mathcal W=\mathcal A\cup\mathcal B$.

\begin{lemma}\label{lem:fivelift}
There are residues $q(h)\in\mathbb Z/16$ for all patterns $h$ on the positions $0,\dots,8$ that are neither excluded nor special, and residues $q(h;\mathcal F)\in\mathbb Z/16$ for all special patterns $h$ on these positions and all $\mathcal F\in\Phi(h)$, with the following properties.
\begin{enumerate}
\item[(i)] All these residues are congruent to $h(0,1,2)\,h(2,3,4)\,h(4,5,6)\,h(6,7,8)$ modulo $2$.
\item[(ii)] Special patterns have no twins. If $h$ is neither excluded nor special and two consecutive positions are twins, then $q(h)=0$.
\item[(iii)] Let $h$ be a pattern on the positions $0,\dots,9$ that is not excluded, choose a family $\mathcal F_i\in\Phi(d_ih)$ for every $i$ for which $d_ih$ is special, and put
\begin{equation}\label{eq:fivesum}
  \Sigma(h;(\mathcal F_i))=\sum_{i=0}^9(-1)^iq(d_ih;\mathcal F_i)\in\mathbb Z/16,
\end{equation}
where $\mathcal F_i$ is omitted if $d_ih$ is not special. This sum is $0$ or $8$. It is $0$ if no $d_ih$ is special. If it is $0$ and the ten positions are permuted, both in $h$ and in the families $\mathcal F_i$, then it remains $0$.
\end{enumerate}
\end{lemma}

\begin{lemma}\label{lem:fiveforced}
Let $(h,\mathcal I)$ be an admissible pair on nine or ten positions.
\begin{enumerate}
\item[(a)] The pattern $h$ is not excluded.
\item[(b)] If $h$ is special, then $\mathcal F\subseteq\mathcal I$ for some $\mathcal F\in\Phi(h)$.
\item[(c)] Let $h$ have ten positions, choose families $\mathcal F_i$ as in Lemma~\ref{lem:fivelift}\textup{(iii)}, and suppose that $\mathcal F_i\subseteq\mathcal I$ for all of them. If $\Sigma(h;(\mathcal F_i))=8$, then for some $i$ the pattern $d_ih$ is red and $W(d_ih)\subseteq\mathcal I$.
\end{enumerate}
\end{lemma}

\begin{lemma}\label{lem:fivefour}
Let $h$ be a pattern on $0,\dots,8$ such that all members of $\mathcal W$ are even. Then $h$ is red with $W(h)=\mathcal W$ if and only if
\begin{equation}\label{eq:fivefour}
  h(0,1,2)=h(0,5,8)=h(1,2,3)=h(3,4,5)=1 .
\end{equation}
In this case $\mathcal A$ and $\mathcal B$ are the two members of $\Phi(h)$ with seven sets.
\end{lemma}

For $0\le j\le8$ let $\mathcal A^j$ and $\mathcal B^j$ arise from $\mathcal A$ and $\mathcal B$ when $j$ is replaced by $9$ in all sets.

\begin{lemma}\label{lem:fivetypes}
Let $(h,\mathcal I)$ be an admissible pair on $0,\dots,9$ such that $\mathcal W\subseteq\mathcal I$ and $d_9h$ satisfies~\eqref{eq:fivefour}. Then $h$ has one of the following types.
\begin{itemize}
\item Type $\mathcal A$: only $d_9h$ is special, $\Sigma(h;\mathcal A)=0$ and $\Sigma(h;\mathcal B)=8$.
\item Type $\mathcal B$: only $d_9h$ is special, $\Sigma(h;\mathcal B)=0$ and $\Sigma(h;\mathcal A)=8$.
\item Type $j$ with $0\le j\le8$: only $d_jh$ and $d_9h$ are special, $d_jh$ is red, and $\mathcal A^j$ and $\mathcal B^j$ are its families with seven sets. The sum is $0$ for the choices $(\mathcal A^j,\mathcal A)$ and $(\mathcal B^j,\mathcal B)$ of $(\mathcal F_j,\mathcal F_9)$ and $8$ for the choices $(\mathcal A^j,\mathcal B)$ and $(\mathcal B^j,\mathcal A)$. Moreover $\mathcal A^j\subseteq\mathcal I$ or $\mathcal B^j\subseteq\mathcal I$.
\end{itemize}
Let $(h',\mathcal I)$ be another pair with these properties and the same $\mathcal I$. If $h$ and $h'$ have different types, then, up to an exchange of $h$ and $h'$, either $h$ has type $\mathcal A$, $h'$ has type $j$ and $\mathcal B^j\not\subseteq\mathcal I$, or $h$ has type $\mathcal B$, $h'$ has type $j$ and $\mathcal A^j\not\subseteq\mathcal I$.
\end{lemma}

\subsection{The finite checks}\label{subsec:fivefinite}

The C++ program \texttt{check512.cpp} takes two files with data, \texttt{table512.bin} of $524\,384$ bytes and \texttt{trees512.txt} of $34\,975$ bytes. The first determines the residues $q$, and the second contains proof trees. All computations use integers and bits.
Pattern codes are defined below under \emph{Reading the table}. A set $S$ has mask $\sum_{i\in S}2^i$. The tree file starts with $25$ followed by that many pairs of a pattern code and a tree. A tree is written in preorder. A branch gives the mask of $S$, then the trees for absence and presence in that order. A weight leaf gives its weights in position order. The tags \texttt{x} and \texttt{k} in the type check indicate a refutation tree and a retained pattern, respectively.

\paragraph{Weights.} In (E1) and in the second part of (E3) give the weight $1$ to the five, eight or ten positions and $0$ to all others. Then (A1) fails for every $\mathcal I$, because $12\cdot2<5\cdot5$, $12\cdot3<5\cdot8$ and $12\cdot4<5\cdot10$. In (E2) give the positions $0,\dots,7$ of the copy the weights $1,1,1,1,2,2,2,2$ and $1,1,2,1,2,2,2,1$, respectively. In both cases the total weight is $12$, and the largest weight of an even set is $5$. So (A1) fails again. This proves Lemma~\ref{lem:fiveforced}(a), except for the $25$ patterns in (E4).

\paragraph{Proof trees.} For a pattern $h$ on ten or nine positions $X$, families $\mathcal K\subseteq\mathcal L$ of even sets and further families $\mathcal G_1,\dots,\mathcal G_r$, $r\ge0$, consider the following claim. \emph{If $(h,\mathcal I)$ is admissible and $\mathcal K\subseteq\mathcal I\subseteq\mathcal L$, then $\mathcal G_k\subseteq\mathcal I$ for some $k$.} For $r=0$ this means that there is no such $\mathcal I$. A proof tree for the claim is a finite rooted tree. Each node has families $\mathcal K$ and $\mathcal L$, starting with the given ones at the root, and it is of one of four kinds.
\begin{enumerate}
\item[(w)] A leaf with integers $w_x\ge0$, not all zero, such that $12\sum_{x\in S}w_x\le5\sum_{x\in X}w_x$ for all $S\in\mathcal L$. This contradicts (A1).
\item[(s)] A leaf where no patterns $h_1,\dots,h_5$ satisfy (A2) with $\mathcal K$ in place of $\mathcal I$. This contradicts (A2), because $\mathcal K\subseteq\mathcal I$.
\item[(g)] A leaf where for some $k$ every member of $\mathcal G_k$ is contained in a member of $\mathcal K$. Then $\mathcal G_k\subseteq\mathcal I$.
\item[(b)] A node with a set $S\in\mathcal L$ and two children. For the first child all sets that contain $S$ are removed from $\mathcal L$, and for the second one $S$ is added to $\mathcal K$. They correspond to the cases $S\notin\mathcal I$ and $S\in\mathcal I$.
\end{enumerate}
In (s) we may drop the members of $\mathcal K$ that are contained in other members. The patterns for which all members of $\mathcal K$ are even form a vector space $V$ over $\mathbb F_2$, and those that are flat on $\mathcal K$ form a subspace $V_0$. The program enumerates $V$. For each nonzero class modulo $V_0$ with a representative having no four positions with all four triples odd, it takes one such representative and lists the partitions of $\mathcal K$ for which this representative is flat on both parts. This list depends only on the class, since adding a pattern flat on $\mathcal K$ preserves flatness on every subfamily. To test flatness, form the graph of the pairs in a common member of the subfamily. The edge values must sum to zero on every cycle. It suffices to check the fundamental cycles of a spanning forest, since the path sums from a root in each component then give the required potential. If $h_1,\dots,h_5$ satisfied (A2) with $\mathcal K$, then we could omit the classes that are zero and cancel equal classes in pairs. So the class of $h$ would be the sum of at most five different nonzero classes, each with at least one partition and any two with a common partition. The program checks that there is no such sum.

The file contains $498$ trees for $494$ distinct claims. Together they have $3032$ nodes, namely $1079$, $532$, $154$ and $1267$ of the kinds (w), (s), (g) and (b). Unless stated otherwise, $\mathcal L$ consists of all even sets of $h$.

\begin{proof}[Proof of Lemma~\ref{lem:fivelift} (computation)]
A pattern on $0,\dots,n$ is given by the bits $h(0,i,j)$, $1\le i<j\le n$. So there are $2^{28}$ patterns on nine positions and $2^{36}$ on ten positions. The program first computes a table of all residues in the lemma from the file \texttt{table512.bin}, as described at the end of this subsection. Then it checks the following statements.
\begin{enumerate}
\item[(1)] The automorphisms of $g_0,g_1,g_2$ permute the given families, all sets in these families are even, no two positions of $g_0,g_1,g_2$ are twins, and special patterns are not excluded.
\item[(2)] For each of the $99\,894\,470$ patterns on nine positions that are not excluded, among them $186\,480$ special ones, all residues are congruent to $Q(h)$ modulo $8$, (i) holds, and (ii) holds.
\item[(3)] Let $h$ be a pattern on ten positions such that no $d_ih$ is excluded or special and the sum in~\eqref{eq:fivesum} is not $0$. Then $h$ has no even set of size five or satisfies (E4).
\item[(4)] Let $h$ be a pattern on ten positions that is not excluded by (E3), and let some $d_ih$ be special. Then the sum in~\eqref{eq:fivesum} is $0$ or $8$ for every choice of the families $\mathcal F_i$, and the last statement in (iii) holds.
\end{enumerate}
For (3) and (4) the program goes through the $2^8$ extensions $h$ of each pattern $d_9h$ in (2). There are $11\,955\,485\,504$ patterns $h$ for which no $d_ih$ is excluded. For $128\,903\,040$ of them some $d_ih$ is special. For $53\,902\,800$ of the others the sum is not $0$. For (4) we move a special face to the first nine positions and identify it with $g_0$, $g_1$ or $g_2$.
Of the $3\cdot2^8$ resulting extensions, $247$ pass (E3). For these the program computes the sums for all family choices and compares them under all isomorphisms between the extensions. It also compares each pattern in (4) with one such extension, transporting the families in each comparison. The run takes about fifteen minutes of processor time.
\end{proof}

\begin{proof}[Proof of Lemma~\ref{lem:fiveforced} (computation)]
(a) For each of the $25$ patterns in (E4) the file has a proof tree with $\mathcal K=\varnothing$ and $r=0$.

(b) For each of the patterns $g_0,g_1,g_2$ it has a proof tree with $\mathcal K=\varnothing$, where $\mathcal G_1,\dots,\mathcal G_r$ are the families of this pattern.

(c) By (a) and Lemma~\ref{lem:fivelift}(iii) some $d_ih$ is special. By the last statement in (iii) we may permute the positions, so we assume that $d_9h\in\{g_0,g_1,g_2\}$. Each of the $247$ extensions passing (E3) has at most two special faces. There are $1114$ choices of an extension and families $\mathcal F_i$ with sum $8$. Put $\mathcal K=\bigcup_i\mathcal F_i$ and take as goals the families $W(d_ih)$ over the red faces. The automorphisms of the prescribed face, extended to fix $9$, give $114$ orbits on the choices. In each orbit the program keeps all choices minimizing the extension code and then the sorted list of masks of the members of $\mathcal K$, in lexicographic order. Four orbits have two minimizers each. The file gives a tree for each of the $118$ retained choices. The automorphisms carry along the hypotheses and goals, so this covers every choice.
\end{proof}

\begin{proof}[Proof of Lemma~\ref{lem:fivefour} (computation)]
Among the $2^{28}$ patterns on $0,\dots,8$ exactly eight satisfy~\eqref{eq:fivefour} and have only even sets in $\mathcal W$. The program also goes through all permutations of the nine positions that map $\mathcal W$ to itself. They permute $\mathcal A$ and $\mathcal B$, and they carry $g_1$ and $g_2$ exactly to these eight patterns. Hence these are the red patterns $h$ with $W(h)=\mathcal W$, and $\mathcal A,\mathcal B$ are their families with seven sets.
\end{proof}

\begin{proof}[Proof of Lemma~\ref{lem:fivetypes} (computation)]
By Lemma~\ref{lem:fivefour} there are $8\cdot2^8$ patterns $h$ such that $d_9h$ satisfies~\eqref{eq:fivefour} and all members of $\mathcal W$ are even. Of these, $568$ are not excluded by (E3). For $232$ of them the file has a proof tree with $\mathcal K=\mathcal W$ and $r=0$. The program checks that each of the other $336$ patterns has one of the types, apart from the last statement in type $j$. There are $112$ patterns of type $\mathcal A$, $112$ of type $\mathcal B$, and $112$ of the other types.

For the last statement in type $j$, Lemma~\ref{lem:fiveforced}(b) gives $\mathcal F\subseteq\mathcal I$ for some $\mathcal F\in\Phi(d_jh)$. For each of the $112$ pairs of a pattern $h$ of such a type and a family $\mathcal F\in\Phi(d_jh)$ with nine sets the file has a proof tree with $\mathcal K=\mathcal W\cup\mathcal F$, $\mathcal G_1=\mathcal A^j$ and $\mathcal G_2=\mathcal B^j$.

Finally let $h$ and $h'$ have different types. If $h$ has type $\mathcal A$ and $h'$ has type $j$, then suppose that $\mathcal B^j\subseteq\mathcal I$, and put $\mathcal K=\mathcal W\cup\mathcal B^j$. If $h$ has type $\mathcal B$ and $h'$ has type $j$, then use $\mathcal A^j$ in the same way. In all other cases, up to an exchange of $h$ and $h'$, let $\mathcal K=\mathcal W$. We have to show that there is no $\mathcal I\supseteq\mathcal K$ for which both pairs are admissible. This is clear if some member of $\mathcal K$ is not even for $h$. There remain $18\,624$ combinations. The members of $\mathcal I$ are even for $h$ and for $h'$. Let $\mathcal L$ be the family of all sets with this property. The file has $56$ vectors of weights. In all but eight of the combinations one of them satisfies the condition in (w) for $\mathcal L$. For each of the remaining eight the file has a proof tree for the pattern $h$, the families $\mathcal K$ and $\mathcal L$, and $r=0$.
\end{proof}

\paragraph{Reading the table.} For a list of indices use the pattern obtained by substituting those indices into $h$, allowing repetitions. To encode a pattern on $0,\dots,n$, start with $B_1=0$ and form
\[
  B_j=2^{j-1}B_{j-1}+\sum_{i=1}^{j-1}2^{i-1}h(0,i,j)\qquad(2\le j\le n).
\]
The code is $B_n$. Read the bits of each byte from least to most significant. Every bit is a correction $e$ in $q=Q+8e$. The first two blocks of $2^{21}$ bits belong to the lists $(1,0,1,\dots,7)$ and $(7,0,1,\dots,7)$, respectively, in increasing order of the eight-position code. The next four bits belong to $g_0$ with the family of the identity $\tau$, to $g_1$ with $\mathcal A$, to $g_2$ with $\mathcal A$ and to $g_2$ with $\mathcal C$. The next $760$ bits belong to the least codes in the permutation classes of the patterns on nine positions that are neither excluded nor special, in increasing order. Ignore the last four bits.

The program computes the other values from the equation $\Sigma=0$ for the lists $(j,0,1,\dots,8)$ with $j=1,8$. Deleting the initial or the original $j$ gives the current pattern or the one with $j$ moved to the front. The other deletions give lists from the corresponding block, except that for $j=1$ deleting $0$ gives consecutive twins and the value $0$. So the equation gives the value after the move, and the two moves generate all permutations. Each class is traversed with a stack, with $j=1$ before $j=8$. For each of the four special starting values we traverse all $9!$ orderings of the corresponding $g_i$, carrying the starting family with the positions. On the two special deletions of $(j,0,1,\dots,8)$ use the same family on the original elements, identifying either surviving copy of $j$ with $j$. All other deletions have twins. The automorphisms of $g_i$ carry the starting families to all the listed families. The program checks that $q(h;\mathcal F)$ is well defined. Checks (1) to (4) validate the table without assuming that different paths give the same values.

\subsection{Cancellation over sets of probes}\label{subsec:fivecancel}

We assign a residue to every admissible pair on nine positions. Fix a linear order on the families of subsets of $\{0,\dots,8\}$ in which every family of seven sets precedes every family of nine sets. For an admissible pair $(h,\mathcal I)$ on $0,\dots,8$ with $h$ special let $\mathcal F(h,\mathcal I)$ be the first family $\mathcal F\in\Phi(h)$ with $\mathcal F\subseteq\mathcal I$. It exists by Lemma~\ref{lem:fiveforced}(b). Put
\[
  q(h,\mathcal I)=q\bigl(h;\mathcal F(h,\mathcal I)\bigr)\text{ if $h$ is special,}\qquad q(h,\mathcal I)=q(h)\text{ otherwise.}
\]
For an admissible pair $(h,\mathcal I)$ on $0,\dots,9$ let
\[
  \Delta(h,\mathcal I)=\sum_{i=0}^9(-1)^iq\bigl(d_i(h,\mathcal I)\bigr)\in\{0,8\} .
\]
A position $i$ is \emph{double} for $(h,\mathcal I)$ if $d_ih$ is red and $W(d_ih)\subseteq\mathcal I$. By Lemma~\ref{lem:fiveforced}(c) there is a double position if $\Delta(h,\mathcal I)=8$.

\begin{lemma}\label{lem:fivecompare}
Let $(h,\mathcal I)$ and $(h',\mathcal I)$ be admissible pairs on $0,\dots,9$ with the same family $\mathcal I$. Suppose that a position $i$ is double for both of them and that $W(d_ih)=W(d_ih')$. Then $\Delta(h,\mathcal I)=\Delta(h',\mathcal I)$. Both pairs have the same double positions $k$, and $W(d_kh)=W(d_kh')$ for each of them.
\end{lemma}

\begin{proof}
Write $\mathcal F_k$ and $\mathcal F_k^{\prime}$ for the chosen families on the special faces of the respective pairs. Permute the positions so that $i$ becomes $9$ and $W(d_ih)$ becomes $\mathcal W$. Carry along the two pairs, their choices and the order on each face. On a face special for both pairs this transported order is common to them and still puts families of seven sets before families of nine sets. By Lemma~\ref{lem:fivelift}(iii) applied to the permutation and its inverse, each transported sum has its original value. By Lemma~\ref{lem:fivefour} the patterns $d_9h$ and $d_9h'$ satisfy~\eqref{eq:fivefour}, and $\mathcal A$ and $\mathcal B$ are the families with seven sets for both of them. Both are contained in $\mathcal I$. Since the linear order is the same for $h$ and $h'$, we have $\mathcal F_9=\mathcal F'_9\in\{\mathcal A,\mathcal B\}$. We use the types from Lemma~\ref{lem:fivetypes}.

If both patterns have type $\mathcal A$ or both have type $\mathcal B$, then the two sums are equal, and $9$ is the only double position for both. Now let both have type $j$. The families with seven sets for $d_jh$ and for $d_jh'$ are $\mathcal A^j$ and $\mathcal B^j$, and at least one of them is contained in $\mathcal I$. So $\mathcal F_j=\mathcal F'_j$ is the first of those that are contained in $\mathcal I$, and the two sums are equal. For both patterns $j$ is a double position if and only if $\mathcal A^j\cup\mathcal B^j\subseteq\mathcal I$, and the only other double position is $9$.

Let $h$ have type $\mathcal A$ and $h'$ type $j$. Then $\mathcal B^j\not\subseteq\mathcal I$, so $\mathcal F'_j=\mathcal A^j$. Hence both sums are $0$ if $\mathcal F_9=\mathcal A$, and both are $8$ if $\mathcal F_9=\mathcal B$. The position $j$ is not double for $h'$, so $9$ is the only double position for both. The case of the types $\mathcal B$ and $j$ is the same with $\mathcal A$ and $\mathcal B$ exchanged. By Lemma~\ref{lem:fivetypes} there are no other cases.
\end{proof}

For a view $x$ with an index set that contains $T$ let $x|_T$ be the view with the same label and the directions with indices in $T$.

\begin{lemma}\label{lem:fivecancel}
Let $x_0,\dots,x_9$ be coherent views with the index set $\{1,\dots,5\}$. For $T\subseteq\{1,\dots,5\}$ let $(h_T,\mathcal I)$ be the pair of the views $x_0|_T,\dots,x_9|_T$. Then
\[
  \sum_{T\subseteq\{1,\dots,5\}}(-1)^{\abs T}\Delta(h_T,\mathcal I)=0\qquad\text{in }\mathbb Z/16 .
\]
\end{lemma}

\begin{proof}
The family $\mathcal I$ depends only on the labels, so it is the same for all $T$, and $h_T=\sum_{j\in T}h_j$. By Lemma~\ref{lem:fiveviews} the pairs are admissible. For a set $T$ with $\Delta(h_T,\mathcal I)=8$ let $i$ be the least double position, and let $W=W(d_ih_T)$. The \emph{key} of $T$ consists of $i$ and $W$. We divide these sets $T$ into classes according to their keys.

Fix a key $(i,W)$ that occurs. Choose a bijection from $\{0,\dots,9\}\setminus\{i\}$ to $\{0,\dots,8\}$ that maps $W$ to $\mathcal W$, and let $t_1,\dots,t_4$ be the triples that are mapped to the four triples in~\eqref{eq:fivefour}. We claim that the sets $T$ with this key are exactly the sets with
\begin{equation}\label{eq:fivebits}
  \sum_{j\in T}h_j(t_k)=1\qquad(k=1,2,3,4).
\end{equation}
All members of $W$ belong to $\mathcal I$, so they are even for every $h_T$. By Lemma~\ref{lem:fivefour} a set $T$ satisfies~\eqref{eq:fivebits} if and only if $d_ih_T$ is red with $W(d_ih_T)=W$. In particular every $T$ with the key $(i,W)$ satisfies~\eqref{eq:fivebits}. Conversely let $T'$ satisfy~\eqref{eq:fivebits}, and let $T$ have the key $(i,W)$. Then $i$ is a double position for $h_T$ and for $h_{T'}$ with the same family $W$. By Lemma~\ref{lem:fivecompare} we have $\Delta(h_{T'},\mathcal I)=8$, and $T'$ has the same double positions as $T$, with the same families. So $T'$ has the key $(i,W)$.

The equations~\eqref{eq:fivebits} are four linear equations over $\mathbb F_2$ in the five bits that describe $T$. They have a solution, so the number of solutions is $2$ to a positive power. Hence every class has an even number of members. Since $8=-8$ in $\mathbb Z/16$, the sum over each class is $0$.
\end{proof}

For nine coherent views with at most five indices and with the pair $(h,\mathcal I)$ let $q(x_0,\dots,x_8)=q(h,\mathcal I)$. If the index set is $\{1,\dots,5\}$, then let
\[
  \hat q(x_0,\dots,x_8)=\sum_{T\subseteq\{1,\dots,5\}}(-1)^{\abs T}q(x_0|_T,\dots,x_8|_T)\in\mathbb Z/16 .
\]
These functions have the following properties.
\begin{enumerate}
\item[(Q1)] For ten coherent views with at most five indices,
$\sum_{i=0}^9(-1)^i\theta(x_0,\dots,\widehat{x_i},\dots,x_9)=0$
for $\theta=\pm2q$, and also for $\theta=\hat q$ on the full index set $\{1,\dots,5\}$.
\item[(Q2)] On nine coherent views with two consecutive views equal, $q$ and, when defined, $\hat q$ vanish.
\item[(Q3)] On nine coherent views with the full index set, $\hat q=0$ if some $h_j=0$.
\end{enumerate}
In (Q1) the sum for $q$ is $\Delta\in\{0,8\}$, so it vanishes after multiplication by $2$, and the statement for $\hat q$ is Lemma~\ref{lem:fivecancel}. Equal views are twins in the pattern, so (Q2) follows from Lemma~\ref{lem:fivelift}(ii). For (Q3) note that $T$ and $T\cup\{j\}$ give the same pair for $j\notin T$, and their terms cancel.

\subsection{Signed sums over a grid}\label{subsec:fivesums}

From now on $P$ is nonempty, and we suppose that no five points meet all heavy hulls.

\paragraph{Placements.} As in Lemma~\ref{lem:winding}, scale so that the labels lie in $[-1,1]^2$ and let $d$ denote distance in the maximum norm. On $D^5$, where $D=[-4,4]^2$, the function $p\mapsto\max_K\min_jd(p_j,K)$ is positive even for coincident probes. It is continuous since there are finitely many compact labels $K$. Choose $\delta\in(0,1)$ smaller than its minimum. The square $D$ is divided into $N^2$ squares with side length $8/N<\delta$, and pairs $(r,s)$ with $0\le r,s\le N$ stand for the grid points. A \emph{placement} $p=(p_1,\dots,p_5)$ consists of five grid points. As in Lemma~\ref{lem:winding}, choose a label $\ell(p)$ at distance greater than $\delta$ from all five probes. The label depends only on the unordered list of the five points that remain when every point on the boundary of $D$ is replaced by the corner $(0,0)$. Choose a single direction $\alpha(K,u)$ as in that proof for each occurring pair of a label and a grid point, using the same boundary table. Set $\alpha_j(p)=\alpha(\ell(p),p_j)$ for every $j$. If $z$ is the lower left corner of a square of the grid that contains $p_j$, then $\alpha_j(p)\cdot(y-z)>0$ for all $y\in\ell(p)$ by~\eqref{eq:seeslabel}.

For $T\subseteq\{1,\dots,5\}$ the $T$-\emph{view} of $p$ consists of $\ell(p)$ and the directions $\alpha_j(p)$ with $j\in T$. If for each $j\in T$ the points $p_j$ of some placements lie in one square of the grid, then the $T$-views of these placements are coherent.

We call two lists of views of the same length \emph{equivalent} if they have the same labels in the same order and a bijection between their index sets carries the patterns $h_j$ of the first list to those of the second one. Equivalence passes to corresponding sublists. On equivalent lists of nine coherent views, $q$ and, when defined, $\hat q$ agree, since the bijection matches the subsets of indices and preserves their sizes. We need the following \emph{boundary rule}. Suppose that in a list of placements all points $p_j$ lie on one side of $D$, and replace them by points that also lie on one side of $D$. Then the lists of $T$-views before and after the replacement are equivalent, and $h_j=0$ for both if $j\in T$. Indeed, the labels and the other directions do not change. On the left, right and upper side $\chi=0$ for any two of the directions. On the lower side $\chi=1$ exactly if one of the two points is the corner $(0,0)$ and the other is not, and among three points the number of such pairs is even.

\paragraph{Simplices.} For positive integers $M_1,\dots,M_8$ let $\Lambda=\prod_{m=1}^8\{0,\dots,M_m\}$. We divide the eight coordinates into four pairs of consecutive ones. Let $\Gamma$ be a group of permutations of these four pairs that exchanges only pairs with the same ranges. For $\beta\in\Lambda$ with $\beta_m<M_m$ for all $m$ and a permutation $\pi$ of $\{1,\dots,8\}$ let $\sigma(\beta,\pi)=(u_0,\dots,u_8)$, where $u_0=\beta$ and $u_i$ arises from $u_{i-1}$ when the coordinate with number $\pi(i)$ is increased by $1$. Its sign is $\sign(\sigma)=\sign(\pi)$. The group $\Gamma$ acts freely on these simplices, and it preserves the sign, since an exchange of two pairs changes $\pi$ by two transpositions. Let $\sum^*_\sigma$ be the sum over one simplex from each orbit of $\Gamma$. By a \emph{boundary replacement} we mean that a coordinate that equals its maximum $M_m$ in all points of a list is replaced by $0$ in all of them.

Let $F$ be a function on the lists $d_i\sigma$ of eight points, with values in $\mathbb Z/16$ or $\mathbb F_2$, that does not change under $\Gamma$ and under boundary replacements. Then
\begin{equation}\label{eq:fivecycle}
  {\sum_\sigma}^*\sign(\sigma)\sum_{i=0}^8(-1)^iF(d_i\sigma)=0 .
\end{equation}
This is the signed analogue of~\eqref{eq:cycle}. For $1\le i\le7$ let $\sigma'$ arise from $\sigma$ when $\pi(i)$ and $\pi(i+1)$ are exchanged. Then $d_i\sigma'=d_i\sigma$ and $\sign(\sigma')=-\sign(\sigma)$. The simplices $\sigma$ and $\sigma'$ lie in different orbits, because an element of $\Gamma$ other than the identity changes at least four places of $\pi$. This swap commutes with $\Gamma$, so the terms cancel in pairs on the orbits. Now let $\sigma''=\sigma(\beta'',\pi'')$, where $\pi''=(\pi(2),\dots,\pi(8),\pi(1))$ and $\beta''$ is the point $u_1$ of $\sigma$, with the coordinate number $\pi(1)$ replaced by $0$ if it is maximal. The map $\sigma\mapsto\sigma''$ is a bijection and commutes with $\Gamma$. The lists $d_8\sigma''$ and $d_0\sigma$ are equal up to a boundary replacement. A cyclic shift of eight elements is odd, so $\sign(\sigma'')=-\sign(\sigma)$, and the terms with $F(d_0\sigma)$ and $F(d_8\sigma)$ cancel.

\paragraph{Systems of motions.} A \emph{motion} assigns a view to each point of $\Lambda$, with a fixed index set of size at most five. We add over several motions at the same time, because $\Gamma$ may permute them. A \emph{system} $\mathbf x=(x_e)_{e\in E}$ is a finite family of motions together with a function $\theta_e\in\{\hat q,2q,-2q\}$ for every $e\in E$, where $\theta_e=\hat q$ is allowed only if $x_e$ has the index set $\{1,\dots,5\}$. Let $\mathbf x^0$ and $\mathbf x^1$ be systems with the same set $E$, the same index sets and the same functions $\theta_e$. They are \emph{compatible} if the following holds.
\begin{enumerate}
\item[(V1)] For every $e\in E$ and every simplex $\sigma=(u_0,\dots,u_8)$ the views $x_e^\lambda(u_i)$ with $\lambda\in\{0,1\}$ and $0\le i\le8$ are coherent.
\item[(V2)] For every $\gamma\in\Gamma$ there is a permutation $e\mapsto\gamma e$ of $E$ with $\theta_{\gamma e}=\theta_e$ such that for every $\sigma$ the lists of the views $x_e^\lambda(u_i)$ and of the views $x_{\gamma e}^\lambda(\gamma u_i)$, both indexed by the pairs $(\lambda,i)$, are equivalent.
\item[(V3)] For every $e\in E$ and every face $d_i\sigma$, apply a boundary replacement at both levels. The combined list of views, indexed by the level and the position in the face, must be equivalent to the original combined list.
\end{enumerate}
A system is \emph{regular} if it is compatible with itself. Each of two compatible systems is regular by restriction to one level and duplication of that level. For a regular system put
\[
  I(\mathbf x)={\sum_\sigma}^*\sign(\sigma)\sum_{e\in E}\theta_e\bigl(x_e(u_0),\dots,x_e(u_8)\bigr)\in\mathbb Z/16 .
\]
By (V2) this does not depend on the choice of simplices in the orbits.

\begin{lemma}\label{lem:fiveprism}
If $\mathbf x^0$ and $\mathbf x^1$ are compatible, then $I(\mathbf x^0)=I(\mathbf x^1)$.
\end{lemma}

The proof uses lists that begin with views of $\mathbf x^0$ and end with views of $\mathbf x^1$, as in the prism operator for homotopic maps~\cite[Section~2.1]{Hatcher}.

\begin{proof}
For $e\in E$ write $x_i^\lambda=x_e^\lambda(u_i)$ and $\theta=\theta_e$. For a list $(u_0,\dots,u_7)$ of the form $d_k\sigma$ let
\[
  F_e(u_0,\dots,u_7)=\sum_{i=0}^7(-1)^i\,\theta(x_0^0,\dots,x_i^0,x_i^1,\dots,x_7^1),\qquad F=\sum_{e\in E}F_e .
\]
By (V2) and (V3) the function $F$ does not change under $\Gamma$ and under boundary replacements. For a simplex $\sigma$ and $0\le i\le8$ the ten views $x_0^0,\dots,x_i^0,x_i^1,\dots,x_8^1$ are coherent by (V1). We multiply the equation in (Q1) for this list by $(-1)^i$ and add the nine equations. The deletions of $x_i^0$ and $x_i^1$ contribute $m_i-m_{i+1}$, where $m_i=\theta(x_0^0,\dots,x_{i-1}^0,x_i^1,\dots,x_8^1)$. Their sum is
\[
  m_0-m_9=\theta(x_0^1,\dots,x_8^1)-\theta(x_0^0,\dots,x_8^0).
\]
The deletions of a view with index $k\ne i$ have the sign $(-1)^{i+k}$ if $k<i$ and $(-1)^{i+k+1}$ if $k>i$. The resulting list is the one with number $i-1$ or $i$, respectively, in the sum for $F_e(d_k\sigma)$. So all these deletions together contribute $-\sum_k(-1)^kF_e(d_k\sigma)$. Hence
\[
  \theta(x_0^1,\dots,x_8^1)-\theta(x_0^0,\dots,x_8^0)=\sum_{k=0}^8(-1)^kF_e(d_k\sigma).
\]
We add over $e\in E$, and the claim follows from~\eqref{eq:fivecycle}.
\end{proof}

\subsection{Splitting a motion}\label{subsec:fivesplit}

First one probe rests in the corner, and the other four move independently.

\begin{lemma}\label{lem:fiveodd}
Let $\Lambda=\{0,\dots,N\}^8$, and let $x(u)$ be the view with the index set $\{1,3,4,5\}$ of the placement $((u_1,u_2),(0,0),(u_3,u_4),(u_5,u_6),(u_7,u_8))$. Let $\Gamma_4$ be the group of all permutations of the four pairs, and let $\Gamma_3$ be the group that permutes only the last three pairs. The number
\[
  A={\sum_\sigma}^*\sign(\sigma)\,q\bigl(x(u_0),\dots,x(u_8)\bigr)\in\mathbb Z/16
\]
for the group $\Gamma_4$ is well defined and odd. The same sum for the group $\Gamma_3$ is $4A$.
\end{lemma}

\begin{proof}
The points $u_0,\dots,u_8$ of a simplex differ by at most $1$ in every coordinate, so their views are coherent. The label depends only on the unordered list of the probes, and $\alpha_j$ depends only on the label and on $p_j$. So an element of $\Gamma_4$ changes the list of views into an equivalent one, and $A$ is well defined.

Now we compute modulo $2$. Let $a,b,r,h,k$ be the functions in the proof of Lemma~\ref{lem:winding}, with sums over the four moving probes. As there, $r$, $h$ and $k$ do not change under $\Gamma_4$ and under boundary replacements, and
\[
  \partial(rhhh+krhh+kkrh+kkkr)=hhhh+kkkk .
\]
By (i) of Lemma~\ref{lem:fivelift} and~\eqref{eq:fivecycle},
\[
  A\equiv{\sum_\sigma}^*(hhhh)(\sigma)\equiv{\sum_\sigma}^*(kkkk)(\sigma)\pmod2 .
\]
As in the proof of~\eqref{eq:oneturn}, $(kkkk)(\sigma)=1$ exactly if $\beta=0$ and the eight steps consist of four double steps, one for each moving probe, in which this probe goes from $(0,0)$ to $(1,0)$ and then to $(1,1)$. These are $4!$ simplices, and they form one orbit of $\Gamma_4$. So $A$ is odd.

Every orbit of $\Gamma_4$ has $24$ elements and consists of four orbits of $\Gamma_3$. The signs and the values of $q$ are the same on all of them, so the sum for $\Gamma_3$ is $4A$.
\end{proof}

\begin{proof}[Proof of Theorem~\ref{thm:five512}]
For $P=\varnothing$ take the empty set. Otherwise suppose that no five points meet all heavy hulls. Let $\Lambda=\{0,\dots,2N\}\times\{0,\dots,N\}^7$, and write its points as $(s,t,Z)$, where $Z$ consists of three grid points. The group is $\Gamma_3$, which permutes the three points in $Z$. Consider the functions $c:\{0,\dots,2N\}\to\{0,\dots,N\}$ with $c(0)=0$, $c(2N)=N$ and $c(s+1)-c(s)\in\{0,1\}$ for $0\le s<2N$. For each such function let $x_c(s,t,Z)$ be the view with the index set $\{1,\dots,5\}$ of the placement $((\min(s,N),t),(c(s),t),Z)$. We regard $x_c$ as a system with one motion and the function $\hat q$.

\emph{The sum does not depend on $c$.} The checks below, applied to two copies of any one motion, give its regularity. Suppose that $c(s_0-1)=c(s_0)=a-1$ and $c(s_0+1)=a$ for some $1\le s_0<2N$, and let $c'$ be equal to $c$ except for $c'(s_0)=a$. We show that $x_c$ and $x_{c'}$ are compatible. The $s$-coordinates of the points of a simplex lie in $\{s_1,s_1+1\}$ for some $s_1$. If $s_0$ is one of these two numbers, then all values of $c$ and $c'$ on $\{s_1,s_1+1\}$ belong to $\{a-1,a\}$. Otherwise $c=c'$ on this set. So for each probe all points from both motions lie in one square of the grid, and (V1) holds. An element of $\Gamma_3$ does not change the labels, and it permutes the patterns $h_3,h_4,h_5$. This gives (V2). If $s=2N$ in all points of a list, then for both motions the first two probes are on the right side of $D$, and after the replacement by $s=0$ they are on the left side. If $t=N$ in all points, then they are on the upper side, and after the replacement on the lower side. For the coordinates of $Z$ one probe goes from the right or upper side to the left or lower side. So (V3) follows from the boundary rule. Lemma~\ref{lem:fiveprism} gives $I(x_c)=I(x_{c'})$.

If no change of this kind is possible, then no step $0$ of $c$ is followed by a step $1$, and so $c(s)=\min(s,N)$. Each change increases $\sum_sc(s)$. Hence $I(x_c)$ is the same for all $c$.

\emph{One after the other.} Let $c(s)=\max(0,s-N)$. For every simplex either $s\le N$ in all points or $s\ge N$ in all points. In the first case the second probe is at $(0,t)$, on the left side of $D$, in all points. By the boundary rule $h_2=0$, and $\hat q=0$ by (Q3). In the second case the first probe is at $(N,t)$, on the right side, so $h_1=0$ and again $\hat q=0$. Hence $I(x_c)=0$.

\emph{Both together.} Let $c(s)=\min(s,N)$. If $s\ge N$ in all points of a simplex, then the step in the coordinate $s$ does not change the view. So two consecutive views are equal, and $\hat q=0$ by (Q2).

It remains to sum over the simplices in $\Lambda'=\{0,\dots,N\}^8$, again with the group $\Gamma_3$. Here the first two probes are both at $(s,t)$, so $h_1=h_2$. For $R\subseteq\{3,4,5\}$ the sets $R$ and $R\cup\{1,2\}$ give the same pattern, and so do $R\cup\{1\}$ and $R\cup\{2\}$. Therefore
\begin{equation}\label{eq:fivetwice}
  \hat q(x_0,\dots,x_8)=\sum_{J\subseteq\{1,3,4,5\}}(-1)^{\abs J}\,2q(x_0|_J,\dots,x_8|_J)
\end{equation}
for the views $x_i=x_c(u_i)$ of a simplex. Let $E$ be the set of all $J\subseteq\{1,3,4,5\}$. For $J\in E$ let $\theta_J=(-1)^{\abs J}2q$, and let $x_J^0(s,t,Z)$ be the $J$-view of the placement $p=((s,t),(s,t),Z)$. Let $p^J$ arise from $p$ when the second probe and all probes with numbers in $\{1,3,4,5\}\setminus J$ are put into the corner $(0,0)$, and let $x_J^1(s,t,Z)$ be the $J$-view of $p^J$. By~\eqref{eq:fivetwice} the sum over the simplices in $\Lambda'$ is $I(\mathbf x^0)$.

We show that the systems $\mathbf x^0$ and $\mathbf x^1$ are compatible. For $j\in J$ the $j$th point is the same in $p$ and in $p^J$, and only these points matter for (V1). An element $\gamma$ of $\Gamma_3$ permutes the numbers $3,4,5$ of the probes in $Z$, and in this way it permutes $E$ without changing $\abs J$. The unordered lists of probes for $p$ and $p^J$ at the point $u$ are the same as for $p$ and $p^{\gamma J}$ at the point $\gamma u$. This gives (V2). For (V3) consider a coordinate that equals $N$ in all points of a list. In $p$ and in $p^J$ every probe whose position depends on this coordinate is on one side of $D$ in all points, before and after the replacement. So the labels do not change, and the lists are equivalent by the boundary rule. Lemma~\ref{lem:fiveprism} gives $I(\mathbf x^0)=I(\mathbf x^1)$.

If some $j\in\{1,3,4,5\}$ is not in $J$, then the $j$th probe rests in the corner in $p^J$, and $x^1_J$ does not depend on its two coordinates in $p$. So every simplex has two consecutive equal views, and the terms for $J$ are $0$ by (Q2). For $J=\{1,3,4,5\}$ we have $\theta_J=2q$, and $x_J^1$ is the motion in Lemma~\ref{lem:fiveodd}. Hence $I(x_c)=I(\mathbf x^1)=2\cdot4A=8A$.

Since $I(x_c)$ does not depend on $c$, we have $8A=0$ in $\mathbb Z/16$. This contradicts the fact that $A$ is odd. So some five points meet all heavy hulls, which proves the theorem.
\end{proof}

\section{Six to nine probes, lower bounds}\label{sec:signed}

We prove Theorem~\ref{thm:more}(c). The geometric part works for every
number $k$ of probes. The finite part is a certificate for each $k=6,\dots,9$.

\begin{proposition}\label{prop:signed}
Let $(k,\kappa)$ be one of the pairs $(6,\frac{15}7)$, $(7,\frac{149}{75})$, $(8,\frac{11}6)$, $(9,\frac53)$. For each integer
$n\ge1$ the set $S_n$ defined below has $6n$ distinct sites. Given any $k$ probes, there are $k$ open halfplanes whose
intersection $C$ misses all the probes and satisfies
\[
  \abs{S_n\cap C}\ge\kappa\,(n-2k).
\]
\end{proposition}

\begin{proof}[Proof of Theorem~\ref{thm:more}(c)]
The ratio $\abs{S_n\cap C}/\abs{S_n}$ is at least $\frac\kappa6(1-\frac{2k}n)$, and $\frac\kappa6$ is
$\frac5{14}$, $\frac{149}{450}$, $\frac{11}{36}$ and $\frac5{18}$ for $k=6,\dots,9$, respectively. Let $\eps<\kappa/6$. For large $n$
every set of at most $k$ probes, enlarged to exactly $k$ if necessary, misses a convex set with more than
$\eps\abs{S_n}$ sites. So $\eps$ is not admissible for $k$ probes.
\end{proof}

\subsection{Two sites per level}\label{subsec:signedsites}

We use the directions $e_0=(1,0)$, $e_1=(0,1)$, $e_2=(-1,-1)$ and the coordinates $X_i,Y_i$ of
Table~\ref{tab:coordinates}. Arm indices are taken modulo three. For $\ell=0,\dots,n-1$ let
$R_\ell=(1000n)^{\ell+1}$, and for each arm $j$ put
\[
  p^\pm_{j,\ell}=R_\ell e_j\pm(n-\ell)\,e_{j+1},\qquad
  S_n=\{p^+_{j,\ell},\,p^-_{j,\ell}\mid0\le j<3,\ 0\le\ell<n\}.
\]
Unlike in Section~\ref{sec:lower}, each level has two sites on each arm, on opposite sides.
The sideways distance $n-\ell$, measured in multiples of $e_{j+1}$, now decreases as the radius grows. Write such a site as $Re_j+\zeta e_{j+1}$ with
$R=R_\ell$ and $\abs\zeta=n-\ell\le n$. The coordinate maps are linear, so the computation for
Table~\ref{tab:coordinates} gives the coordinates $(x,y)=(X_i,Y_i)$ of the sites:
\begin{equation}\label{eq:signedcoord}
\begin{array}{lll}
  \text{arm }i: & x=2R-\zeta, & y=\zeta,\\
  \text{arm }i+1: & x=-R-\zeta, & y=R-\zeta,\\
  \text{arm }i-1: & x=-R+2\zeta, & y=-R .
\end{array}
\end{equation}
Only the sites on arm $i$ have $X_i>0$, and there the $2n$ values of $Y_i$ are distinct. So $S_n$ has $6n$
elements.

\begin{figure}[!t]
\centering
\includegraphics[width=\textwidth]{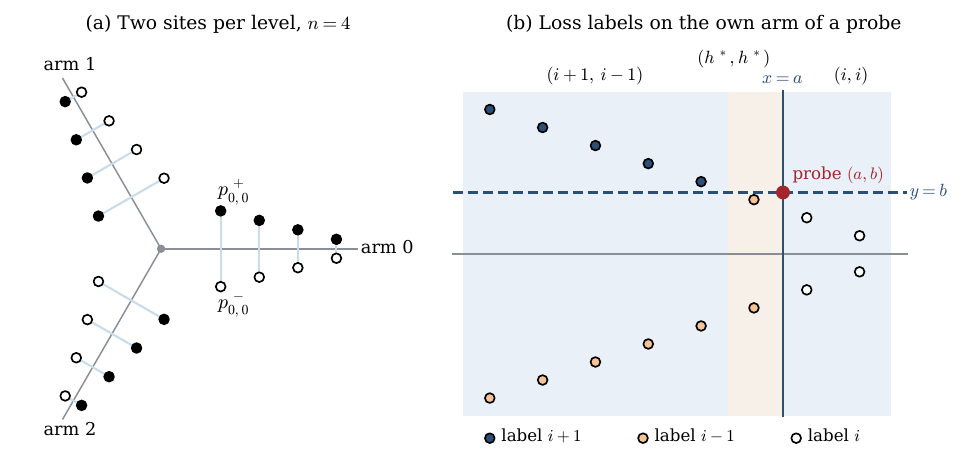}
\caption{Two sites per level. Both drawings are schematic. (a)~The $6n$ sites for $n=4$. The radii are
strongly compressed. The sideways distance decreases along each arm. (b)~Loss labels on the
arm $i$ associated with a probe of transverse coordinate $b$, $\abs b<n$.
On the retained levels, a site with label $h$ is kept by both halfplanes other than $K_h$.
The pairs occur in the order $(i+1,i-1)$, $(h^*,h^*)$, $(i,i)$, with possibly empty blocks
(Table~\ref{tab:labels}). Here $h^*=i+1$ for $b<0$ and $h^*=i-1$ otherwise.
The vertical line marks the start of the last block.}
\label{fig:signed}
\end{figure}

\subsection{Three halfplanes and one loss label}\label{subsec:labels}

Fix a probe. By Lemma~\ref{lem:coordinates} we can choose $i$ so that $a=X_i$ and $b=Y_i$ satisfy
$a\ge\abs b$ at the probe.

\begin{lemma}\label{lem:signedlevels}
All but at most two levels $\ell$ have the following properties, where $R=R_\ell$.
\begin{equation}\label{eq:signedlevels}
  \begin{aligned}
  &4R<a\quad\text{or}\quad R\ge64n(1+a),\\
  &\text{if }\abs b\le4n,\text{ then }\bigl|(n-\ell)-\abs b\bigr|\ge1/4,\\
  &\text{if }\abs b>4n,\text{ then }4R<\abs b\quad\text{or}\quad R\ge4\abs b.
  \end{aligned}
\end{equation}
\end{lemma}

\begin{proof}
If $a\le4R_\ell$ and $\ell'>\ell$, then
$64n(1+a)\le64n(1+4R_\ell)\le320nR_\ell<1000nR_\ell\le R_{\ell'}$. So at most one level violates the first
property. The numbers $n-\ell$ are integers, so at most one level violates the second. If $\abs b>4n$, a level that
violates the third has $\abs b/4\le R_\ell<4\abs b$, and successive radii differ by a factor of at least
$1000$. The second and the third property never apply to the same probe.
\end{proof}

Discard these levels for all $k$ probes. A set $G$ of $N\ge n-2k$ levels remains. We count only sites on
these levels.

The three halfplanes are similar to those in Subsection~\ref{subsec:cuts}. Put $\eta=1$ if
$\abs b\le4n$ and $\eta=\abs b$ otherwise, and let $\lambda=\eta/(8(1+a))$. We index the halfplanes by arms:
\[
  K_i=\{x<a\},\qquad
  K_{i-\sigma}=\{\sigma(y-b)+\lambda(x-a)>0\}\quad(\sigma=\pm1).
\]
They are convex and miss the probe. Let
\[
  h^*=i+1\ \text{ if }b<0,\qquad h^*=i-1\ \text{ if }b\ge0 .
\]
For each arm $j$ and each level $\ell\in G$, Table~\ref{tab:labels} assigns a \emph{pair of loss labels}. The first
entry belongs to the site $p^+_{j,\ell}$ and the second to $p^-_{j,\ell}$.

\begin{table}[!htbp]
\centering
\begin{tabular}{@{}lll@{}}
\toprule
Arm & Condition at level $\ell$ & Pair of loss labels\\
\midrule
$j=i$ & $4R_\ell<a$ and $\abs b<n-\ell$ & $(i+1,\,i-1)$\\
$j=i$ & $4R_\ell<a$ and $\abs b\ge n-\ell$ & $(h^*,h^*)$\\
$j=i$ & $4R_\ell\ge a$ & $(i,i)$\\
$j\ne i$ & $4R_\ell<\abs b$ & $(h^*,h^*)$\\
$j\ne i$ & $4R_\ell\ge\abs b$ & $(j,j)$\\
\bottomrule
\end{tabular}
\caption{The loss labels of one probe.}
\label{tab:labels}
\end{table}

\begin{lemma}\label{lem:labelsound}
On the levels in $G$, every site is contained in each of the two halfplanes $K_h$ whose index $h$ differs from
its loss label.
\end{lemma}

\begin{proof}
\emph{The halfplane $K_i$.} On the arms $j\ne i$ we have $x\le-R+2n<0\le a$. On arm $i$ with $4R<a$ we have
$x\le2R+n<4R<a$. These are all sites whose label is not $i$.

\emph{The tilt.} Put $T=\lambda(x-a)$. Since $\eta\le1+a$, we have $\lambda\le1/8$ and $\lambda a\le\eta/8$.
By~\eqref{eq:signedcoord},
\begin{equation}\label{eq:signedtilt}
  \begin{aligned}
  T&\ge-\eta/8&&\text{on arm }i,\\
  T&\ge8n\eta-\eta/8&&\text{on arm }i\text{ if }4R\ge a,\\
  T&\ge-(R+2n)/8-\eta/8&&\text{on the other arms}.
  \end{aligned}
\end{equation}
For the second line we used $x\ge R\ge64n(1+a)$ from~\eqref{eq:signedlevels}. A site lies in $K_{i-\sigma}$ if
$\sigma(y-b)+T>0$.

\emph{Arm $i$ with $4R\ge a$.} The label is $i$, and both signs must be verified. We have
\[
  \sigma(\zeta-b)+T\ge-n-\abs b+8n\eta-\eta/8>0
\]
in both cases of the definition of $\eta$.

\emph{Arm $i$ with $4R<a$ and $\abs b<n-\ell$.} Then $\eta=1$. The site with $\zeta=n-\ell$ has the label $i+1$, and we
need $\sigma=1$. By~\eqref{eq:signedlevels}, $\zeta-b\ge(n-\ell)-\abs b\ge1/4>1/8$. The site with
$\zeta=-(n-\ell)$ has the label $i-1$, and we need $\sigma=-1$. Here $b-\zeta\ge(n-\ell)-\abs b\ge1/4$.

\emph{Arm $i$ with $4R<a$ and $\abs b\ge n-\ell$.} If $b<0$, then the label is $i+1$ and we need $\sigma=1$. If
$b\ge0$, then we need $\sigma=-1$. In both cases
\[
  \sigma(\zeta-b)=\abs b+\sigma\zeta\ge\abs b-(n-\ell)>\eta/8 .
\]
For $\abs b\le4n$ this difference is at least $1/4$ by~\eqref{eq:signedlevels}, and for $\abs b>4n$ it is
at least $\abs b-n>\frac34\abs b$.

\emph{Arm $j\ne i$ with $4R<\abs b$.} Then $\abs b>4n$ and $\eta=\abs b$. The label is $h^*$, and we need the sign
$\sigma$ with $\sigma b=-\abs b$. Since $\sigma y\ge-R-n$, we get
\[
  8\bigl(\sigma(y-b)+T\bigr)\ge8\abs b-8R-8n-(R+2n)-\abs b=7\abs b-9R-10n>0 .
\]

\emph{Arm $j\ne i$ with $4R\ge\abs b$.} The label is $j$. For $j=i+1$ we need $\sigma=1$, and for $j=i-1$ we need
$\sigma=-1$. In both cases $\sigma y\ge R-n$, so
\[
  8\bigl(\sigma(y-b)+T\bigr)\ge8R-8n-8\abs b-(R+2n)-\eta=7R-10n-8\abs b-\eta>0 .
\]
For $\abs b\le4n$ this holds because $R\ge1000n$, and for $\abs b>4n$ because $R\ge4\abs b$.
\end{proof}

\subsection{How the labels can change along an arm}\label{subsec:nested}

A probe has \emph{type} $V_i$ if $\abs b\le4n$, and \emph{type} $E_h$ with $h=h^*$ if $\abs b>4n$. So there are six
types. The type $E_h$ corresponds to the pattern in Lemma~\ref{lem:edge} whose edge is opposite to $h$.

\begin{lemma}\label{lem:nested}
Fix a probe and an arm $j$, and let $\ell$ run through $G$ in increasing order.
\begin{enumerate}
\item[(i)] The possible pairs of loss labels are those in Table~\ref{tab:types}.
\item[(ii)] The levels at which the first label is not $j$ form an initial segment of $G$. So do the levels
at which the two labels differ.
\item[(iii)] The pairs $(j+1,j+1)$ and $(j-1,j-1)$ do not both occur.
\end{enumerate}
\end{lemma}

\begin{table}[!htbp]
\centering
\begin{tabular}{@{}lll@{}}
\toprule
Type & Arm & Possible pairs\\
\midrule
$V_i$ & $j=i$ & $(j,j),\ (j+1,j-1),\ (j+1,j+1),\ (j-1,j-1)$\\
$V_i$ & $j\ne i$ & $(j,j)$\\
$E_h$ & every $j$ & $(j,j),\ (h,h)$\\
\bottomrule
\end{tabular}
\caption{The possible pairs of loss labels on arm $j$ for each type of probe.}
\label{tab:types}
\end{table}

\begin{proof}
(i) Let $\abs b\le4n$. On an arm $j\ne i$ the condition $4R_\ell<\abs b$ never holds. On arm $i$ all pairs in
Table~\ref{tab:labels} are listed. Let $\abs b>4n$. Then $\abs b\ge n-\ell$ always holds, so the pair
$(i+1,i-1)$ does not occur.

(ii) On arm $i$ the first label is not $i$ exactly when $4R_\ell<a$, and the labels differ exactly when
$4R_\ell<a$ and $\abs b<n-\ell$. On an arm $j\ne i$ the first label is not $j$ exactly when $4R_\ell<\abs b$ and
$h^*\ne j$, and the labels never differ. Since $R_\ell$ increases and $n-\ell$ decreases, all these conditions define
initial segments.

(iii) The two pairs could occur only as $(h^*,h^*)$, and $h^*$ does not depend on the level.
\end{proof}

Consider all $k$ probes together. For an arm $j$ and a level $\ell\in G$, the \emph{row} $\rho_j(\ell)$ is the
list of the $k$ pairs of loss labels of the probes on arm $j$ at level $\ell$. A \emph{choice} is a list
$c=(c_1,\dots,c_k)$ of arms. It selects the halfplane $K_{c_m}$ of the $m$-th probe for each $m$. For a row
$\rho$ let
\[
  \kept(\rho,c)\in\{0,1,2\}
\]
be the number of signs $\pm$ for which the label of the $m$-th probe differs from $c_m$ for every $m$. By
Lemma~\ref{lem:labelsound}, the intersection of the $k$ selected halfplanes contains at least
$\kept(\rho_j(\ell),c)$ of the two sites of arm $j$ at level $\ell$. Since $N\ge n-2k$,
Proposition~\ref{prop:signed} follows from the next lemma.

\begin{lemma}\label{lem:game}
Let $(k,\kappa)$ be as in Proposition~\ref{prop:signed}. There is a choice $c$ with
\begin{equation}\label{eq:game}
  \sum_{\ell\in G}\sum_{j=0}^2\kept(\rho_j(\ell),c)\ge\kappa N .
\end{equation}
\end{lemma}

\subsection{The certificate}\label{subsec:certificate}

The proof of Lemma~\ref{lem:game} contains the following finite computation.

\paragraph{Sorting.} The order of the probes does not matter, so we may assume that their types form a sorted list in the order
$V_0,V_1,V_2,E_0,E_1,E_2$. There are $\binom{k+5}k$ sorted lists of length $k$, that is, $462$, $792$, $1287$ and $2002$ lists for $k=6,\dots,9$. The \emph{key arm} of the type $V_i$ is $i$, and that of
$E_h$ is $h+1$. By Lemma~\ref{lem:nested}(ii) the levels at which the first label of a probe on its key arm $j$ is not $j$ form an
initial segment of $G$. We sort probes of equal type by the length of this segment, the shortest one first.

For each list $\tau$ and each arm $j$ let $D_j(\tau)$ be the set of all rows with the following two properties. The pair of each probe is one of
the possible pairs in Table~\ref{tab:types}. If two consecutive probes have the same type with key arm $j$, and the first label of the first
one is not $j$, then the first label of the second one is not $j$. By Lemma~\ref{lem:nested} all rows $\rho_j(\ell)$ with $\ell\in G$ belong to
$D_j(\tau)$.

\paragraph{Renaming the arms.} Let $\pi$ be a permutation of the arms. We replace every label and every chosen arm $h$ by $\pi(h)$, and we
move the rows from arm $j$ to arm $\pi(j)$. If $\pi$ is odd, we also exchange the two entries of every pair, that is, the two signs.
Then the pair $(j+1,j-1)$ on arm $j$ becomes the pair $(\pi(j)+1,\pi(j)-1)$ on arm $\pi(j)$ in both cases. The types $V_i$ and $E_h$ become
$V_{\pi(i)}$ and $E_{\pi(h)}$, Lemma~\ref{lem:nested} remains true, and the numbers $\kept(\rho,c)$ do not change. So it
suffices to prove Lemma~\ref{lem:game} for one list from each class of lists that differ by a renaming. For six probes there are $93$ classes, and
for seven there are $152$.

\paragraph{Lists without some $V_i$.} For $k=8,9$ we have $\kappa\le2$, and the following choice disposes of all lists in which some type $V_i$ does not occur. For a probe of
type $V_j$ choose any arm different from $i$. For a probe of type $E_h$ choose an arm different from $i$ and $h$. By Table~\ref{tab:types} no label on arm $i$ is equal to the
chosen arm. So both sites of arm $i$ are kept at every level in $G$, which gives $2N\ge\kappa N$. The remaining lists contain $V_0,V_1,V_2$. There are $252$ of them for $k=8$ and $462$ for $k=9$, and they
form $52$ and $93$ classes.

\paragraph{Trees.} For each list $\tau$ that is left there is a binary tree. Each node carries three sets of
rows $D_0,D_1,D_2$. At the root these are $D_j(\tau)$. An inner node, or \emph{fork}, names an arm $j$ and does one
of two things.
\begin{itemize}
\item \emph{Comparison.} It names two predicates $\pi,\pi'$ of rows. Each of them has the form ``the first label of
the $m$-th probe is not $j$'' or ``the two labels of the $m$-th probe differ''. The left child removes from $D_j$ all
rows in which $\pi$ holds and $\pi'$ fails. The right child removes all rows in which $\pi'$ holds and $\pi$ fails.
\item \emph{Side.} It names a probe $m$. The left child removes from $D_j$ all rows in which the $m$-th pair is
$(j+1,j+1)$. The right child removes those in which it is $(j-1,j-1)$.
\end{itemize}
The other two sets do not change. A \emph{leaf} names nonnegative integers $x_0,x_1,x_2$ and finitely many
choices $c$ with nonnegative integer weights $g(c)$.

\paragraph{What is computed.} At every leaf, with the sets $D_0,D_1,D_2$ that result from the path to this leaf,
the program verifies the following inequalities between integers. Here $\kappa=u/v$ with $(u,v)=(15,7)$,
$(149,75)$, $(11,6)$ or $(5,3)$, and $g=\sum_cg(c)$.
\begin{align}
  &g>0\quad\text{and}\quad u\,g\le v\,(x_0+x_1+x_2),\label{eq:leafsum}\\
  &\sum_cg(c)\kept(\rho,c)\ge x_j\qquad\text{for each arm }j\text{ and every }\rho\in D_j.
  \label{eq:leafrow}
\end{align}

\begin{proposition}\label{prop:computed}
For one list from each class of lists of six and of seven types, and for one list from each class of lists of eight and of nine types that
contain $V_0,V_1,V_2$, there is a tree whose leaves all satisfy~\eqref{eq:leafsum} and~\eqref{eq:leafrow}.
\end{proposition}

\begin{proof}[Proof (computation)]
The kernel of Lean evaluates the test for each of these trees (Section~\ref{sec:lean}). The separate short program \texttt{check\_certificates.py} verifies them in
integer arithmetic. The trees are in the files \texttt{certificates.json} for $k=6,7$ and
\texttt{certificates89.json} for $k=8,9$. All three files are in \lean{certificates/} in the package described in Section~\ref{sec:lean}. Table~\ref{tab:trees} gives the sizes.
\end{proof}

\begin{table}[!htbp]
\centering
\begin{tabular}{@{}crrrrrrr@{}}
\toprule
$k$ & $\kappa$ & Lists & Trees & Single leaf & Leaves in total & Largest depth & Largest weight\\
\midrule
$6$ & $15/7$ & $462$ & $93$ & $73$ & $1102$ & $13$ & $668$\\
$7$ & $149/75$ & $792$ & $152$ & $135$ & $5431$ & $19$ & $4360$\\
$8$ & $11/6$ & $1287$ & $52$ & $18$ & $26603$ & $23$ & $614$\\
$9$ & $5/3$ & $2002$ & $93$ & $55$ & $38620$ & $25$ & $24237$\\
\bottomrule
\end{tabular}
\caption{The certificate trees for six to nine probes. The column ``Single leaf'' counts the trees in which the root is already a
leaf.}
\label{tab:trees}
\end{table}

\subsection{Why the certificate suffices}\label{subsec:sound}

\begin{proof}[Proof of Lemma~\ref{lem:game}]
For $k=8,9$ we may assume that each of $V_0,V_1,V_2$ occurs among the types. After a renaming of the arms we may assume that the sorted list $\tau$ of the types of the given probes is one of the lists in
Proposition~\ref{prop:computed}. Sort the probes as in Subsection~\ref{subsec:certificate}, and take the tree of $\tau$. We
say that a node is \emph{valid} if $\rho_j(\ell)\in D_j$ for all three arms $j$ and all $\ell\in G$. The root is valid, as we saw when $D_j(\tau)$ was defined.

\emph{Every valid fork has a valid child.} Consider a comparison on arm $j$ with predicates $\pi,\pi'$. By
Lemma~\ref{lem:nested}(ii) the levels $\ell\in G$ at which $\pi$ holds for $\rho_j(\ell)$ form an initial segment of $G$,
and the same is true for $\pi'$. Of two initial segments one contains the other. So either $\pi$ never holds without
$\pi'$, and the left child is valid, or $\pi'$ never holds without $\pi$, and the right child is valid. For a fork of
the second kind use Lemma~\ref{lem:nested}(iii).

Starting at the root we reach a valid leaf. By~\eqref{eq:leafrow} and~\eqref{eq:leafsum}, its weights satisfy
\[
  \sum_cg(c)\sum_{\ell\in G}\sum_{j=0}^2\kept(\rho_j(\ell),c)
  \ge N(x_0+x_1+x_2)\ge\kappa N\sum_cg(c).
\]
The weights are nonnegative and not all zero. Hence some choice $c$ satisfies~\eqref{eq:game}.
\end{proof}

\section{Four and five probes, lower bounds}\label{sec:groups}

We prove $\eps_4\ge\FourLow$ and $\eps_5\ge\FiveLow$. We use the arm directions $e_j$ and indices modulo three from Subsection~\ref{subsec:sites}.
Both constructions have three outer groups on the arms and three inner groups near the center, between the arms.

\begin{proposition}\label{prop:groups}
For each integer $n\ge1$ the sets $S'_n$ and $S''_n$ defined below have $27n$ and $30n$ distinct sites, respectively.
\begin{enumerate}
\item[(a)] Given any four probes, there are four open halfplanes whose intersection $C$ misses all the probes and satisfies
$\abs{S'_n\cap C}\ge12n-16$.
\item[(b)] Given any five probes, there are five open halfplanes whose intersection $C$ misses all the probes and satisfies
$\abs{S''_n\cap C}\ge12n-20$.
\end{enumerate}
\end{proposition}

\begin{proof}[Proof of the lower bounds in Theorem~\ref{thm:more}(a) and~(b)]
We have $\frac{12}{27}=\frac49$ and $\frac{12}{30}=\frac25$. Let $\eps<\frac49$. For large $n$ every set of at most four probes, enlarged to
exactly four if necessary, misses a convex set with more than $27n\,\eps$ sites of $S'_n$. So $\eps$ is not admissible
for four probes. The same argument with $S''_n$ shows that no $\eps<\frac25$ is admissible for five probes.
\end{proof}

\subsection{The sites}\label{subsec:groupsites}

At every point the coordinates $X_j,Y_j$ of Table~\ref{tab:coordinates} satisfy
\begin{equation}\label{eq:zerosum}
  Y_0+Y_1+Y_2=0,\qquad X_j=Y_{j-1}-Y_{j+1}\quad(j=0,1,2).
\end{equation}
So a point is determined by any two of the numbers $Y_0,Y_1,Y_2$, and these two may be prescribed. We use the letters $A_j$, $B_j$, $\delta$ and $R_\ell$ for both sets, always with
$0<\delta\le10^{-6}$ and $R_\ell=\delta^{-4\ell}$. The \emph{outer group} $A_j$ consists of sites $R_\ell\,e_j+s\,e_{j+1}$ with $\frac12<s<1$. We call $\ell$ the \emph{level} of
such a site. By~\eqref{eq:signedcoord} it has the coordinates
\begin{equation}\label{eq:outercoord}
\begin{array}{lll}
  X_j=2R_\ell-s, & Y_j=s, & \\
  X_{j-1}=-R_\ell-s, & Y_{j-1}=R_\ell-s, & \\
  X_{j+1}=-R_\ell+2s, & Y_{j+1}=-R_\ell . &
\end{array}
\end{equation}
The \emph{inner group} $B_j$ consists of sites $b_{j,1},\dots,b_{j,2n}$ with $\abs{Y_i}\le2$, and hence $\abs{X_i}\le4$, for all $i$.

\paragraph{The set $S'_n$ for four probes.} Put $D=1000$ and $\delta=D^{-10n}$. The site $b_{j,\ell}$ is the point with
\[
  Y_j=1-D^{-\ell},\qquad Y_{j+1}=1+\ell\delta,\qquad Y_{j-1}=-2+D^{-\ell}-\ell\delta .
\]
The outer group $A_j$ has one site on each of the levels $1,\dots,7n$, namely
\[
  a_{j,\ell}=R_\ell\,e_j+s_\ell\,e_{j+1},\qquad
  s_\ell=\begin{cases}1-\frac12D^{-n}+\ell\delta,&\ell\le n,\\[2pt] \frac12+\ell\delta,&\ell>n.\end{cases}
\]

\paragraph{The set $S''_n$ for five probes.} Put $w_\ell=100^{-4^\ell}$ for $\ell\ge1$, so that $w_{\ell+1}=w_\ell^4$, and $\delta=w_{4n}^2$. The site $b_{j,\ell}$ is the point with
\[
  Y_j=1-w_\ell,\qquad Y_{j+1}=1-w_{2n+\ell},\qquad Y_{j-1}=-2+w_\ell+w_{2n+\ell}.
\]
The outer group $A_j$ has two sites on each of the levels $1,\dots,4n$, namely
\[
  a^\pm_{j,\ell}=R_\ell\,e_j+s^\pm_\ell\,e_{j+1},\qquad
  s^\pm_\ell=1-\frac{w_n+w_{n+1}}2\pm(4n+1-\ell)\,\frac{w_n-w_{n+1}}{20n}.
\]

\begin{figure}[!t]
\centering
\includegraphics[width=\textwidth]{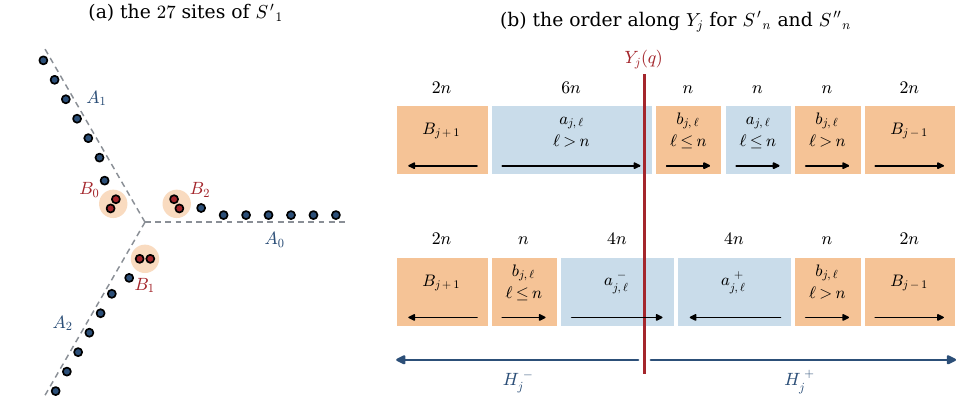}
\caption{Six groups of sites. Both drawings are schematic. (a)~The $27$ sites of $S'_n$ for $n=1$, with strongly compressed radii. The
three outer groups lie on the arms and the three inner groups between them. (b)~The blocks of Lemma~\ref{lem:order} in the order of
$Y_j$ for $S'_n$ (top) and $S''_n$ (bottom), with the size of each block above it.
The side halfplanes use the cut at $Y_j(q)$, with the rounding for type $Z$ on $S''_n$ described in
Subsection~\ref{subsec:options}. They promise opposite parts of the inner list and both promise
the sufficiently distant sites of $A_j$. Each misses at most four promised sites
(Lemma~\ref{lem:options}).}
\label{fig:groups}
\end{figure}

\medskip
Projected along one arm, the inner groups and the outer group on this arm interlace as follows
(Figure~\ref{fig:groups}).

\begin{lemma}\label{lem:order}
Fix $j$. In the order of increasing $Y_j$ the sites of $B_0\cup B_1\cup B_2\cup A_j$ form the following blocks.
\begin{center}
\begin{tabular}{@{}rl@{\qquad}rl@{}}
\multicolumn{2}{@{}l}{Four probes, $S'_n$} & \multicolumn{2}{l}{Five probes, $S''_n$}\\
\midrule
$1.$ & $B_{j+1}$, $\ell$ decreasing & $1.$ & $B_{j+1}$, $\ell$ decreasing\\
$2.$ & $a_{j,n+1},\dots,a_{j,7n}$ & $2.$ & $b_{j,1},\dots,b_{j,n}$\\
$3.$ & $b_{j,1},\dots,b_{j,n}$ & $3.$ & $a^-_{j,1},\dots,a^-_{j,4n},a^+_{j,4n},\dots,a^+_{j,1}$\\
$4.$ & $a_{j,1},\dots,a_{j,n}$ & $4.$ & $b_{j,n+1},\dots,b_{j,2n}$\\
$5.$ & $b_{j,n+1},\dots,b_{j,2n}$ & $5.$ & $B_{j-1}$, $\ell$ increasing\\
$6.$ & $B_{j-1}$, $\ell$ increasing & &
\end{tabular}
\end{center}
Any two of these values of $Y_j$ differ by at least $\delta$. The value $Y_j$ is negative on $B_{j+1}$ and positive on all other
blocks. The sets $S'_n$ and $S''_n$ have $27n$ and $30n$ elements.
\end{lemma}

\begin{proof}
\emph{The set $S'_n$.} On $B_{j+1}$ the value is $-2+D^{-\ell}-\ell\delta<0$. It decreases by more than $\delta$ in each step. On $B_{j-1}$ it is $1+\ell\delta$. On
$B_j$ it is $1-D^{-\ell}$, and consecutive values differ by at least $(D-1)D^{-2n}>\delta$.
We have $8n\delta<D^{-2n}/10$. So the values in block 2 lie between $\frac12$ and $\frac35$, while the smallest value in block 3 is $1-D^{-1}$.
The values in block 4 lie between $1-\frac12D^{-n}$ and $1-\frac12D^{-n}+\frac1{10}D^{-2n}$. The last value in block 3 is $1-D^{-n}$, and the first
one in block 5 is $1-D^{-n-1}$. The last value in block 5 is $1-D^{-2n}$. All gaps between blocks are therefore larger than $\delta$. Within the
blocks 2 and 4 the steps are equal to $\delta$.

\emph{The set $S''_n$.} On $B_{j+1}$ the value is $-2+w_\ell+w_{2n+\ell}<0$, and it decreases. On $B_j$ and then $B_{j-1}$ the values are $1-w_1,\dots,1-w_{4n}$ in this order.
Consecutive values on the inner groups differ by at least $w_{4n-1}-w_{4n}>w_{4n}>\delta$. The numbers $s^-_\ell$ increase, the numbers $s^+_\ell$ decrease, and
$s_\ell^\pm$ differs from the midpoint of the interval from $1-w_n$ to $1-w_{n+1}$ by at most a fifth of its length. So block 3 lies inside this interval in the stated order.
All gaps in it and at its ends are at least
$(w_n-w_{n+1})/(20n)\ge w_n/(40n)\ge w_n^2>w_{4n}>\delta$.

At an inner site exactly one of the numbers $Y_0,Y_1,Y_2$ is negative, and this determines its group. At a site of $A_j$ only $X_j$ is
positive, and $X_j>4$. Hence the six groups are disjoint, and for each $i$ the values of $Y_i$ are distinct on $A_i$ and on $B_i$.
\end{proof}

\subsection{The halfplanes offered by a probe}\label{subsec:options}

An \emph{option} of a probe $q$ consists of an open halfplane $H$ with $q\notin H$ and a set of \emph{promised} sites,
all but at most four of which lie in $H$.

Fix $q$, choose $i$ such that $X_i(q)$ is largest, and put $a=X_i(q)$ and $b=Y_i(q)$. By Lemma~\ref{lem:coordinates} and~\eqref{eq:zerosum},
\begin{equation}\label{eq:qsize}
  \abs b\le a,\qquad\abs{X_j(q)}\le2a,\qquad\abs{Y_j(q)}\le a\qquad(j=0,1,2).
\end{equation}
Indeed $X_{i\pm1}(q)=(-a\pm3b)/2$ and $Y_{i\pm1}(q)=(-b\mp a)/2$. For an index $j$ and a small number $\lambda>0$ we define the two \emph{side halfplanes}
\[
  H_j^\pm=\bigl\{\pm\bigl(Y_j-Y_j(q)\bigr)+\lambda\bigl(X_j-X_j(q)\bigr)>0\bigr\}.
\]
The probe has one of seven \emph{types}.
\begin{itemize}
\item \emph{Type $V_i$}, if $a>100$ and $\abs b\le10$.
\item \emph{Type $E_h$}, if $a>100$ and $\abs b>10$. Here $h=i-1$ if $b>0$, and $h=i+1$ if $b<0$. Let $m$ be the third index. Then
$q=ue_i+ve_m$ with $u=(a+\abs b)/2$ and $v=\abs b$, so $u\ge v>10$. Let $U$ and $V$ be the linear forms on the plane that give the coefficients of $e_i$ and $e_m$.
\item \emph{Type $Z$}, if $a\le100$.
\end{itemize}

\paragraph{Low sites.} Let $q$ have type $Z$. For $S'_n$ an inner site $x$ is \emph{low for $j$} if $Y_j(x)<Y_j(q)$. For $S''_n$ we round the position of $q$. By
Lemma~\ref{lem:order} the positive values of $Y_j$ on the inner sites are $1-w_1,\dots,1-w_{4n}$, each for one site. Let $u_j$ be the number of $\ell\le4n$ with
$1-w_\ell<Y_j(q)$. Join two indices if their numbers $u_j$ differ by at most $1$, and let $u'_j$ be the smallest of the numbers in the connected component of $j$. Then
\begin{equation}\label{eq:round}
  u_j-2\le u'_j\le u_j,\qquad u'_i\ne u'_j\ \Longrightarrow\ \abs{u_i-u_j}\ge2 .
\end{equation}
An inner site $x$ is low for $j$ if $Y_j(x)<\min(0,Y_j(q))$ or if $Y_j(x)$ is one of the numbers $1-w_1,\dots,1-w_{u'_j}$. For both sets the low sites for $j$ come first in the order of
$Y_j$. Let $p_j$ be the number of sites in $B_j$ that are low for $j$.

The options are listed in Table~\ref{tab:options}.

\begin{table}[!htbp]
\centering
\small
\begin{tabular}{@{}lll@{}}
\toprule
Type & Halfplane & Sites that are not promised\\
\midrule
$V_i$ & $\{X_i<a\}$ & sites of $A_i$ with $R_\ell\ge a/2$\\
$V_i$ & $H_i^+$ & $A_{i-1}$;\enspace sites of $A_i$ with $R_\ell<a/2$ and $Y_i<b$;\enspace inner sites with $Y_i<b$\\
$V_i$ & $H_i^-$ & $A_{i+1}$;\enspace sites of $A_i$ with $R_\ell<a/2$ and $Y_i\ge b$;\enspace inner sites with $Y_i\ge b$\\
\addlinespace
$E_h$ & $\{U<u\}$ & sites of $A_i$ with $R_\ell\ge u/2$\\
$E_h$ & $\{V<v\}$ & sites of $A_m$ with $R_\ell\ge v/2$\\
$E_h$ & $\{U/u+V/v>2\}$ & $A_h$;\enspace all inner sites;\enspace sites of $A_i$ with $R_\ell<u/2$;\enspace sites of $A_m$ with $R_\ell<v/2$\\
\addlinespace
$Z$ & $H_j^+$ for $j=0,1,2$ & $A_{j-1}$;\enspace inner sites that are low for $j$\\
$Z$ & $H_j^-$ for $j=0,1,2$ & $A_{j+1}$;\enspace inner sites that are not low for $j$\\
$Z$, $S'_n$ & $H_j^*$ for $j=0,1,2$ & $A_{j+1}$;\enspace $b_{j,\ell}$ with $\ell>p_j-p_{j-1}$;\enspace sites of $B_{j-1}$ and\\
 & & $B_{j+1}$ that are low for $j-1$\\
$Z$, $S''_n$ & $H_j^*$ if $p_j>p_{j-1}$ & $A_{j+1}$;\enspace inner sites that are low for $j-1$ but not for $j$\\
\bottomrule
\end{tabular}
\caption{The options of a probe. The halfplane $H_j^*$ is defined in the proof of Lemma~\ref{lem:options}.}
\label{tab:options}
\end{table}

\begin{lemma}\label{lem:options}
For suitable $\lambda$ and $H_j^*$, every row of Table~\ref{tab:options} is an option. So each halfplane is open, misses $q$ and contains all but
at most four of the promised sites.
\end{lemma}

\begin{proof}
All halfplanes are defined by a strict inequality that is an equality at $q$. By Lemma~\ref{lem:order}, at most one inner site or
site of $A_j$ has $\abs{Y_j-Y_j(q)}<\delta/10$. Each level of an outer group has at most two sites.

\emph{Type $V_i$, the halfplane $\{X_i<a\}$.} If $R_\ell<a/2$, then $X_i<2R_\ell<a$ at the sites of $A_i$ at level $\ell$. On the inner sites $X_i\le4<a$, and on the
two other arms $X_i<0$. No promised site is lost.

\emph{Type $V_i$, the side halfplanes.} Let $\lambda=\delta/(1000(1+a))$. On the inner sites and on the sites of $A_i$ with $R_\ell<a/2$ we have
$\abs{X_i-a}\le a+4$, so $\abs{\lambda(X_i-a)}<\delta/10$. Hence at most one promised site among them is lost. On the promised arm $A_{i\pm1}$ we have
$\pm(Y_i-b)\ge R_\ell-11$ and $\lambda(X_i-a)\ge-\lambda(R_\ell+1+a)\ge-\frac12R_\ell-1$, and $R_\ell$ is large. Finally consider a site of $A_i$ with $R_\ell\ge a/2$. If even
$R_\ell\ge\delta^{-2}(1+a)$, then $X_i\ge R_\ell$ and
\[
  \lambda(X_i-a)\ge\frac{\delta^{-1}-\delta}{1000}>11\ge\abs{Y_i-b},
\]
so the site is in both halfplanes. At most one $\ell$ satisfies $a/2\le R_\ell<\delta^{-2}(1+a)$, because $R_{\ell+1}=\delta^{-4}R_\ell$ and $\delta^{-4}a/2\ge\delta^{-2}(1+a)$. So at
most three promised sites are lost.

\emph{Type $E_h$.} The forms $U$ and $V$ are equal to $\pm Y_j$ for two indices $j$. On the inner sites they are at most $2$. At a site of level $\ell$ in $A_i$ they differ from $R_\ell$ and
$0$ by at most $1$, in $A_m$ from $0$ and $R_\ell$, and in $A_h$ from $-R_\ell$ and $-R_\ell$, since $e_h=-e_i-e_m$. If $R_\ell<u/2$, then
$U\le\frac u2+1<u$ on $A_i$. So $\{U<u\}$ contains all promised sites, and the same is true for $\{V<v\}$. In the third row the promised sites are those of $A_i$ with
$R_\ell\ge u/2$ and those of $A_m$ with $R_\ell\ge v/2$. If $R_\ell\ge4u$, then on $A_i$
\[
  \frac Uu+\frac Vv\ge4-\frac1u-\frac1v>2 .
\]
In the same way a site of $A_m$ is in the halfplane if $R_\ell\ge4v$. At most one $\ell$ satisfies $u/2\le R_\ell<4u$, and at most one satisfies $v/2\le R_\ell<4v$. So at most four
promised sites are lost.

\emph{Type $Z$, the side halfplanes.} Let $\lambda=\delta/10^5$. By~\eqref{eq:qsize} we have $\abs{X_j(q)}\le200$ and $\abs{Y_j(q)}\le100$. On the inner
sites $\abs{\lambda(X_j-X_j(q))}<\delta/10$. For $H_j^-$ all promised inner sites have $Y_j<Y_j(q)$, and at most one is lost. For $H_j^+$ all promised inner sites have $Y_j\ge Y_j(q)$, except
for at most two sites by~\eqref{eq:round}, so at most three are lost. On $A_j$ we have $\pm(Y_j-Y_j(q))\ge-101$ and
$\lambda(X_j-X_j(q))\ge\lambda(R_\ell-200)>101$. On the promised arm $A_{j\pm1}$ we have $\pm(Y_j-Y_j(q))\ge R_\ell-101$ and
$\lambda(X_j-X_j(q))\ge-\lambda(R_\ell+201)$. So no promised site on the arms is lost.

For the halfplanes $H_j^*$ we write $h=j-1$, $\sigma=Y_j(q)$ and $\tau=Y_h(q)$, and for $\lambda>0$ we put
\begin{equation}\label{eq:star}
  H=\{\sigma-Y_j+\lambda(Y_h-\tau)>0\}.
\end{equation}

\emph{Type $Z$, the halfplane $H_j^*$ for $S'_n$.} Put $p=p_j$ and $t=p_h$. First let $p-t\le2$, and take $H_j^*=H_h^+$. This halfplane gives up only $A_{h-1}=A_{j+1}$ and the inner sites with
$Y_h<\tau$. So all sites that are promised for $H_j^*$ and do not belong to $B_j$ are promised for $H_h^+$, and at most one of
them is lost. In $B_j$ at most two sites are promised. So at most three promised sites are lost.

Now let $p-t\ge3$, and take $H_j^*=H$ with $\lambda=D^{t+2-p}$. Then $D^{-2n}<\lambda\le1/D$. By Lemma~\ref{lem:order} the first $p$ sites of $B_j$ have $Y_j<\sigma$. Since $p\ge1$, we get
$\sigma>1-D^{-p}>0$. Since $t\le p-3<2n$, the site $b_{h,t+1}$ exists and gives $\tau\le1-D^{-t-1}<1$. We check the promised sites.
\begin{itemize}
\item On $A_j$ we have $Y_j<1$ and $Y_h\ge R_\ell-1$ by~\eqref{eq:outercoord}. So the left side of~\eqref{eq:star} is greater than $-1+\lambda(R_\ell-2)>0$.
\item On $A_h$ we have $Y_h>0$ and $Y_j=-R_\ell$. So the left side is greater than $R_\ell-\lambda>0$.
\item On $B_{j+1}$ we have $Y_j<0$ and $Y_h=1+\ell\delta>\tau$. So the left side is positive.
\item At $b_{j,\ell}$ with $\ell\le p-t-3$ we have $\sigma-Y_j>D^{-\ell}-D^{-p}\ge D\lambda-\lambda$ and $Y_h-\tau>-3$. So the left side is greater than $(D-4)\lambda>0$.
\item At $b_{h,\ell}$ with $\ell\ge t+2$ we have $\lambda(Y_h-\tau)\ge\lambda(D^{-t-1}-D^{-t-2})=(D-1)D^{-p}$. Moreover $Y_j=1+\ell\delta$, so
$\sigma-Y_j>-D^{-p}-2n\delta>-2D^{-p}$. So the left side is positive.
\end{itemize}
In $B_j$ the first $p-t$ sites are promised, and at most three of them are lost. In $B_h$ the sites with $\ell>t$ are promised, and at most one of them is lost.

\emph{Type $Z$, the halfplane $H_j^*$ for $S''_n$.} The values of $Y_j$ on $B_j$ are $1-w_1,\dots,1-w_{2n}$, so $p_j=\min(u'_j,2n)$. Hence $p_j>p_h$ gives $u'_j>u'_h$, and
$u_j\ge u_h+2$ by~\eqref{eq:round}. By the definition of these numbers
\[
  \sigma>1-w_{u_j},\qquad\tau\le1-w_{u_h+1}<1 .
\]

Suppose first that some site $x\in B_j$ is low neither for $h$ nor for $j$. Since $Y_h<0$ on $B_j$, we get $\tau\le Y_h(x)<0$ and $u_h=0$. So all sites of $B_h$ and $B_{j+1}$ are promised, since $Y_h>0$ there. In $B_j$ the value $Y_h$ decreases with $\ell$. So the
sites that are not low for $h$ are the first ones, up to some $\ell$. They include $x$, and hence all sites of $B_j$ that are low for $j$. Therefore the promised sites are exactly those of $H_h^+$. We take $H_j^*=H_h^+$, and at most three
of them are lost.

Otherwise we put $w=w_{u_j-1}$ and take $H_j^*=H$ with $\lambda=w^2$. Then $w_{u_j}=w^4$, $w\le10^{-8}$ and $\lambda\ge\delta$. We check the promised sites.
\begin{itemize}
\item On $A_j$ the left side of~\eqref{eq:star} is greater than $-1+\lambda(R_\ell-2)>0$, and on $A_h$ it is greater than $R_\ell-\lambda>0$, as before.
\item Let $x$ be an inner site that is low for $j$. Then $Y_j(x)<0$, or $Y_j(x)=1-w_\ell$ with $\ell\le u_j$. If we except the site with $\ell=u_j$, then $\sigma-Y_j(x)>w-w^4$. Since
$Y_h-\tau>-3$, the left side is greater than $w-w^4-3w^2>0$.
\item Let $x$ be another promised inner site. It is not low for $h$, and by assumption it does not belong to $B_j$. So $Y_h(x)=1-w_\ell$ with $\ell>u'_h$. If we except the at most three
sites with $\ell\le u_h+1$, then
\[
  Y_h(x)-\tau\ge w_{u_h+1}-w_{u_h+2}\ge w-w^4,
\]
because $u_h+1\le u_j-1$ and the function $x-x^4$ increases for $0<x\le\frac12$. Moreover $\sigma-Y_j(x)>-w^4$. So the left side is greater than $w^2(w-w^4)-w^4>0$.
\end{itemize}
So at most four promised sites are lost.
\end{proof}

A \emph{choice} $c$ consists of one option for each of the given probes. An
option \emph{gives up} the group $A_j$ if $A_j$ appears as a whole in the last column of Table~\ref{tab:options}. Lemmas~\ref{lem:groupgame} and~\ref{lem:fivegame} below imply that for four probes on $S'_n$, and for five probes on $S''_n$, some choice has at least $12n$
sites that are promised by all its options. By Lemma~\ref{lem:options} each of the halfplanes loses at most four of them. This proves Proposition~\ref{prop:groups}.

One case is the same for both sets.
\begin{enumerate}
\item[(i)] There is no probe of type $Z$, and for some $j$ there is none of type $V_j$. For each probe of type $V_i$ choose $\{X_i<a\}$. For each probe of type
$E_h$ choose $\{U<u\}$ or $\{V<v\}$ such that the sites that are not promised are in an outer group different from $A_j$. Then the group $A_j$ and all inner sites are promised by all options. These are $13n$ sites of $S'_n$ and
$14n$ sites of $S''_n$.
\end{enumerate}

\subsection{Four probes: the certificate}\label{subsec:groupcert}

\begin{lemma}\label{lem:segments}
For each option on $S'_n$ and each $j$ the sites of $B_j$ that are not promised are $b_{j,1},\dots,b_{j,r}$ or $b_{j,r+1},\dots,b_{j,2n}$ for some
$0\le r\le2n$.
\end{lemma}

\begin{proof}
For probes of type $V_i$ or $E_h$, this is clear when the halfplane is not a side halfplane. For a side halfplane it holds because $Y_j$ is monotone in $\ell$ on each of the
three inner groups, by Lemma~\ref{lem:order}. For $H_j^*$ and the group $B_{j+1}$ it holds because $Y_{j-1}=1+\ell\delta$ on $B_{j+1}$.
\end{proof}

For a choice $c$ let $L(c)$ be the sum of the following six numbers.
\begin{itemize}
\item For each $j$ such that some option of $c$ gives up $A_j$, the number $7n$.
\item For every other $j$, the smaller one of $7n$ and $\mu+\Sigma$. Here $\mu$ is the length of the longest final segment of $A_j$ that is not promised by one of the options
$\{X_i<a\}$, $\{U<u\}$, $\{V<v\}$ in $c$, with $\mu=0$ if $c$ has no such option, and $\Sigma$ is the sum of the numbers of sites of $A_j$ that the other options do not promise.
\item For each $j$, the smaller one of $2n$ and $\mu'+\mu''$. Here $\mu'$ is the length of the longest initial segment, and $\mu''$ that of the longest final segment, of
$B_j$ that is not promised by an option of $c$.
\end{itemize}
Initial segments are nested, as are final segments. By Lemma~\ref{lem:segments} the inner
losses are therefore covered by the last three terms of $L(c)$. In total at most $L(c)$ sites
lack a promise from at least one option.

\begin{lemma}\label{lem:groupgame}
For any four probes there is a choice $c$ with $L(c)\le15n$.
\end{lemma}

In case (i) we have $L(c)\le14n$. There is a second direct case.
\begin{enumerate}
\item[(ii)] There is a probe of type $Z$, and for some $j$ no probe has type $E_j$ and every probe of a type $V_i$ has $i=j$. For type $V_j$ choose $\{X_j<a\}$. For
type $E_h$ choose the option whose final segment is in $A_j$, which exists because $h\ne j$. For type $Z$ choose $H_{j+1}^+$. Then $A_{j+1}$ and $A_{j+2}$ are promised by all options. These are $14n$
sites, and $L(c)\le13n$.
\end{enumerate}

There are $\binom{10}4=210$ lists of four types up to the order of the probes, and $169$ of them are direct cases. If we add $1$ to all arm indices, then the options and the numbers $L(c)$ are preserved. Up
to this rotation $15$ lists remain. We write $0,1,2$ for $V_0,V_1,V_2$, then $3,4,5$ for $E_0,E_1,E_2$, and $6$ for $Z$. For the $15$ lists in
Table~\ref{tab:fifteen}, Lemma~\ref{lem:groupgame} is proved by the following finite computation.

\begin{table}[!htbp]
\centering
\footnotesize
\begin{tabular}{@{}lcccccccc@{}}
\toprule
List & $0012$ & $0016$ & $0026$ & $0036$ & $0123$ & $0126$ & $0136$ & $0146$\\
\midrule
Choices & $17$ & $20$ & $17$ & $11$ & $11$ & $34$ & $10$ & $15$\\
Leaves & $952$ & $357$ & $431$ & $235$ & $150$ & $1015$ & $82$ & $74$\\
\midrule
List & $0156$ & $0166$ & $0336$ & $0346$ & $0356$ & $0366$ & $3456$ & total\\
\midrule
Choices & $5$ & $18$ & $4$ & $11$ & $10$ & $17$ & $12$ & $212$\\
Leaves & $1$ & $296$ & $1$ & $21$ & $20$ & $44$ & $3$ & $3682$\\
\bottomrule
\end{tabular}
\caption{The lists of four types that need a certificate, the numbers of choices in the file \texttt{certificates.json}, and the numbers of leaves of the trees.}
\label{tab:fifteen}
\end{table}

\paragraph{The variables.} All numbers of sites are divided by $n$ and then treated as real numbers. For a probe $q$ and an index $j$ let $\alpha,\beta,\gamma\in[0,2]$ be the numbers of
sites of $B_{j+1},B_j,B_{j-1}$ with $Y_j<Y_j(q)$. We use them for $j=i$ if $q$ has type $V_i$, and for $j=0,1,2$ if $q$ has type $Z$. Further variables are
\begin{itemize}
\item for type $V_i$, the numbers $d\in[0,6]$ and $e\in[0,1]$ of the sites $a_{i,\ell}$ with $R_\ell<a/2$ and $\ell>n$ or $\ell\le n$, respectively, and the numbers $f\le d$ and $g\le e$ of those
among them with $Y_i<b$,
\item for type $E_h$, the numbers in $[0,7]$ of the sites $a_{i,\ell}$ with $R_\ell<u/2$ and of the sites $a_{m,\ell}$ with $R_\ell<v/2$,
\item for type $Z$ and each option $H_j^*$ that is used, a number in $[0,2]$ that is at least $p_j-p_{j-1}$. It stands for the number $\max(0,p_j-p_{j-1})$ of promised sites in $B_j$.
\end{itemize}

\paragraph{The alternatives.} By Lemma~\ref{lem:order} the variables satisfy
\begin{equation}\label{eq:alt1}
  \beta=0\text{ or }\alpha=2,\qquad\gamma=0\text{ or }\beta=2,
\end{equation}
for type $V_i$ also
\begin{equation}\label{eq:alt2}
  \begin{gathered}
  d=0\text{ or }e=1,\qquad f=0\text{ or }\alpha=2,\qquad\beta=0\text{ or }f=d,\\
  g=0\text{ or }\beta\ge1,\qquad\beta\le1\text{ or }g=e,\qquad\gamma=0\text{ or }g=e,
  \end{gathered}
\end{equation}
and for type $Z$
\begin{equation}\label{eq:alt3}
  \beta=\gamma=0\ \text{ for at least one }j\in\{0,1,2\}.
\end{equation}
The last statement holds because some $Y_j(q)$ is not positive, by~\eqref{eq:zerosum}, and $Y_j>0$ on $B_j$ and $B_{j-1}$.

\paragraph{The system.} Suppose that $L(c)>15n$ for every choice $c$ on a given finite list. Then there is a number $\theta\in(0,12]$ with $L(c)/n\ge15+\theta$ for all these $c$. Each
$L(c)/n$ is a sum of constants, variables, maxima and minima. For a maximum $x$ of numbers $x_1,\dots,x_r\ge0$ we introduce a new variable with the inequalities
$x_s\le x\le x_1+\dots+x_r$ for all $s$ and the alternative ``$x\le x_1$ or \dots\ or $x\le x_r$''. For a minimum we introduce a new variable that is at most each of the two
numbers. We get a finite system of linear inequalities with integer coefficients and a finite list of alternatives. Each part of an alternative consists of linear inequalities.

\paragraph{What is computed.} For each of the $15$ lists there is a finite list of choices and a tree. An inner node names one of the alternatives, and it has one child for each part. The inequalities of this
part are added to the system of the child. A leaf names finitely many inequalities of its system, written as $F\ge0$ with a linear form $F$, and positive integers as multipliers. The
program forms the sum of these $F$ with the multipliers. It verifies that no coefficient of the sum is positive, including the constant term, and that the constant term or the coefficient of
$\theta$ is negative.

\begin{proposition}\label{prop:groupcomputed}
For each list in Table~\ref{tab:fifteen} there are a list of choices and a tree that pass this test.
\end{proposition}

\begin{proof}[Proof (computation)]
The choices and trees are in the file \texttt{certificates.json}, and the program \texttt{check\_certificates.py} verifies them in integer arithmetic. The kernel of Lean evaluates equivalent certificates with additional inequalities at the leaves.
The trees in the file have depth at most $22$ and multipliers at most $38$. The option $H_j^*$ is used only for the lists $0126$ and $0346$.
\end{proof}

\begin{proof}[Proof of Lemma~\ref{lem:groupgame}]
In the direct cases we have given a choice. Otherwise we may assume, after a permutation of the probes and a rotation of the arms, that the types form one of the $15$ lists. Suppose that $L(c)>15n$ for all choices on
the list in Proposition~\ref{prop:groupcomputed}. Then the variables, with their actual values, satisfy the system at the root of the tree. At each node at least one part of the alternative holds, so
the system of some child is satisfied. We arrive at a leaf whose system is satisfied. All variables are nonnegative and $\theta>0$. Hence the sum that belongs to the leaf is negative. But it is
a sum of nonnegative numbers with positive multipliers, a contradiction.
\end{proof}

\subsection{Five probes: the certificate}\label{subsec:fivecert}

\begin{lemma}\label{lem:fivegame}
For any five probes there is a choice $c$ such that at least $12n$ sites of $S''_n$ are promised by all five options.
\end{lemma}

Besides (i) there is a group of direct cases for each arm $h$. We call a probe \emph{relevant} if its type is $E_h$ or $V_i$ with $i\ne h$. For the other probes we choose an option that promises both
outer groups different from $A_h$. This is $\{X_h<a\}$ for type $V_h$, the one of $\{U<u\}$ and $\{V<v\}$ that promises all sites outside $A_h$ for type $E_j$ with $j\ne h$, and $H_{h+1}^+$ for type $Z$.
\begin{enumerate}
\item[(ii)] There is no relevant probe. Then the $16n$ sites of the two outer groups are promised by all options.
\item[(iii)] There is exactly one relevant probe, and its type is $V_i$. We use $\{X_i<a\}$ or the side halfplane that gives up $A_h$. On the two outer groups these options fail to promise two disjoint
subsets of $A_i$. One of these has at most $4n$ sites, and with this option $12n$ sites are promised by all options.
\item[(iv)] There is exactly one relevant probe, its type is $E_h$, and there is no probe of type $Z$. The other options then promise the $22n$ sites of the two outer groups and of the inner groups. By Table~\ref{tab:options} each of these
sites is promised by exactly two of the three options of the relevant probe. So one of these three options promises at least $\frac23\cdot22n>12n$ of them.
\end{enumerate}

There are $\binom{11}5=462$ lists of five types up to order. After the direct cases and up to rotation, the following $22$ lists remain, in the notation of Subsection~\ref{subsec:groupcert}.
\begin{center}
\footnotesize
\begin{tabular}{@{}ccccccccccc@{}}
$00012$ & $00036$ & $00112$ & $00116$ & $00123$ & $00124$ & $00125$ & $00126$ & $00136$ & $00236$ & $00336$\\
$00346$ & $00356$ & $00366$ & $01233$ & $01234$ & $01236$ & $01266$ & $01346$ & $03456$ & $33456$ & $34566$
\end{tabular}
\end{center}

\paragraph{Rows.} We divide $S''_n$ into nine \emph{tracks}: the three outer groups with $4n$ levels each, and the two halves $\{b_{j,\ell}:\ell\le n\}$ and $\{b_{j,\ell}:\ell>n\}$ of each inner group, which have $n$ levels with
one site each. At each level of a track we record one \emph{observation} for each probe.
\begin{itemize}
\item Let the probe have type $V_i$ or $E_h$. By Table~\ref{tab:options} each site is promised by all but one of its three options. The observation consists of the \emph{label} of this option for each site of the level. For type $V_i$ the options $\{X_i<a\}$, $H_i^+$, $H_i^-$
have the labels $i,i-1,i+1$. For type $E_h$ the options $\{U<u\}$, $\{V<v\}$ and $\{U/u+V/v>2\}$ have the labels $i,m,h$.
\item Let the probe have type $Z$. For a site of an inner group the observation is the set of all $j$ such that the site is low for $j$. For an outer group nothing is recorded.
\end{itemize}
The \emph{row} of a level is the list of the five observations. The number $\kept(\rho,c)\in\{0,1,2\}$ of sites at the level that are promised by all options of a choice $c$ depends only on the track, the row $\rho$ and $c$.

The possible observations are the following. For type $V_i$ the pair of labels of $a^-_{i,\ell},a^+_{i,\ell}$ is $(i,i)$, $(i-1,i-1)$, $(i+1,i+1)$ or $(i-1,i+1)$, both labels on $A_j$ with $j\ne i$ are $j$, and the label of an inner site is $i-1$ or
$i+1$. For type $E_h$ the labels on $A_j$ with $j\ne h$ are both $j$ or both $h$, and all labels on $A_h$ and on the inner groups are $h$. For type $Z$ every subset of $\{0,1,2\}$ is allowed.

\paragraph{The alternatives.} The rows that occur satisfy the following restrictions.
\begin{enumerate}
\item[(R1)] For a probe of type $V_i$ take the seven tracks in the order of $Y_i$ given by Lemma~\ref{lem:order}, namely the second and the first half of $B_{i+1}$, the first half of $B_i$, the group $A_i$, the second half of $B_i$, and
the first and the second half of $B_{i-1}$. For each place between two consecutive tracks, no site before it has the label $i+1$, or no site after it has the label $i-1$. For a probe of type $Z$ and each $i$, the same
holds for the six inner tracks, with ``not low for $i$'' and ``low for $i$'' in place of the labels $i+1$ and $i-1$.
\item[(R2)] For a probe of type $Z$ there is an $i$ such that no site of $B_i\cup B_{i-1}$ is low for $i$. This holds because some $Y_i(q)$ is not positive, by~\eqref{eq:zerosum}. For a probe of type $V_i$ the pairs
$(i-1,i-1)$ and $(i+1,i+1)$ do not both occur on $A_i$, because all numbers $s^-_\ell$ are smaller than all numbers $s^+_\ell$.
\item[(R3)] The following conditions define initial segments of the levels of a track. On $A_i$ for type $V_i$, the pair is not $(i,i)$, and also the pair is $(i-1,i+1)$. On $A_j$ with $j\ne h$ for type $E_h$, the labels are $h$. On
a half of $B_i$ or $B_{i-1}$, the label is $i-1$ for type $V_i$, and the site is low for $i$ for type $Z$. On a half of $B_{i+1}$, the label is $i+1$ for type $V_i$, and the site is not low for $i$ for type $Z$. Of two such sets of levels on the same track, for the same or for different probes, one contains the other.
\end{enumerate}
In (R3) the second condition says that $R_\ell<a/2$ and $s^-_\ell<b\le s^+_\ell$. It defines an initial segment because these intervals decrease with $\ell$.

\paragraph{What is computed.} For each of the $22$ lists there is a finite list of choices and a tree. Each node carries a set of rows for each track. At the root these are all rows that consist of possible observations. An inner node does one of two things.
\begin{itemize}
\item It names one of the alternatives in (R1), (R2) or (R3). There is one child for each part, and the rows that contradict this part are removed.
\item It names a probe of type $Z$ and an index $j$. The left child stands for $p_j\le p_{j-1}$, and the right child for $p_j>p_{j-1}$. The option $H_j^*$ of this probe may be used only below the right child.
\end{itemize}
A leaf is \emph{impossible} if some track has no rows left. Every other leaf names nonnegative integers $g(c)$, not all zero, for finitely many choices $c$, and a nonnegative integer $\beta_\nu$ for each left child $\nu$ of the second kind on the path to the leaf. Let $\nu$ belong to a probe
and an index $j$. For a row $\rho$ on a half of $B_j$ let $D_\nu(\rho)=1$ if the site is low for $j$. For a row on a half of $B_{j-1}$ let $D_\nu(\rho)=-1$ if the site is low for $j-1$. In all other cases let $D_\nu(\rho)=0$. So the sum of
$D_\nu$ over the rows of all levels is $p_j-p_{j-1}$. Let $d_T=4$ if the track $T$ is an outer group, and $d_T=1$ otherwise. The program verifies
\begin{equation}\label{eq:fiveleaf}
  \sum_Td_T\,\min_\rho\Bigl(\sum_cg(c)\kept(\rho,c)+\sum_\nu\beta_\nu D_\nu(\rho)\Bigr)\ge12\sum_cg(c),
\end{equation}
where $\rho$ runs over the remaining rows of $T$.

\begin{proposition}\label{prop:fivecomputed}
For each of the $22$ lists there are a list of choices and a tree that pass this test.
\end{proposition}

\begin{proof}[Proof (computation)]
The choices and trees are in the same file and are verified by the same program as those for four probes. The kernel of Lean evaluates these trees as well. In total they have $735$ choices, $6520$ leaves with weights and $68$ impossible leaves. Their depth is at most
$27$, and the integers $g(c)$ are at most $86$.
\end{proof}

\begin{proof}[Proof of Lemma~\ref{lem:fivegame}]
In the direct cases we have given a choice. Otherwise we may assume, after a permutation of the probes and a rotation of the arms, that the types form one of the $22$ lists. In the tree supplied by Proposition~\ref{prop:fivecomputed}, call a node \emph{valid} if it contains the rows of all levels and if the
inequalities between $p_j$ and $p_{j-1}$ on the path to it are true. The root is valid, and every valid inner node has a valid child by (R1), (R2) and (R3). So we reach a valid leaf. It is not impossible, since every track has at least one level. A track $T$ has $d_Tn$ levels. Summing over all levels and
using~\eqref{eq:fiveleaf}, we get
\[
  \sum_cg(c)\,\#\{\text{sites promised by all options of }c\}+\sum_\nu\beta_\nu\,(p_j-p_{j-1})\ge12n\sum_cg(c),
\]
where $p_j-p_{j-1}\le0$ is the difference that belongs to $\nu$. Hence some choice $c$ promises at least $12n$ sites. It uses $H_j^*$ only if $p_j>p_{j-1}$.
\end{proof}

\section{Bounds for up to twenty probes}\label{sec:twenty}

We combine our theorems with published recurrences, and with the lower bounds for $k\ge10$ from~\cite{HeB}, to obtain the bounds in Figure~\ref{fig:overview} and
Table~\ref{tab:twenty}.

\subsection{Weights}\label{subsec:weights}

De Berg and van Wordragen work with weighted sets. The optimal constants are the same.

\begin{lemma}\label{lem:weights}
Let $P\subset\RR^2$ be finite, and let the sites $p\in P$ have weights $\omega(p)>0$ with sum $1$. For each $k\ge1$ there is a set $Q$ of
at most $k$ points that meets every convex set $C$ with $\omega(P\cap C)>\eps_k$.
\end{lemma}

\begin{proof}
For large integers $N$ replace each $p$ by $\lceil N\omega(p)\rceil$ distinct points within
$1/N$ of $p$, using disjoint neighborhoods. The resulting set $P_N$ has at most $N+\abs P$
points. Choose a weak $\eps_k$-net $Q_N$ of at most $k$ probes. We may take all probes in a
fixed closed disk containing all $P_N$, since it suffices to meet hulls of subsets of $P_N$.
Pad to $k$ probes in the disk and order them. Along a subsequence the ordered tuples converge.
Let $Q$ be the set of coordinate limits.

Let $C$ be a convex set that misses $Q$. The hull $C'$ of $P\cap C$ is compact and misses $Q$. For large $N$ in the subsequence the open
$1/N$-neighborhood of $C'$ is therefore a convex set that misses $Q_N$. It contains at least $N\omega(P\cap C)$ points of $P_N$. Hence
$N\omega(P\cap C)\le\eps_k(N+\abs P)$, and $N\to\infty$ gives $\omega(P\cap C)\le\eps_k$.
\end{proof}

\subsection{The recurrences}\label{subsec:recurrences}

Put $\eps_0=1$. For $k\ge1$ we have $\eps_k\ge1/(k+1)>0$, since $k$ probes miss at least one of the singleton convex sets formed by $k+1$ distinct sites.
For all integers $r,s,r_1,r_2\ge0$ we have
\begin{align}
  \eps_{1+r+2s}&\le\frac{\eps_r(1+\eps_s)}{1+\eps_r(1+\eps_s)},\label{eq:recMR}\\
  \eps_{1+r_1+2r_2+3s}&\le\frac12\Bigl(\frac1{\eps_{r_1}}+\frac2{\eps_{r_2}}\Bigr)^{-1}+\frac12\,\eps_s .\label{eq:recBW}
\end{align}
The first inequality is the planar case of a theorem of Mustafa and Ray~\cite[Theorem~2.1]{MR}. The second one is due to de Berg and van
Wordragen~\cite[Theorem~2.4]{BW}. It is stated for weighted sets. By Lemma~\ref{lem:weights}, the weighted and unweighted optimal constants coincide. Both
right-hand sides increase with the constants on the right, so upper bounds may be inserted for them. Also $\eps_k\le\eps_{k-1}$. We
computed the best upper bounds that follow from these three rules, with exact fractions and in the order of increasing $k$. For the
published bounds we start only from $\eps_0=1$. This reproduces $\eps_1\le2/3$, $\eps_2\le4/7$, $\eps_3\le8/15$, $\eps_4\le1/2$ and $\eps_5\le10/21$. For the new bounds
we also insert $\eps_3=1/2$, $\eps_4\le\FourUp$ and $\eps_5\le\FiveUp$.

For lower bounds we use a rule of Ashok, Azmi and Govindarajan~\cite[Theorem~1]{AAG} and include its short proof.

\begin{lemma}\label{lem:sumrule}
For all $j,k\ge1$ we have
\begin{equation}\label{eq:sumrule}
  \frac1{\eps_{j+k}}\le\frac1{\eps_j}+\frac1{\eps_k} .
\end{equation}
\end{lemma}

\begin{proof}
Let $\delta>0$. There are finite sets $P_1,P_2$ with $m_j(P_1)\ge(\eps_j-\delta)\abs{P_1}$ and $m_k(P_2)\ge(\eps_k-\delta)\abs{P_2}$,
where $m_j$ is defined in~\eqref{eq:mk}. After a translation the hulls of $P_1$ and $P_2$ are disjoint. Give the sites of $P_1$ equal weights with sum
$\eps_k/(\eps_j+\eps_k)$ and those of $P_2$ equal weights with sum $\eps_j/(\eps_j+\eps_k)$.

Let $Q$ be a set of at most $j+k$ points. Then $\conv P_1$ contains at most $j$ points of $Q$, or $\conv P_2$ contains at most $k$. In the
first case some hull of sites of $P_1$ misses $Q$ and contains at least $(\eps_j-\delta)\abs{P_1}$ sites. Its weight is at least
$(\eps_j-\delta)\eps_k/(\eps_j+\eps_k)$. The second case is symmetric. By Lemma~\ref{lem:weights} some $Q$ meets every convex set of weight larger than
$\eps_{j+k}$. Hence
\[
  \eps_{j+k}\ge\frac{\eps_j\eps_k-\delta\max(\eps_j,\eps_k)}{\eps_j+\eps_k} .
\]
Let $\delta\to0$.
\end{proof}

For the earlier lower bounds we start from $\eps_1=2/3$, $\eps_2=4/7$ and $\eps_3\ge5/11$.
We apply~\eqref{eq:sumrule} at every split and keep the strongest bound. This reproduces
\cite[Lemma~19]{AAG} for $4\le k\le10$ and improves on $8/(7k)$ from~\cite[Lemma~20]{AAG}
for $11\le k\le20$.

The proof of Lemma~\ref{lem:sumrule} also works with $j+k+1$ probes, since the two disjoint
hulls cannot contain $j+1$ and $k+1$ probes, respectively. Thus the same right-hand side bounds
$1/\eps_{j+k+1}$. With the earlier inputs this gives, for example, $\eps_4\ge4/13$ and
$\eps_5\ge2/7$. The lower bounds listed under \emph{published} in the table use only the rule as stated in~\cite{AAG}.
Neither version of the rule nor monotonicity improves the new ones.

\begin{table}[!t]
\centering
\footnotesize
\setlength{\tabcolsep}{5pt}
\begin{tabular}{@{}r@{\quad}lll@{\qquad}lll@{}}
\toprule
 & \multicolumn{3}{c}{Lower bounds on $\eps_k$} & \multicolumn{3}{c}{Upper bounds on $\eps_k$}\\
\cmidrule(r{1.6em}){2-4}\cmidrule{5-7}
$k$ & published & new & source & new & published & source of the new bound\\
\midrule
$1$ & $2/3$\enspace$.6666$ & -- &  & -- & $2/3$\enspace$.6667$ & \\
$2$ & $4/7$\enspace$.5714$ & -- &  & -- & $4/7$\enspace$.5715$ & \\
$3$ & $5/11$\enspace$.4545$ & $1/2$\enspace$.5000$ & Theorem~\ref{thm:three} & $1/2$\enspace$.5000$ & $8/15$\enspace$.5334$ & Theorem~\ref{thm:three}\\
$4$ & $2/7$\enspace$.2857$ & $4/9$\enspace$.4444$ & Theorem~\ref{thm:more}(a) & $6/13$\enspace$.4616$ & $1/2$\enspace$.5000$ & Theorem~\ref{thm:more}(a)\\
$5$ & $20/79$\enspace$.2531$ & $2/5$\enspace$.4000$ & Theorem~\ref{thm:more}(b) & $5/12$\enspace$.4167$ & $10/21$\enspace$.4762$ & Theorem~\ref{thm:more}(b)\\\addlinespace
$6$ & $5/22$\enspace$.2272$ & $5/14$\enspace$.3571$ & Theorem~\ref{thm:more}(c) & $5/12$\enspace$.4167$ & $11/24$\enspace$.4584$ & $\eps_6\le\eps_5$\\
$7$ & $10/57$\enspace$.1754$ & $149/450$\enspace$.3311$ & Theorem~\ref{thm:more}(c) & $5/12$\enspace$.4167$ & $4/9$\enspace$.4445$ & $\eps_7\le\eps_5$\\
$8$ & $20/123$\enspace$.1626$ & $11/36$\enspace$.3055$ & Theorem~\ref{thm:more}(c) & $25/61$\enspace$.4099$ & $3/7$\enspace$.4286$ & \eqref{eq:recMR}, $(r,s)=(5,1)$\\
$9$ & $5/33$\enspace$.1515$ & $5/18$\enspace$.2777$ & Theorem~\ref{thm:more}(c) & $25/61$\enspace$.4099$ & $23/56$\enspace$.4108$ & $\eps_9\le\eps_8$\\
$10$ & $10/79$\enspace$.1265$ & $.2420$ & \cite[Section~3]{HeB} & $55/139$\enspace$.3957$ & $25/63$\enspace$.3969$ & \eqref{eq:recMR}, $(r,s)=(5,2)$\\\addlinespace
$11$ & $20/167$\enspace$.1197$ & $.2288$ & \cite[Section~3]{HeB} & -- & $52/133$\enspace$.3910$ & \\
$12$ & $5/44$\enspace$.1136$ & $.2172$ & \cite[Section~3]{HeB} & $3/8$\enspace$.3750$ & $27/70$\enspace$.3858$ & \eqref{eq:recBW}, $(r_1,r_2,s)=(0,1,3)$\\
$13$ & $10/101$\enspace$.0990$ & $.2069$ & \cite[Section~3]{HeB} & $13/36$\enspace$.3612$ & $17/45$\enspace$.3778$ & \eqref{eq:recBW}, $(r_1,r_2,s)=(1,1,3)$\\
$14$ & $20/211$\enspace$.0947$ & $.1977$ & \cite[Section~3]{HeB} & $27/76$\enspace$.3553$ & $106/285$\enspace$.3720$ & \eqref{eq:recBW}, $(r_1,r_2,s)=(2,1,3)$\\
$15$ & $1/11$\enspace$.0909$ & $.1895$ & \cite[Section~3]{HeB} & $7/20$\enspace$.3500$ & $11/30$\enspace$.3667$ & \eqref{eq:recBW}, $(r_1,r_2,s)=(3,1,3)$\\\addlinespace
$16$ & $10/123$\enspace$.0813$ & $.1820$ & \cite[Section~3]{HeB} & $40/117$\enspace$.3419$ & $13/36$\enspace$.3612$ & \eqref{eq:recBW}, $(r_1,r_2,s)=(1,1,4)$\\
$17$ & $4/51$\enspace$.0784$ & $.1752$ & \cite[Section~3]{HeB} & $83/247$\enspace$.3361$ & $27/76$\enspace$.3553$ & \eqref{eq:recBW}, $(r_1,r_2,s)=(2,1,4)$\\
$18$ & $5/66$\enspace$.0757$ & $.1689$ & \cite[Section~3]{HeB} & $43/130$\enspace$.3308$ & $7/20$\enspace$.3500$ & \eqref{eq:recBW}, $(r_1,r_2,s)=(3,1,4)$\\
$19$ & $2/29$\enspace$.0689$ & $.1631$ & \cite[Section~3]{HeB} & $23/72$\enspace$.3195$ & $29/84$\enspace$.3453$ & \eqref{eq:recBW}, $(r_1,r_2,s)=(1,1,5)$\\
$20$ & $20/299$\enspace$.0668$ & $.1578$ & \cite[Section~3]{HeB} & $143/456$\enspace$.3136$ & $59/172$\enspace$.3431$ & \eqref{eq:recBW}, $(r_1,r_2,s)=(2,1,5)$\\
\bottomrule
\end{tabular}
\caption{Bounds for $1\le k\le20$. The columns headed \emph{published} use the earlier inputs
and recurrences~\eqref{eq:recMR}, \eqref{eq:recBW} and~\eqref{eq:sumrule}, with monotonicity.
The new columns also use our theorems and, for the lower bounds with $k\ge10$,~\cite{HeB}. A dash indicates no improvement.
Lower bounds are rounded down and upper bounds up. The new lower bounds for $10\le k\le20$
are strict.}
\label{tab:twenty}
\end{table}

The new upper bounds for three, four and five probes also improve the entries for
$6\le k\le10$ and $12\le k\le20$. At $k=11$ both calculations give $52/133$
from~\eqref{eq:recBW} with $(r_1,r_2,s)=(2,1,2)$.


{\small
\begin{thebibliography}{99}
\setlength{\itemsep}{2pt}

\bibitem{Aronov}
B.~Aronov, F.~Aurenhammer, F.~Hurtado, S.~Langerman, D.~Rappaport, C.~Seara, and
S.~Smorodinsky,
\emph{Small weak epsilon-nets},
Computational Geometry \textbf{42} (2009), 455--462,
\url{https://doi.org/10.1016/j.comgeo.2008.02.005}.

\bibitem{AAG}
P.~Ashok, U.~Azmi, and S.~Govindarajan,
\emph{Small strong epsilon nets},
Computational Geometry \textbf{47} (2014), 899--909,
\url{https://doi.org/10.1016/j.comgeo.2014.05.002}; \arxiv{1208.2785}. Theorem and lemma
numbers refer to the arXiv version.

\bibitem{AH}
G.~de Azevedo and U.~Hennebelle,
\emph{Condorcet-winning sets and peer selection in planar metric elections},
\arxiv{2608.27653}, 2026.

\bibitem{BDMS}
A.~Banik, J.-L.~De Carufel, A.~Maheshwari, and M.~Smid,
\emph{Discrete Voronoi games and $\epsilon$-nets, in two and three dimensions},
Computational Geometry \textbf{55} (2016), 41--58,
\url{https://doi.org/10.1016/j.comgeo.2016.02.002}.

\bibitem{BW}
M.~de Berg and G.~van Wordragen,
\emph{Improved bounds for discrete Voronoi games},
\arxiv{2602.16518}, 2026. Page and theorem numbers refer to this version. Preliminary
version in: Algorithms and Data Structures (WADS 2023), Lecture Notes in Computer
Science, vol.~14079, Springer, 2023, 291--308,
\url{https://doi.org/10.1007/978-3-031-38906-1_20}.

\bibitem{BH}
A.~E.~Brouwer and W.~H.~Haemers,
\emph{Spectra of graphs},
Universitext, Springer, 2012,
\url{https://doi.org/10.1007/978-1-4614-1939-6}.

\bibitem{BMN}
B.~Bukh, J.~Matou\v{s}ek, and G.~Nivasch,
\emph{Lower bounds for weak epsilon-nets and stair-convexity},
Israel J.\ Math.\ \textbf{182} (2011), 199--228,
\url{https://doi.org/10.1007/s11856-011-0029-1}; \arxiv{0812.5039v2}.

\bibitem{Hatcher}
A.~Hatcher,
\emph{Algebraic topology},
Cambridge University Press, 2002,
\url{https://pi.math.cornell.edu/~hatcher/AT/ATpage.html}.

\bibitem{HeB}
W.~He,
\emph{Weak $\eps$-nets in the plane: an $O(\eps^{-3/2})$ upper bound and an $\Omega\bigl(\eps^{-1}\log^4\frac1\eps/(\log\log\frac1\eps)^3\bigr)$ lower bound},
companion paper, December 2026.

\bibitem{Keller}
C.~Keller,
\emph{An improved lower bound for weak $\epsilon$-nets in the plane},
Hexagon preprint 2612.03333v1, December 17, 2026,
\url{https://hexagonmath.org/2612.03333v1}.

\bibitem{LSS}
S.~Langerman, M.~Shabbir, and W.~Steiger,
\emph{Computing small hitting sets for convex ranges},
manuscript, April 10, 2013,
\url{https://people.cs.rutgers.edu/~steiger/sev.pdf}.

\bibitem{Lee}
D.~Lee,
\emph{The planar Hadwiger--Debrunner $(4,3)$ number equals $4$},
\arxiv{2612.11695v1}, December 7, 2026.

\bibitem{LeeK}
D.~Lee,
\emph{Helly-type theorem for multiple piercing},
Keimyung Discrete Math Seminar, November 10, 2026. Abstract of a talk on joint work
with A.~Holmsen,
\url{https://sites.google.com/view/sh-lee/keimyung-discrete-math-seminar}.

\bibitem{LHAsia}
D.~Lee and A.~Holmsen,
\emph{Helly-type theorems for multiple piercing},
ASIACOMB 2026, contributed abstract, August 26, 2026, p.~100,
\url{https://asiacomb.com/documents/abstracts/contributed-187.png}.

\bibitem{LHKMS}
D.~Lee and A.~Holmsen,
\emph{Helly-type theorem for multiple piercing},
Korean Mathematical Society Annual Meeting, October 2026. Abstract of a talk by
D.~Lee,
\url{https://www.kms.or.kr/conference/abstract/search_view.html?num=10823&period=94&uid=94}.

\bibitem{MR}
N.~H.~Mustafa and S.~Ray,
\emph{An optimal extension of the centerpoint theorem},
Computational Geometry \textbf{42} (2009), 505--510,
\url{https://doi.org/10.1016/j.comgeo.2007.10.004}.

\bibitem{RM}
S.~Ray and N.~H.~Mustafa,
\emph{An optimal generalization of the centerpoint theorem, and its extensions},
in: Proceedings of the 23rd Annual Symposium on Computational Geometry (SoCG 2007),
ACM, 2007, 138--141,
\url{https://doi.org/10.1145/1247069.1247097}.

\bibitem{Rubin}
N.~Rubin,
\emph{An improved bound for weak epsilon-nets in the plane},
J.\ ACM \textbf{69} (2022), no.~5, Article~32, 1--35,
\url{https://doi.org/10.1145/3555985}; \arxiv{1808.02686v2}.

\end{thebibliography}
}
\end{document}